\documentclass[11pt]{article}
\usepackage[T1]{fontenc}
\usepackage{lmodern}
\usepackage[letterpaper,margin=1in]{geometry}
\usepackage{amsmath,amsthm,amssymb,mathtools,microtype}
\usepackage{enumitem,booktabs,array,mathrsfs}
\usepackage{tikz}
\usepackage[numbers,sort&compress]{natbib}
\usepackage{hyperref}
\definecolor{ink}{HTML}{123E60}
\definecolor{sea}{HTML}{006D69}
\definecolor{clay}{HTML}{983B26}
\hypersetup{colorlinks=true,linkcolor=ink,citecolor=ink,urlcolor=ink,
 pdftitle={One Tree for All Cuts: Tight Bounds and Polynomial-Time Constructions},
 pdfauthor={Mohammad Hajiaghayi}}
\makeatletter
\g@addto@macro\normalsize{%
 \@setfontsize\normalsize\@xipt{13.2pt}
 \abovedisplayskip=8pt plus 2pt minus 2pt
 \belowdisplayskip=8pt plus 2pt minus 2pt
 \abovedisplayshortskip=3pt plus 1pt minus 1pt
 \belowdisplayshortskip=5pt plus 2pt minus 1pt
}
\normalsize
\renewcommand\section{\@startsection{section}{1}{\z@}%
 {-2.2ex plus -.7ex minus -.3ex}{.9ex plus .2ex}{\normalfont\large\bfseries}}
\renewcommand\subsection{\@startsection{subsection}{2}{\z@}%
 {-1.8ex plus -.6ex minus -.2ex}{.7ex plus .2ex}{\normalfont\normalsize\bfseries}}
\renewcommand\subsubsection{\@startsection{subsubsection}{3}{\z@}%
 {-1.5ex plus -.5ex minus -.2ex}{.5ex plus .2ex}{\normalfont\normalsize\bfseries}}
\renewcommand\paragraph{\@startsection{paragraph}{4}{\z@}%
 {1.4ex plus .5ex minus .2ex}{-1em}{\normalfont\normalsize\bfseries}}
\renewcommand\@maketitle{%
 \newpage
 \begingroup
 \centering
 {\LARGE\@title\par}
 \vskip .75em
 {\normalsize\lineskip .4em
  \begin{tabular}[t]{c}\@author\end{tabular}\par}
 \ifx\@date\@empty\else\vskip .5em {\normalsize\@date\par}\fi
 \endgroup
 \par\vskip .8em
}
\makeatother
\renewenvironment{abstract}{%
 \par\addvspace{.5\baselineskip}\normalfont\normalsize
 \begin{list}{}{%
  \setlength{\leftmargin}{.05\textwidth}%
  \setlength{\rightmargin}{\leftmargin}%
  \setlength{\labelwidth}{0pt}\setlength{\labelsep}{0pt}%
  \setlength{\itemindent}{0pt}\setlength{\listparindent}{0pt}%
  \setlength{\topsep}{0pt}\setlength{\partopsep}{0pt}%
  \setlength{\parsep}{0pt}%
 }%
 \item\relax
 {\centering\bfseries\abstractname\par}%
 \nobreak\vspace{.35\baselineskip}\noindent\ignorespaces
}{\par\end{list}\addvspace{.8\baselineskip}}
\newtheoremstyle{compactplain}
 {6pt plus 2pt minus 2pt}{6pt plus 2pt minus 2pt}
 {\itshape}{}{\bfseries}{.}{.5em}{}
\newtheoremstyle{compactremark}
 {6pt plus 2pt minus 2pt}{6pt plus 2pt minus 2pt}
 {\normalfont}{}{\itshape}{.}{.5em}{}
\theoremstyle{compactplain}
\newtheorem{theorem}{Theorem}
\newtheorem{lemma}[theorem]{Lemma}
\newtheorem{proposition}[theorem]{Proposition}
\newtheorem{corollary}[theorem]{Corollary}
\newtheorem*{cutrounding}{Sparsest-cut guarantee}
\theoremstyle{definition}

\setlist{itemsep=2pt,topsep=4pt,parsep=0pt,partopsep=0pt}
\newcounter{algorithm}
\newenvironment{procedure}[1]{\par\addvspace{8pt}\noindent
\begin{minipage}{\linewidth}
\refstepcounter{algorithm}\hrule height .7pt\vspace{4pt}
\textbf{\textcolor{ink}{Algorithm \thealgorithm.} #1}\par
\begin{enumerate}[leftmargin=1.8em,label=\arabic*.]}%
{\end{enumerate}\vspace{2pt}\hrule height .5pt\end{minipage}\par\addvspace{7pt}}
\title{\textbf{One Tree for All Cuts}\\[4pt]\Large Tight Bounds and Polynomial-Time Constructions}
\author{Mohammad Hajiaghayi\\University of Maryland, College Park\\
 \texttt{hajiagha@umd.edu}}
\date{}
\begin{document}
\maketitle
\begin{abstract}
How well can one capacitated tree represent every cut of an undirected
graph on $n$ vertices? The vertices are leaves of the tree. After the
cut is specified we may place the internal vertices on either side.
We require that the tree never underestimate a cut and measure its
quality by the largest multiplicative overestimate. We prove that the optimal worst-case quality
is $\Theta(\log n)$. For the lower bound, a fixed list of linearly many
minimum cuts for one terminal pair suffices, even against a distribution
of dominating trees. For the upper bound, we minimize a potential over
binary trees and show that a poorly represented cut would decrease it.
We also give a randomized polynomial-time construction of quality
$O(\log n\sqrt{\log\log n})$ and a deterministic one of quality
$O(\log n\log\log n)$. The randomized construction uses conditional
relative entropy to bound two costs separately, the boundary of a set
and the edges cut within it. For any fixed rational exponent $\xi$ strictly between zero and one,
a deterministic algorithm achieves logarithmic quality in time
$2^{\lceil n^\xi\rceil}$ times a polynomial in the input length. A first draft of this paper appeared on Hexagon \url{https://hexagonmath.org/2612.06977v1} on Dec 24, 2026.
\end{abstract}

\section{Introduction}
We must replace a network by a single tree before learning which
vertices to separate. How much can that restriction cost? We show
that the worst loss is logarithmic. One application is rounding
a fractional perfect matching. A single tree lets us choose one
matching that simultaneously respects all cuts, provided we may
use edges outside the fractional support.

A distribution can give a good expected answer to every fixed query
even when each sample answers some query poorly. On the unit complete
graph on $n$ vertices, choose a uniform vertex as the center of a
star with edge capacities $n-1$. Each star dominates since the
vertices opposite the center pay their full degrees. The center lies on a
specified side of size $s$ with probability $s/n$. In that case
$n-s$ star edges cross, and otherwise $s$ cross. Thus its expected
cost is $2s(n-s)(n-1)/n$, at most twice the graph cut $s(n-s)$.
Yet isolating the center costs $(n-1)^2$ against $n-1$ in the graph.
To represent the center by a leaf, attach it to its former position
by an edge heavier than all other edges combined.

\paragraph{The guarantee.}
Let $G=(V,E)$ be a finite simple undirected graph on $n$ vertices,
at least two unless stated otherwise. Capacities $c$ are nonnegative
reals, zero on nonedges. For an edge set $F$ write $c(F)=\sum_{e\in F}c(e)$
for its capacity, counting each edge once. For $S\subseteq V$,
let $\delta_G S$ be the edges with exactly one endpoint in $S$ and
$g_G(S)=c(\delta_G S)$ their capacity. In a finite tree $T$ with
capacities $c_T$ under the same conventions, identify $V$ bijectively with its leaves
(degree-one vertices or the sole vertex). All other vertices are
Steiner vertices. Over colorings $x:V(T)\to\{0,1\}$ extending the
membership bits of $S$, let $\kappa_T(S)$ be the minimum cost
$\sum_{uv\in E(T)}c_T(uv)\,\mathbf 1[x(u)\ne x(v)]$, charging
each edge with unlike endpoint bits.
A \emph{tree cut sparsifier} of quality $\alpha$, a real factor at least
one, must satisfy
\begin{equation}\label{eq:target}
             g_G(S)\le\kappa_T(S)\le\alpha\,g_G(S)
                  \qquad(S\subseteq V).
\end{equation}
We say that $T$ \emph{dominates} $G$ if the first inequality holds
for all $S$. The second limits the overestimate and forces zero cuts
to be exact. The tree may use edges outside the input.

\paragraph{Results.}
R\"acke and Shah~\cite{RS} give $O(\log n\log\log n)$ quality
existentially and $O(\log^{3/2} n\log\log n)$ in polynomial time.
Both bounds are recorded in the full version of~\cite[Table~1]{HMR}
and discussed in~\cite[p.~4]{HMRoracle}.
We close the existential gap and reduce the polynomial-time gap to
$O(\sqrt{\log\log n})$. For algorithms, vertices are
numbered from zero through $n-1$, and capacities are nonnegative
rationals encoded in binary. Each vertex has a length-delimited
adjacency list in strictly increasing neighbor order, empty for
isolated vertices. Each edge appears at both ends with the same
capacity. Thus the input bit length $\mathcal L$ is at least $n$.

Running times count bit operations on binary multitape Turing
machines, deterministic or using independent fair coins. For any
positive integer $k$ in unary, the randomized construction halts
within $\operatorname{poly}(\mathcal L+k+1)$ steps on every path
and succeeds with probability at least $1-2^{-k}$. For a failure
allowance $\delta\in(0,1)$ take $k=\lceil\log_2(1/\delta)\rceil$.
Rounding up bounds failure by $\delta$ and gives polynomial dependence
on $\ln(2/\delta)$. Logarithms are natural unless indicated.
In bounds covering small inputs we use $\log(2n)$ and $1+\ln\ln(2n)$, both positive
since $2n$ is at least four.
For any fixed rational exponent $\xi$ strictly between zero and one,
the notation $O_\xi$ allows dependence on that exponent.

\begin{theorem}[One tree for all cuts]\label{thm:summary}
The worst-case minimum quality in~\eqref{eq:target} is $\Theta(\log n)$.
A randomized algorithm gives quality $O(\log n\sqrt{\log\log n})$
in polynomial time with probability at least $1-\delta$.
A deterministic polynomial-time algorithm gives $O(\log n\log\log n)$.
For each fixed positive rational $\xi$ less than one, a deterministic
algorithm gives $O_\xi(\log n)$ in time
$2^{\lceil n^\xi\rceil}\operatorname{poly}(\mathcal L)$.
\end{theorem}

For Table~\ref{tab:results}, take an integer $r$ from two through $n$,
and let $q$ bound the element orders in the case of translation-invariant
capacities on a finite abelian group given by its operation table.
The thin matching row refers to thinness, the ratio of the number of chosen
edges across a cut to its fractional capacity, with zero crossings
required when the latter vanishes. For ordinal matching, $D$ bounds
the expected cost of the given rule relative to the optimum for
every metric consistent with the rankings.
\begin{center}
\refstepcounter{table}\label{tab:results}
\textbf{Table \thetable.} Each upper bound for a tree holds simultaneously for all cuts.\\[4pt]
\begin{tabular*}{\textwidth}{@{\extracolsep{\fill}}lll@{}}
\toprule
Result & Quality & Construction or test family\\
\midrule
Existence, Thm.~\ref{thm:arb1} & $O(\log n)$ & Binary hierarchy\\
Lower bound, Thm.~\ref{thm:diamonds}& $\Omega(\log n)$ & $O(n)$ minimum cuts\\
Deterministic, Thms.~\ref{thm:active-tree}, \ref{thm:scale}
& $O(\log n\log\log n)$ & Polynomial\\
Randomized, Thm.~\ref{thm:ent-tree}
& $O(\log n\sqrt{\log\log n})$ & Polynomial\\
Tradeoff, Thm.~\ref{thm:batch}
& $O\bigl(\log n\,[1+\log\frac{\log(2n)}{\log(2r)}]\bigr)$
& $2^r\operatorname{poly}(\mathcal L)$\\
Fixed exponent, Thm.~\ref{thm:batch}
& $O_\xi(\log n)$ & $2^{\lceil n^\xi\rceil}\operatorname{poly}(\mathcal L)$\\
\midrule
Via sparsest cut, Prop.~\ref{prop:descent}
& $O(\log^{3/2}n)$ & Deterministic, polynomial\\
Cayley graphs, Thm.~\ref{thm:cayley}
& At most $(q/2)\log_2 n$ & Polynomial, group table\\
Thin matchings, Cor.~\ref{cor:matching}
& General upper bounds & Extra pairs allowed\\
Ordinal matching, Cor.~\ref{cor:ordinal}
& $O(D\log^2 n)$ distortion & Deterministic rule\\
\midrule
Capacity reduction, Thm.~\ref{thm:scale}
& Constant factor loss & Polynomial overhead\\
Prediction, Props.~\ref{prop:proxy-limit}, \ref{prop:missed}
& A missed witness & Polynomial-size lists\\
Entropy, Prop.~\ref{prop:limitation}
& Sharp pointwise loss & Fixed regularizer\\
\bottomrule
\end{tabular*}
\end{center}
Our upper bound controls how often one graph edge can be charged
along a nested sequence of sets. For the lower bound we convert a collection of
optimal extensions into lengths on the proposed tree. Cycles in a
diamond graph force long edges at every scale. Can we attain logarithmic quality in polynomial time?
Propositions~\ref{prop:proxy-limit} and~\ref{prop:missed} show why
predicting every violating cut is too strong a requirement.
Proposition~\ref{prop:limitation} shows where a pointwise estimate
in the entropy argument is sharp. Neither rules out a better algorithm.
\section{Related work and the cut model}
\subsection{Three different requirements on a tree}
Gomory and Hu~\cite{GH} represent the minimum cut value between
each pair of vertices by a tree. The value for a pair is obtained
by minimizing over all bipartitions that separate that pair.
Our problem specifies the entire bipartition. A unit complete graph
makes the distinction explicit. A star with all edge weights equal
to the common degree is a Gomory--Hu tree, since every pair minimum
is exactly that degree and every star edge isolates a vertex.
Yet its center singleton has linear distortion, as in the introduction.
Our lower bound goes further. Even when the two distinguished terminals
are fixed and only graph-minimum bipartitions separating them are
queried, the loss can be logarithmic.

Allowing a sparse graph in place of a tree changes the answer again.
Bencz\'ur and Karger~\cite{BK} preserve all cuts within a prescribed
relative error by sampling and reweighting edges. The sampled cuts
need not arise from a laminar family. For a tree, rooting and removing
an edge gives a family of terminal sets any two of which are disjoint
or nested. Even allowing the Steiner vertices to change sides cannot
remove this restriction on the available edge cuts.

There are also important graph classes for which the tree restriction
is inexpensive. For a connected outerplanar graph with positive
integer capacities, Naves, Shepherd and Xia~\cite[Theorem~3 of the preprint]{NSX}
obtain a reweighted subtree with each cut between one fourteenth and
one times the input capacity. Multiplying all its capacities by
fourteen gives domination. Moving each original vertex to a new
pendant leaf with capacity greater than the total tree capacity forces
its former position to have the same bit in any optimum. This gives
constant quality in our model, even though the diamonds giving our
lower bound are themselves series-parallel graphs.

\subsection{Single trees and congestion}

\paragraph{One hierarchy.}
R\"acke~\cite{R02} introduced hierarchical decompositions for congestion
minimization. Bie\'nkowski, Korzeniowski and R\"acke~\cite{BKR} and
Harrelson, Hildrum and Rao~\cite{HHR} gave polynomial constructions.
These early results treat multicommodity demands. In particular, they
preserve cuts because a flow between the two terminal classes decomposes
into demands between pairs from different classes. R\"acke and
Shah~\cite{RS} treated cuts directly and related the question to
minimum-cut linear arrangement. Table~\ref{tab:prior} separates these
two types of guarantee. Our algorithms use the freedom to assign a
different bit to a branching vertex for different terminal colorings.
We make no claim about routing arbitrary commodities simultaneously.

\begin{table}[tb]
\refstepcounter{table}\label{tab:prior}
\textbf{Table \thetable.} Earlier bounds for one hierarchy.
The routing rows give multicommodity guarantees. The cut rows require
only single-commodity demands. Input models and running times
are those of the cited papers. For the earlier comparisons see also~\cite[Table~1 of
the full version]{HMR}.\par\smallskip
\begin{tabular*}{\linewidth}{@{\extracolsep{\fill}}llll@{}}
\toprule
Source & Guarantee & Quality & Construction\\
\midrule
R\"acke~\cite{R02} & Routing & $O(\log^3 n)$ & Existence\\
Bie\'nkowski et al.~\cite{BKR} & Routing & $O(\log^4 n)$ & Polynomial\\
Harrelson et al.~\cite{HHR} & Routing & $O(\log^2 n\log\log n)$ & Polynomial\\
R\"acke et al.~\cite{RST} & Routing & $O(\log^4 n)$ & Almost linear\\
Peng~\cite{Peng} & Routing & $O(\log^4 n)$ & Near linear\\
\midrule
R\"acke and Shah~\cite{RS} & Cuts & $O(\log n\log\log n)$ & Existence\\
R\"acke and Shah~\cite{RS} & Cuts & $O(\log^{3/2} n\log\log n)$ & Polynomial\\
Li et al.~\cite{LRW} & Cuts & $O(\log^{10} n)$ & Near linear\\
Agassy et al.~\cite{ADK} & Cuts & $O(\log^2 n\log\log n)$ & Near linear\\
Henzinger et al.~\cite{HMR} & Cuts & $O(\log^2 n\log\log n)$ & Near linear\\
Henzinger et al.~\cite{HMRoracle} & Cuts & $O(\log^{3/2}n\log\log n)$ & Fixed parameter\\
\bottomrule
\end{tabular*}
\end{table}

\paragraph{Quality and running time.}
R\"acke, Shah and T\"aubig~\cite{RST} and Peng~\cite{Peng} emphasize
construction time. Li, Rao and Wang~\cite{LRW} start with small clusters
and merge them from the bottom up. Agassy, Dorfman and Kaplan~\cite{ADK}
refine a partition to control the load on subcluster boundaries.
Henzinger, M\"unk and R\"acke~\cite{HMR} use a condition on the
routability of boundary demands. Both of the latter works reach
$O(\log^2 n\log\log n)$ in near-linear time. Agassy et al. present
the construction for unweighted graphs and describe its scope
as extending to polynomially bounded weights~\cite[Section~2]{ADK}.
Henzinger et al. count parallel edges explicitly~\cite[Section~2.1]{HMR}.

The last row of Table~\ref{tab:prior} uses a fixed positive value of the
parameter $\kappa$ in the subsequent sparsest-cut oracle of Henzinger,
M\"unk and R\"acke~\cite[Theorems~1 and 2]{HMRoracle}. Write $m$ for
the edge count and $\widetilde O$ for bounds suppressing polylogarithmic
factors. For inputs whose positive capacities can be scaled into
$[1,n^{O(1)}]$, they obtain quality
$O(\log n\log\log n\sqrt{(\log n)/\kappa})$ in expected time
$\widetilde O(m+n^{1+\kappa})$. The allowed range runs from a positive
constant divided by $\log n$ to a positive constant. Fixing $\kappa$
leaves the square root of $\log n$ up to a constant factor. Our
objective is quality in polynomial time. The optimization procedures
below can take much longer than the fast decomposition algorithms.

\paragraph{Why single-commodity congestion gives the same comparison.}
Identify $V$ with a set of distinct terminals in a finite simple
undirected network $H$ with nonnegative real capacities $c_H$.
A demand $d:V\to\mathbb R$ is a vector of signed injections summing
to zero. For each $S\subseteq V$ write $d(S)$ for its sum on $S$. Let $P$ be the set of
demands routable with congestion at most one. Thus a routing is an
antisymmetric flow $f$ on ordered vertex pairs with
$|f(u,v)|\le c_H(uv)$, the capacity constraint. Its net outflow
$\sum_{u\in V(H)} f(v,u)$ must be $d(v)$ at each terminal $v$ and
zero elsewhere. For $S\subseteq V$ let $b(S)$ be the minimum of
$g_H(U)$ over all $U\subseteq V(H)$ with $U\cap V=S$, so the cut
separates $S$ from the other terminals. The demand polytope and,
for each fixed $S$, its attained support value are
\[
 P=\{d:\ d(V)=0,\ |d(A)|\le b(A)\text{ for all }A\subseteq V\},
 \qquad \max_{d\in P} d(S)=b(S).
\]
The first identity is the transshipment form of max-flow min-cut,
obtained by adding a source for the supplies and a sink for the deficits.
The zero sum is conservation, and the absolute-value bound is the
cut constraint in both directions, minimized over the positions of the
nonterminals. For the last identity take a maximum flow from the first
terminal class to the second and retain its terminal injections.
Let $P_G$ use all vertices of $G$ as terminals and $P_T$ use the
leaves of $T$. Thus~\eqref{eq:target} is equivalent to
$P_G\subseteq P_T\subseteq\alpha P_G$, where the last set consists
of the vectors $\alpha d$ for $d\in P_G$. Indeed the cut constraints
give the inclusions, and taking the support values recovers both bounds.

A family $\mathcal F$ of subsets of $V$ is laminar if any two members
are disjoint or nested. Let $P_{\mathcal F}$ consist of the zero-sum
demands satisfying $|d(A)|\le g_G(A)$ for every $A\in\mathcal F$,
the graph cut constraints on this family. A laminar family is a
hierarchical congestion approximator of quality $\alpha$ if
$P_G\subseteq P_{\mathcal F}\subseteq\alpha P_G$.

On a tree satisfying~\eqref{eq:target}, reduce the capacities to their
canonical values as in Section~\ref{sec:canon}. This preserves
domination and cannot increase any extension cost. For an oriented
tree edge $uw$ let $A_{u\to w}$ be the terminals on the $u$-side.
Then $f(u,w)=d(A_{u\to w})$ by summing net outflows on that side.
Conversely, for any zero-sum demand these values satisfy the outflow
equations and give a feasible routing exactly when they respect the
edge capacities. Choosing the shore away from a fixed
root on every edge gives a laminar family $\mathcal F$. Its polytope
is exactly that of the canonical tree, since the edge constraints
are precisely the indicated cut constraints.

Conversely, augment any such approximator by deleting the empty set
and adding $V$ and all singletons. The resulting family remains laminar
and satisfies both inclusions since the added cuts are valid graph
inequalities. Join each proper member to its least strict superset in
the family and give the edge the graph cut capacity of that member.
Laminarity gives a unique parent, and the singletons ensure that the
leaves below each member are exactly its elements. Thus every nonempty
proper original member is a shore, every edge represents an augmented
member, and the canonical tree has the augmented family's polytope.
It therefore satisfies~\eqref{eq:target}.

\paragraph{From approximators to maximum flow.}
Sherman~\cite{Sherman} uses a congestion approximator to evaluate
the cost of routing the residual demand when improving an approximate
flow. Peng~\cite{Peng} obtains a near-linear running time by recursively
combining flow and tree construction with size reduction. For this
application one must charge for building and applying the approximator.
Our guarantee addresses the quality of the representation. Given our
tree, the net demands on all its shores can be evaluated by summing
in postorder. Suppress a degree-two
Steiner vertex $w$ with neighbors $u,v$ by replacing its two edges
with $uv$ of capacity $\min\{c_T(uw),c_T(wv)\}$. Opposite endpoint
bits force the cheaper crossing at optimum, and equal bits cost zero.
Thus every $\kappa_T(S)$ is preserved. The two outer shores are
complements, so the set of realized shores and canonicity are preserved
as well. After all suppressions each Steiner vertex has degree at
least three. The degree sum then gives at most $n-2$ Steiner vertices,
hence at most $2n-2$ vertices and $2n-3$ edges. Thus
evaluation takes a linear number of arithmetic operations after
construction. The bit cost also depends on the input numbers.

\subsection{Distributions, embeddings and rounding}
Fakcharoenphol, Rao and Talwar~\cite{FRT} give logarithmic expected
stretch for dominating tree metrics. Their use of random radii
and random orders of centers also underlies the elementary partition
argument in Section~\ref{sec:entropy-tags}. In that argument the
sets of possible centers depend on the required part size, and a
separate charge is needed if the two endpoints receive different
size bounds. The general relationship between probabilistic stretch
and congestion developed by R\"acke~\cite{R08} and Andersen and
Feige~\cite{AF} concerns distributions. Taking a single sample does
not in general commute with optimizing the terminal coloring.
\paragraph{Distributions and lower bounds.}
R\"acke's logarithmic congestion guarantee uses a convex combination of
decomposition trees~\cite[Theorem~4]{R08}. For each fixed cut, applying
the flow guarantee to the maximum flows between its sides in the
individual trees bounds the average tree cut value. Hajiaghayi~\cite{span}
obtains logarithmic expected cut distortion with a distribution supported
on spanning trees. His analysis sums logarithms of local size ratios
along a path. Here the comparable quantity is the decrease in cluster
size available to pay for separating edges \emph{in a single tree}.
The quantifiers in~\eqref{eq:target} are essential.

Agassy, Dorfman and Kaplan~\cite[Section~1]{ADK} discuss a grid
lower bound. The logarithmic lower bound for hierarchical congestion approximation
already follows from the oblivious-routing reduction
in~\cite[Corollary~7 of the full version]{HMR}. That argument
uses the recursive diamond graph. Our direct lower bound
restricts the tests to a linear list of minimum cuts for a single pair.
Gupta, Newman, Rabinovich and Sinclair~\cite{GNRS} used diamonds
against distributions of dominating tree metrics.
The spanning-tree lower bound in~\cite[Section~10.1]{span} also
uses diamonds. Its singleton cut test cannot work here. In a canonical
leaf tree, every singleton cut is exact by cutting the pendant edge
and applying domination. We allow arbitrary Steiner vertices.
We obtain a length on this tree from the extensions themselves and
need distance lower bounds only for particular pairs on cycles.

\paragraph{Layouts and simultaneous rounding.}
The minimum-cut linear arrangement problem is also called cutwidth.
It minimizes the largest capacity of a prefix cut over all vertex
orders. Replacing each prefix capacity by its tree extension cost
changes this maximum by a factor between one and the tree quality
for every order, hence also after minimizing over orders. The tree
objective allows a new extension at each prefix. Ordinary cutwidth
on all tree vertices uses one order of the Steiner vertices as well.
Bansal, Katzelnick and Schwartz~\cite{BKS} study the maximum and sum
of prefix costs simultaneously. Anand~\cite[Theorem~1.1]{Anand} gives
a deterministic $O(\log n)$ approximation for unweighted cutwidth. Approximating
that optimum does not provide a representation of every cut.
In the other direction, Haqi and Oveis Gharan~\cite{HOG} use one tree
to round a fractional perfect matching while controlling all its cuts.
Section~\ref{sec:application} spells out the consequences of our bounds.

\paragraph{Partitioning.}
Our randomized argument uses squared Euclidean distances satisfying the
triangle inequalities, as in the semidefinite approach of Arora, Rao
and Vazirani~\cite{ARV}. Chang, Naor and Ren~\cite{CNR} give a
square-root logarithmic approximation for nonuniform sparsest cut.
Section~\ref{sec:search} derives the guarantee from their random
zero set theorem using a finite choice of scales and applies it
to the potential of Section~\ref{sec:exist}.
For the stronger bound, the local objective has two different coefficients.
Separating the interior of a small part can be less expensive than
cutting its boundary. This leads to a different rounding question.

\subsection{Capacities and conventions}\label{sec:canon}
For a graph $F$ and a subset $U$ of its vertices, write $E(F)$ for
its edge set and $F[U]$ for the capacitated graph induced by $U$.
We retain the graph conventions of Section~1, discarding loops and
aggregating parallel edges. In cut functions we identify a
$\{0,1\}$-coloring with the set of vertices colored one.
For vertex sets $A,B$, let $c(A,B)$ denote the total capacity of edges
with one endpoint in $A$ and the other in $B$, counting each undirected
edge once even if the sets overlap. We use a vertex in place of its
singleton set and write the value of a vertex weight on a set for its
sum there, allowing weights in any additive commutative monoid.
A real-valued indicator of an event or a set is denoted by $\mathbf1$.

For a tree edge $f$ let $A_f$ be the terminals reachable from one
chosen endpoint after deleting $f$. Its \emph{canonical capacity}
is $g_G(A_f)$, independent of the choice since the other shore is
the complement. A tree has canonical capacities if it assigns this
value to every edge. Nonedges have capacity zero as before.
Any dominating tree must
give $f$ at least this capacity since the two constant bits on the
components define an extension cutting only $f$. Conversely route each
graph edge along its unique tree path. The load on $f$ is precisely
$g_G(A_f)$, since this path uses $f$ exactly for separated endpoints.
Every extension cuts every path joining opposite terminal bits at least
once. Canonical capacities therefore suffice for domination and minimize
the cost of every coloring, hence also every $\kappa_T(S)$, among
dominating assignments on the same tree with the same terminal leaves.

Root a nontrivial tree at an internal vertex. If the tree is a
single edge, subdivide it into two edges of the original capacity.
Minimization over the new vertex pays exactly the old cost because
different endpoint bits force one crossing and equal bits need none.
Suppress any nonroot Steiner vertex with one child. Its incident
edges define the same terminal split, so their canonical capacities
agree and the same calculation applies. The terminals are now the childless
nodes. Identify each node with the cluster $C$ of leaves whose paths
to the root contain it, counting a node as its own ancestor.
For a nonroot cluster $C$ the entering edge has canonical capacity
$B_C=c(C,V\setminus C)=g_G(C)$, since its shore is $C$ and the
edges leaving $C$ form its graph boundary. The root boundary is zero.
A graph edge $e$ with endpoints $a,b$ is \emph{first separated} at
their least common ancestor. We occasionally call such an edge fresh
there. It creates two boundary incidences $(a,e)$ and $(b,e)$ at
that split, each of weight $c(e)$. We can always work componentwise on
positive-capacity edges. When there are several components, take
a binary hierarchy on them and replace each leaf by the root of
the corresponding component tree. Use one terminal for a singleton
component. Every new connecting edge has canonical capacity zero
because it separates whole components. The minimum extension cost
therefore adds over the components, as does the graph cut.
A one-vertex graph needs only a single leaf. We use the convention that
a term of zero weight in an entropy sum is zero, including when the
displayed logarithm would otherwise be undefined.
\section{Our Approach and Techniques}\label{sec:approach}
\subsection{A potential for the whole tree}
Consider an edge whose endpoints lie on opposite sides of a cut.
At every ancestor of their least common ancestor the extension must
again decide which side to favor. Paying once per ancestor could cost
linear quality. Requiring every split to be balanced by cardinality
can also be expensive. Even a very small set can carry most of the
capacity to the exterior of its cluster.

Start with a binary tree. If we knew a cut with an expensive extension,
we could restrict the tree to each color and make the restrictions
siblings. Either root color cuts just one of the two incident edges, each
of capacity equal to the graph cut. This makes the cut exact. The
exchange also lifts every
edge with opposite colors, perhaps from a very small cluster. How
can we value the exchange before learning the coloring?

For a cluster $H$ with children $A,B$ let $w_H$ denote the capacity
first separated there. At a split of positive weight charge each such
edge, per unit of capacity,
\[
       \log(B_A/w_H)+\log(B_B/w_H)+40\log |H|.
\]
A zero-weight split costs nothing. The ratios compare the entire child boundary to the portion
created by the split. The last term rewards keeping edges in small
clusters. Each edge pays this charge just once.

Restricting to the two colors saves in the first two terms when the
fresh edges at a split have one color and much of the inherited
boundary has the other. A direct labeling argument bounds the
extension cost by a constant times the sum of these products of capacity
and boundary fraction and the original cut capacity.
There is an adverse effect. A bichromatic edge inside a cluster becomes
part of the boundary of both restricted clusters. We bound each
restricted logarithm by its tangent at the original child boundary.
In this upper bound the edge contributes at most its capacity times
the fraction of that boundary first separated at the parent.

To bound this sum of fractions we make the exchange in
Figure~\ref{fig:comb}. Let $P$ be the subtree at the bottom of a path,
and $A,B,C$ the successive side subtrees. A regrouping shortens the
path from $P$ and brings the side subtrees together.
\begin{center}
\begin{minipage}{\linewidth}\centering
\refstepcounter{figure}%
\begin{tikzpicture}[line cap=round,line join=round,thick]
\label{fig:comb}
\draw[ink] (0,0)--(.78,.63)--(1.56,0)
 (.78,.63)--(1.56,1.26)--(2.42,0)
 (1.56,1.26)--(2.37,1.89)--(3.5,0);
\draw[clay,line width=1.6pt] (0,0)--(.78,.63)--(1.56,1.26)--(2.37,1.89);
\foreach \a/\b in {0/0,.78/.63,1.56/1.26,2.37/1.89,1.56/0,2.42/0,3.5/0}
 \fill[ink] (\a,\b) circle(2.1pt);
\foreach \a/\b in {0/P,1.56/A,2.42/B,3.5/C} \node[below] at (\a,0) {$\b$};
\node[above] at (2.37,1.92) {original};
\draw[sea,->] (4.15,.85)--(5.61,.85);
\begin{scope}[xshift=6.1cm]
\draw[ink] (0,0)--(1.25,1.89)--(2.43,1.26)--(3.85,0)
 (2.43,1.26)--(1.97,.63)--(1.31,0)
 (1.97,.63)--(2.54,0);
\draw[clay,line width=1.6pt] (0,0)--(1.25,1.89);
\foreach \a/\b in {0/0,1.25/1.89,2.43/1.26,1.97/.63,1.31/0,2.54/0,3.85/0}
 \fill[ink] (\a,\b) circle(2.1pt);
\foreach \a/\b in {0/P,1.31/A,2.54/B,3.85/C} \node[below] at (\a,0) {$\b$};
\node[above] at (1.25,1.92) {regrouped};
\end{scope}
\end{tikzpicture}
\par\raggedright\textbf{Figure \thefigure.}
The highlighted path becomes one edge. Edges from $P$ to the other
three subtrees are now separated together, while edges between
those three meet in smaller clusters.
\end{minipage}
\end{center}
If no regrouping helps, the size savings on the right limit the sum
of the fractions on the left. The resulting bound has an endpoint
term involving the last boundary, which can be arbitrarily large relative to the first.
We stop randomly with probability depending on a discounted version of
the very fraction being summed. The endpoint term then occurs on both
sides and can be absorbed. This randomness only analyzes a fixed tree.

For each cut we need this estimate on a polynomial range of capacities.
Above this range restricting a cluster that contains both colors saves
enough in the size term to pay for the increase. Below it we use the
logarithm itself in place of its linear upper bound. The path may leave
and reenter the middle range arbitrarily often. The estimate compares
the first and last significant visits and pays even for the intervening
excursions.

\subsection{From local changes to a simultaneous guarantee}

For an efficient construction we build the hierarchy from the root down.
In a cluster of $N$ vertices assign each new part $D$ a power of two,
its \emph{tag}. The largest allowed tag is the largest power of two
at most $1+\lfloor\log_2(N/|D|)\rfloor$, a bound determined by
the shrinkage factor. Between
different parts of common tag $h$ we pay a fraction $1/h$ of the
capacity. Between different tags we pay full price.
Thus a partition into many tiny parts can be useful even if it
cuts substantial capacity.

\begin{center}
\begin{minipage}{\linewidth}\centering
\refstepcounter{figure}%
\begin{tikzpicture}[thick,line cap=round]
\label{fig:cost}
\fill[sea!5,rounded corners=8pt] (2.2,-.26) rectangle (8.8,2.1);
\draw[sea,rounded corners=8pt] (2.2,-.26) rectangle (8.8,2.1);
\foreach \x in {2.55,4.7,6.85}
 {\draw[ink!70,rounded corners=4pt,fill=white] (\x,.4) rectangle ++(1.6,1.20);
 \fill[ink] (\x+.38,.85) circle(2.2pt) (\x+1.2,1.17) circle(2.2pt);}
\fill[ink](.6,.85)circle(2.2pt);
\draw[clay,line width=1.4pt] (.6,.85)--(2.93,.85);
\draw[sea,line width=1.4pt] (3.75,1.17)--(5.08,.85);
\draw[sea,line width=1.4pt] (5.9,1.17)--(7.23,.85);
\draw[ink,dashed] (7.23,.85)--(8.05,1.17);
\node[above,clay] at (1.22,.88) {full};
\node[above,sea] at (5.5,2.10) {set being repartitioned};
\node[sea] at (4.43,.075) {$1/h$};
\node[sea] at (6.56,.075) {$1/h$};
\node[right] at (8.92,1.03) {one tag $h$};
\end{tikzpicture}
\par\raggedright\textbf{Figure \thefigure.}
The edge entering from the left can cost its full capacity. Each
solid interior edge joins two cells of the same tag and costs a
fraction $1/h$. The dashed edge stays within one cell.
\end{minipage}
\end{center}

Suppose a set accounts for a large fraction of the new boundary but
has a cheap cut inside the current graph. Replacing the partition on
this set can save the price of the old boundary there. We test this
separately on edges between tag classes and on edges within each class.
In the latter test a saving of one unit can stand for $h$ units of
boundary. This factor is safe. As long as both ends of a cut edge
descend together, the logarithmic size decreases telescope. Once
they part, the edge is never charged again as an internal edge.

Long paths along which cardinality hardly changes require another
argument. We first try to remove a small set with cheap boundary relative
to the exterior incidences it carries. A minimum cut finds such a set
with an extra property. Comparing it to each smaller set bounds newly
separated capacity on \emph{every} subset of the removed side.
We mark inherited incidences on this side inactive so each can pay for
this operation only once. Otherwise we balance either vertex count
or a mixture of count and exterior capacity. A child retaining almost
every vertex must then lose a constant fraction of the boundary.
A second potential handles interleavings of these operations.

The search time initially depends on total capacity divided by minimum
cut. We contract parts found at the scale of the heaviest edge and
attach each local tree to the quotient tree at a median for the exterior
capacities. For a fixed coloring, the quotient initially transmits
its cost unchanged. At the first level that cuts a part, only that
level and its successor need quantitative bounds. All deeper levels
together have negligible total capacity.

\subsection{Where the square root comes from}

A linear relaxation exposes two alternatives. Either thresholding already
gives an improvement, or the local metric is spread out. Grouping points
around centers then costs a constant per dyadic range of logarithmic
shrinkage. There are $O(\log\log N)$ ranges. This gives the deterministic
polynomial bound. With a budget of $r$ bits, we can instead guess the
colors of centers of large neighborhoods. A short list of covers suffices,
although the correct cover may depend on the unknown cut. A minimum cut
turns weak agreement with that cut into a change of partition. The
algorithm enumerates the bits only once per cover.

For the randomized bound we impose a positive semidefinite constraint.
The squared Euclidean distances still obey the triangle inequalities.
For each vertex choose a probability distribution on vertices favoring
nearby points. The distribution averaged over inputs must nearly reproduce
the original measure. Thus no set receives appreciably more mass than
its share under the prior. We achieve it by adjusting a common additive
cost for each possible output vertex.

The key is to penalize information revealed \emph{conditionally}.
Use nested partitions, revealing one cell at a time down a path.
At each level compare the distribution among the children with the prior
conditioned on their parent. Weight this relative entropy by the
reciprocal of the precision at that level. More precise levels cost less.
We construct the partitions so that retaining substantial variance in the
original vectors requires spending a constant amount of weighted
information. A large conditional likelihood ratio, combined with a
lower cutoff on the parent mass, then identifies a label that can
occur on only a small set of input vertices.

Figure~\ref{fig:cost} explains why two estimates are needed. For the
interior cost a perturbation of the optimizing distribution splits into
orthogonal martingale differences. The Hessian of the conditional entropy
controls the sum of their squared norms. For the boundary, randomly vary
the cost of each tag, using \emph{the same random variable} at every
level for that tag. Integration by parts expresses the change of the
scalar mass of a tag as a correlation with a function of its price.
These functions are orthogonal across tags, so Bessel's inequality
gives a second sum of squares. Cauchy--Schwarz now loses only the
square root of the number of ranges. A minimum cut prunes the instance before rounding, so either
output of the partition lemma gives a decrease. If the relaxation
lacks the required interior ball, no violating set exists.
\section{Logarithmic quality by minimizing a tree potential}
\label{sec:exist}
Work on a connected positive support with at least two vertices.
Let $W$ denote the total capacity and $\lambda$ the minimum nontrivial
cut value, which is positive by connectivity. A binary hierarchy is a
rooted tree with two children at each internal node. In a sum over
internal nodes $H$ we denote the two children by $A,B$ locally and
the capacity between them by $w_H$. For a hierarchy $T$ let $J(T)$ be
its boundary charge, $\Phi(T)$ its size charge, and $\mathcal A(T)$
their weighted sum. Omit terms of zero weight, including at splits
where $w_H$ vanishes. Explicitly,
\[
 J(T)=\sum_H w_H\log\frac{B_A B_B}{w_H^2},\qquad
 \Phi(T)=2\sum_H w_H\log|H|,\qquad
 \mathcal A(T)=J(T)+20\Phi(T).
\]
The first definition adds the two logarithmic boundary charges at
each split. The second counts the size term at both endpoints.
The last definition chooses the relative coefficient used below.
Both child boundaries contain all edges between the children, so
each term of $J$ is nonnegative.

We allow two operations, always restoring canonical capacities.
\begin{itemize}
\item \emph{Regroup a path.} Take a chain of successive ancestors
$P_0,\ldots,P_h$ of $h$ steps ending at the root. For each step $i$ write $A_i$
for the sibling of $P_i$ in $P_{i+1}$. Choose two indices $s,t$
in increasing order. Split $P_t$ into $P_s$ and the union of
$A_s,\ldots,A_{t-1}$. Combine these side subtrees in their original
order, starting with the first and successively adjoining the next
as a sibling. Figure~\ref{fig:comb} illustrates this change.
\item \emph{Separate two colors.} Give the terminals a nonconstant
binary coloring. Restrict the hierarchy to each color by deleting
the other leaves, removing empty subtrees and suppressing unary
vertices. Join the two restrictions below one new root.
\end{itemize}
Call a tree stable on paths if no regrouping lowers $\mathcal A$ by
more than $\lambda/1000$. Allowing slack here will also give a
polynomial-time reduction to sparsest cut.

\subsection{A path estimate independent of the capacity ratio}
For the chain just defined let $B_i$ be the boundary of $P_i$.
For each nonfinal index $i$ let $w_i$ be the capacity between
$P_i$ and $A_i$, and let $r_i$ be its fraction of $B_i$.
Thus step $i$ first separates its edges at $P_{i+1}$.
These fractions are defined because each proper nonempty cluster
has positive boundary.

\begin{lemma}\label{lem:discount}
In a tree stable on paths fix a positive number $k$. Let $I$ consist
of those nonfinal indices whose boundary lies in the closed interval
$[k/n^2,nk]$. Then
\[
                      \sum_{i\in I} r_i\le40\log(2n).
\]
The estimate bounds all visits together, by comparing the first
and last substantial visits in the argument below.
\end{lemma}
\begin{proof}
Write $m_i$ for $\log|P_i|$ and $d_i$ for the increase from $m_i$
to $m_{i+1}$. Each increase is positive by strict containment.
Fix a regrouping with endpoints $s,t$. Until the endpoint is
randomized, sums over $i$ range from $s$ through $t-1$.
For indices from $s$ through $t$ let $R_i$ be $P_i\setminus P_s$
and let $B'_i$ be its boundary. For each step from $s$ through
$t-1$ write $D_i$ for the boundary of $A_i$. Denote the contributions to $A_i$ from $P_s,R_i$ by $a_i,b_i$, respectively. Then
\[
 a_i=c(P_s,A_i),\qquad b_i=c(R_i,A_i),\qquad w_i=a_i+b_i .
\]
The first two definitions distinguish the bottom subtree from
the preceding side subtrees. The last identity partitions $P_i$
into those two sets. Let $F$ and $L$ be the sums of the $a_i$ and
$b_i$, respectively. For nonnegative numbers $x,y$ write $M(x,y)$ for the entropy increment
\[
                 M(x,y)=(x+y)\log(x+y)-x\log x-y\log y.
\]
This is the extra entropy from splitting one mass into two.

\paragraph{Change of the boundary charge.}
Write $\Delta$ for new value minus old value. Direct comparison gives
\begin{align}
 \Delta J={}&\sum_i b_i\log\frac{B'_i}{B_i}
  +\sum_i a_i\log\frac{B_s a_i}{F B_i}
  +\sum_i a_i\log\frac{B'_t a_i}{F D_i}
  +2\sum_i M(a_i,b_i). \label{eq:regroup}
\end{align}
For this identity first split each old coefficient $w_i$ into $a_i,b_i$
in both child logarithms. Replacing the denominators by these two
coefficients adds $2M(a_i,b_i)$. The surviving $b_i$ edges change
only their prefix boundary, giving the first sum. The $a_i$ edges
all move to the split of $P_t$ with weight $F$ and child boundaries
$B_s,B'_t$, giving the second and third sums. When $F$ vanishes
both sums with $a_i$ vanish. The first $b_i$ is zero because $R_s$
is empty. No split is introduced for this empty prefix. At the top,
if $F$ is zero, the new split has zero weight and its contribution
also vanishes.

The first sum is at most $B_s\sum_i r_i$. Indeed deleting $P_s$ can
increase the boundary by at most $B_s$, the logarithm of one plus
a nonnegative number is at most that number, and $b_i$ is part of
$w_i$. The second sum is nonpositive. For positive $F$ we have
\[
                  B_i\ge B_s-F+a_i\ge B_s a_i/F.
\]
The first inequality counts edges from $P_s$ leaving $P_t$ and
those going to $A_i$. The second follows because the difference
is $(B_s-F)(1-a_i/F)$, a product of nonnegative numbers.
The third sum is at most $F\log(1+B_t/F)$, interpreted as zero
at zero. Indeed $R_t$ sends $F$ to $P_s$ and at most $B_t$ outside
$P_t$, and $D_i$ includes the $a_i$ edges.

Finally,
\[
          \sum_i M(a_i,b_i)\le M(F,L)
               \le B_s[1+\log(1+L/B_s)] .
\]
The log-sum inequality gives the first bound by grouping each of
the two masses. For the second, expand $M(F,L)$ as
$F\log(1+L/F)+L\log(1+F/L)$. The second summand is at most $F$
by the logarithm bound. The first is increasing in $F$ by
concavity of the logarithm, and $F$ is at most $B_s$. Applying the
same monotonicity to the third sum of~\eqref{eq:regroup} gives
\[
 \frac{\Delta J}{B_s}
 \le \sum_i r_i+2+\log(1+B_t/B_s)+2\log(1+L/B_s).
\]
This adds the four bounds in~\eqref{eq:regroup} and divides by the
positive bottom boundary.

\paragraph{Savings in size.}
Let $\gamma_i$ be the decrease in the logarithm of the size at which
the $b_i$ edges are first separated. Use the following formula even
if there are no such edges. Write $\Delta\Phi$ for the new size charge
minus the old one. Then
\[
 \gamma_i=-\log(1-e^{m_s-m_{i+1}})\ge e^{m_s-m_{i+1}},
 \qquad \Delta\Phi/2=\sum_i a_i(m_t-m_{i+1})-\sum_i b_i\gamma_i .
\]
The first identity removes $|P_s|$ vertices from $P_{i+1}$,
and the inequality is the tangent bound on minus the logarithm
at one. The last identity moves the $a_i$ edges up to $P_t$
and accounts for the savings on the $b_i$ edges.
Let $X$ be the sum of $b_i\gamma_i$ divided by $B_s$ and
$d$ the total increase $m_t-m_s$. Thus
\[
 L/B_s\le e^d X,\qquad \log(1+L/B_s)\le d+X.
\]
For the first bound every $\gamma_i$ is at least $e^{-d}$.
For the second use $1+e^dX\le e^d(1+X)$, since $d$ is nonnegative,
and then the tangent bound for the logarithm. Stability gives
\[
       38X\le \sum_i r_i+2+10^{-3}+\log(1+B_t/B_s)+42d .
\]
Indeed the size term divided by $B_s$ is at most $40(d-X)$ since
$F$ is at most $B_s$. Combining with the preceding bound for
$\Delta J/B_s$ returns $2X+2d$ from the last logarithm and costs at
most $10^{-3}$ in slack since $B_s$ is at least $\lambda$.

\paragraph{Discounting the path.}
Let $z_i$ be $B_i/|P_i|$, including zero at the root, and
$\theta_i$ be $r_i e^{-d_i}$ at a step. Set $\varepsilon$ to $1/38$.
We obtain
\begin{equation}\label{eq:discountinterval}
 \sum_i\theta_i z_i
 \le z_s\left(1+2.001\varepsilon+\varepsilon\sum_i\theta_i
                       +2\sum_i d_i\right)+\varepsilon z_t .
\end{equation}
To see the bound, each summand on the left is
$(a_i+b_i)/|P_{i+1}|$ by cancellation. The $a_i$ terms sum to
at most $z_s$ and the $b_i$ terms to at most $z_s X$ by the lower
bound on $\gamma_i$. In the estimate of $X$, replacing $r_i$ by
$\theta_i$ loses at most $d_i$ since $r_i$ is at most one and
$1-e^{-d_i}\le d_i$ by convexity of the exponential.
The endpoint logarithm is at most $d+z_t/z_s$, by factoring out
$e^d$ as above. The combined coefficient $44/38$ of $d$ is less
than two. The empty interval also satisfies~\eqref{eq:discountinterval}
by nonnegativity.

Set $\beta$ to $1/4$. Starting at $s$, stop just before step $i$
with conditional probability $\beta\theta_i/(1+\beta\theta_i)$.
Stop at the root if all steps survive. For $i$ from $s$ through
$h-1$, let $p_{s,i}$ denote the probability of including step $i$.
Define the two expected sums $U_s,E_s$ by
\[
 p_{s,i}=\prod_{j=s}^i(1+\beta\theta_j)^{-1},\qquad
 U_s=\sum_{i=s}^{h-1}p_{s,i}\theta_i z_i,\qquad
 E_s=\sum_{i=s}^{h-1}p_{s,i}d_i.
\]
The product multiplies conditional survival probabilities from the
start through the indicated step. The next two definitions weight the
two sums in~\eqref{eq:discountinterval} by these probabilities.
The probability of stopping at the test just before step $i$ is $\beta\theta_i p_{s,i}$.
Thus the expected endpoint value is $\beta U_s$ since $z_h$ vanishes.
The sum of $p_{s,i}\theta_i$ over these steps is at most $1/\beta$
since stopping probabilities sum to at most one. Consequently
\[
 (1-\varepsilon\beta) U_s
 \le z_s(1+6.001\varepsilon+2E_s).
\]
This is the expectation of~\eqref{eq:discountinterval}, moving the
endpoint term to the left and using the bound on stopping probabilities.
Every $U_s$ before the root is positive since the final fraction is
one and its step has positive survival probability. Hence
\[
 \frac{z_s}{U_s}\ge
 \frac{1-\varepsilon\beta}{1+6.001\varepsilon+2E_s}
 \ge \tfrac34-2E_s .
\]
The first bound rearranges the expectation. For the second, the convex
reciprocal on the right has value greater than $3/4$ and derivative
greater than $-2$ at zero, by the specified constants. Use its tangent
there. Removing the first term and its survival factor now gives,
for $s$ before the final step,
\[
 U_{s+1}=(1+\beta\theta_s)U_s-\theta_s z_s,\qquad
 \log(U_{s+1}/U_s)\le-\theta_s/2+2\theta_s E_s .
\]
The identity factors the product at $s$ in every remaining term.
The inequality uses the tangent bound at one and the lower bound on
$z_s/U_s$, subtracting $3/4$ from $\beta$.

For a fixed $i$, the sum of $\beta\theta_s p_{s,i}$ from $s$ zero
through $i$ is $1-p_{0,i}$, since each summand is the difference of
two successive products with the empty product taken as one. Therefore
\[
 \sum_{s=0}^{h-1}\theta_s E_s
 \le \beta^{-1}\sum_{i=0}^{h-1}d_i\le4\log n.
\]
The first inequality exchanges the finite sums and uses the preceding
product identity. The second telescopes the size logarithms and uses
the value of $\beta$. For any two step indices $s,j$ in nondecreasing
order this proves
\[
        \sum_{i=s}^{j-1}r_i \le 2\log(U_s/U_j)+17\log n .
\]
Sum the logarithmic recurrence from $s$ up to but excluding $j$,
multiply by two and use the error bound four times. Replacing
$\theta_i$ by $r_i$ costs at most one more $\log n$.

\paragraph{First and last visits.}
Fractions smaller than $1/n$ contribute at most one since a path has
fewer than $n$ steps. If any indices in $I$ remain, let $s,j$ be the
first and last. We have
\[
 U_s\le(2+3\log n)nk,\qquad
 U_j\ge\frac{\theta_j z_j}{1+\beta\theta_j}
      =\frac{r_jB_j}{(1+\beta\theta_j)|P_{j+1}|}
      \ge\frac{4k}{5n^4}.
\]
The first bound uses the expectation estimate with $E_s$ at most
$\log n$ and $z_s$ at most $nk$. The second retains the first summand.
The equality cancels the size of $P_j$. The final bound uses the
retained fraction, the lower endpoint of the capacity range, the
upper bound $5/4$ on the survival denominator and at most $n$ leaves.
Their ratio is at most $5n^6$ since $2+3\log n$ is at most $4n$.
The preceding telescoping estimate thus costs at most
$2\log 5+29\log n$. Add one for the last fraction and one for small
fractions. This is within $40\log(2n)$ since $n$ is at least two.
All intervening fractions were nonnegative, so we did not need
membership in $I$ between the two visits.
\end{proof}

\subsection{A demand graph for a binary tree}
Fix a nonconstant terminal coloring, represented by the set $S$ of
vertices colored one. Let $k$ denote its graph cut capacity. At a split
$H$ write $c_H^j$ for the total capacity first separated there with
both ends of color $j$, for either bit $j$. Denote the remaining
bichromatic capacity there by $r_H$ and the smaller of $c_H^0,c_H^1$
by $m_H$. For a child $C$ write $e_C^j$ for its boundary capacity with
the inside endpoint of color $j$. Use the same convention at the root.
Write $\mathcal C_C$ for the following interaction at $C$ and
$\mathcal C$ for the total.
\[
  \mathcal C_C=\frac{c_H^0 e_C^1+c_H^1 e_C^0}{B_C},
  \qquad \mathcal C=\sum_{C\text{ nonroot}}\mathcal C_C .
\]
The first definition weights each monochromatic capacity by the
fraction of boundary of opposite color. The second adds the two
child contributions at every split.

We can measure this interaction up to a small additive error using
a demand graph $Z$ independent of the coloring. For a nonroot cluster
$C$ let $p_C$ denote the incidences in $C$ of edges first separated at
its parent, and $b_C$ all exterior incidences in $C$. For every ordered
pair of distinct vertices $u,v$ in $C$ add demand $p_C(u)b_C(v)/B_C$.
Forget orientations and add parallel demands over all $C$. Write $z(S)$
for the resulting demand cut.

\begin{lemma}\label{lem:directcoll}
For every such coloring,
\begin{equation}\label{eq:cert}
        \mathcal C\le z(S)\le\mathcal C+2k,\qquad
        \kappa_T(S)\le 30z(S)+6k .
\end{equation}
The first two comparisons isolate the monochromatic contribution
and the possible extra demand from the two ends of each cut edge.
The last bound follows by the top-down labeling below.
\end{lemma}
\begin{proof}
For each monochromatic fresh edge at $H$, the demand from its endpoint
in $C$ to the opposite color contributes exactly the corresponding
term of $\mathcal C_C$. All other contributions are nonnegative and
each bichromatic edge adds at most its weight at each endpoint, since
the boundary fractions sum to one. This proves the demand comparisons.

Give the root a fictitious parent with an arbitrary bit and edge
capacity zero. Given the incoming bit $l$, choose the bit $y$ of $H$
to minimize the local charge $I_H(y)$ given by
\[
 I_H(y)=B_H\mathbf1[y\ne l]+
       2\left(\sum_{C\text{ child of }H}e_C^{1-y}-e_H^{1-l}\right).
\]
This definition adds the cost of changing the bit to twice the change
in opposite-color boundary. At a leaf only the prescribed bit is
allowed. The boundary terms cancel between each node and its parent,
so the sum is the extension cost. A leaf contributes at most zero,
since a disagreement subtracts twice the incident capacity and pays
it once. At an internal node,
\[
       \sum_{C\text{ child of }H} e_C^{1-y}
          =e_H^{1-y}+2c_H^{1-y}+r_H .
\]
The identity counts inherited incidences once and the fresh edges
according to whether two or one of their endpoints disagree.

Take a bit $b$ maximizing $c_H^b$. Write $a$ for $c_H^b$ and $x$ for
$e_H^{1-b}$. When the incoming bit is $b$, keeping it costs
$4m_H+2r_H$ by the incidence identity. Otherwise
\[
 \min_y I_H(y)\le4m_H+2r_H+\min\{4a,\,4x-B_H\}.
\]
Keeping the incoming bit costs $4a+2r_H$, which is covered by the
first option. Switching to $b$ costs the second expression because
the opposite boundary changes from $B_H-x$ to $x$ before counting
new incidences. If $B_H$ is at least $4x$, the extra minimum is
nonpositive. If $a$ is at most $r_H$, it costs at most $4r_H$.
Otherwise each child boundary is at most $4x+3a$, by adding the
inherited capacity to the three types of fresh edge. Hence
\[
   \sum_{C\text{ child of }H}\mathcal C_C
           \ge \frac{ax}{4x+3a}\ge\frac{\min(a,x)}7 .
\]
The first bound keeps the terms involving $a$ and counts all inherited
opposite incidences. The next bounds the denominator by seven times
the larger argument. This pays the extra minimum with coefficient
28. Summing gives cost at most $28\mathcal C+4\sum_H m_H+6k$ since
each bichromatic edge is fresh once. Each $\mathcal C_C$ is a convex
combination of the two monochromatic capacities, so the two children
together contribute at least $2m_H$. Substituting this and the first
demand comparison proves the last assertion.
\end{proof}

\subsection{Separating the colors}
\begin{theorem}\label{thm:arb1}
Every undirected graph with nonnegative real capacities has one
canonical tree of quality $O(\log(2n))$. On connected positive
support it suffices to minimize $\mathcal A$ over binary hierarchies.
\end{theorem}
\begin{proof}
There are finitely many such hierarchies. We prove a quantitative
bound on the effect of separating the colors in any tree stable on
paths. Fix the coloring and notation of Lemma~\ref{lem:directcoll}.
For a cluster $C$ let $F_C$ be the bichromatic capacity internal to
$C$. Let $H_j$ denote the vertices of color $j$ in $H$. Let $D_H$ measure the size saving at
$H$ and $D$ the total saving on monochromatic edges. Thus
\[
 D_H=2\sum_{j\in\{0,1\}}c_H^j\log\frac{|H|}{|H_j|},
 \qquad D=\sum_H D_H .
\]
The first definition counts the decrease of the size term on same-color
edges at $H$ and the second totals it over internal nodes. Indeed a
positive monochromatic contribution still has two nonempty children
after restriction, so its least common ancestor becomes $H_j$.
Bichromatic edges move to the root. Consequently
\[
 \Delta\Phi\le-D+2k\log n,\qquad D_H\ge 2M(c_H^0,c_H^1).
\]
The first inequality charges each bichromatic edge at most twice its
weight times $\log n$. For the second apply the log-sum inequality
to the two monochromatic weights and the two vertex fractions in $H$.

\paragraph{One child.}
Fix a child $C$ of $H$. Write $a$ for the sum of its parent's two
monochromatic fresh weights, $w$ for $w_H$ and $r$ for $r_H$.
In the color-$j$ restriction an old split survives precisely when
both its children meet color $j$. Its two new children then have the
old child sets restricted to that color, even if intervening unary
nodes were suppressed. At a split that disappears, $c_H^j$ is zero
because there is no same-color edge between its children.
The boundary of the color-$j$ restriction of $C$ has weight
$e_C^j+F_C$, since it includes precisely its exterior incidences
and the internal edges changing color.
Before comparing charges let $L_C$ denote $\mathcal C_C$ plus the sum over colors of
$c_H^j\log((e_C^j+F_C)/B_C)$. The new root contributes
nothing to $J$ since both boundaries equal the separated weight $k$.
The change from the old child term to its two restrictions is
\begin{align*}
 &\sum_j c_H^j\log\frac{e_C^j+F_C}{c_H^j}-w\log\frac{B_C}{w}\\
 &\quad=\sum_j c_H^j\log\frac{e_C^j+F_C}{B_C}
       +M(c_H^0,c_H^1)+a\log(w/a)-r\log(B_C/w)\\
 &\quad\le -\mathcal C_C+L_C+M(c_H^0,c_H^1)+r .
\end{align*}
The equality inserts the denominator
$B_C$, then splits the old weight into $a$ and $r$ and the former into
its two colors. The inequality drops the last term, which is nonpositive
because $B_C$ contains $w$, and bounds $a\log(1+r/a)$ by $r$ using
the tangent at one.
We use two estimates for this remainder.
\[
 L_C\le aF_C/B_C,\qquad L_C\le a[1+\log(1+F_C/B_C)].
\]
For the first, replacing each logarithm by its argument minus one
cancels $\mathcal C_C$ exactly, since the two color incidences sum
to $B_C$. For the second, each incidence is at most $B_C$ and
$\mathcal C_C$ is at most $a$.

\paragraph{Three boundary ranges.}
For a child with $B_C$ greater than $nk$, the first estimate costs
at most $a/n$ since $F_C$ is at most $k$. If $F_C$ vanishes the cost is
nonpositive. Otherwise $H$ contains both colors and each logarithm
with a positive coefficient in $D_H$ is at least $1/n$, by applying
the tangent inequality to the proportion of a proper color class.
Thus each child costs at most half of $D_H$, and this range costs
at most $D$.

For $B_C$ below $k/n^2$ the second estimate gives
\[
        L_C\le(k/n^2)[1+\log(1+n^2)]\le (k/n^2)(1+n).
\]
For the first inequality use that $a$ is at most $B_C$ and the
function $x[1+\log(1+k/x)]$ increases for positive $x$ by
differentiation. For the second, $\log(1+n^2)$ is less than $n$
at two since the positive series for $e^2$ exceeds five. Thereafter
its derivative $2n/(1+n^2)$ is at most one by nonnegativity of
$(n-1)^2$. There are fewer
than $2n$ children in total, so this range costs at most $3k$.

For all remaining children replace $a$ by $w_H$ in the first
estimate. Each bichromatic edge contributes to $F_C$ precisely on the
ancestor chain from its old least common ancestor to the root, omitting
the root as a child. Its coefficients in this range are exactly the
fractions in Lemma~\ref{lem:discount}. This costs at most $40k\log(2n)$
in total. Hence
\[
 \Delta J\le-\mathcal C+2D+5k+40k\log(2n).
\]
The three ranges account for one $D$, $3k$ and the logarithmic term.
The entropy term occurs twice per parent and costs at most the other
$D$. The two copies of each fresh bichromatic weight sum to $2k$.
Combining with the bound on $\Delta\Phi$ gives
\begin{equation}\label{eq:descent}
 \Delta\mathcal A\le -z(S)-18D+[7+40\log(2n)+40\log n]k .
\end{equation}
Here the coefficient of $\Phi$ is twenty and replacing
$\mathcal C$ by $z(S)$ costs at most $2k$ by~\eqref{eq:cert}.
At a minimizer the left side is nonnegative for every coloring,
so $z(S)$ is at most the bracketed coefficient times $k$.
Lemma~\ref{lem:directcoll} proves the upper bound. Domination and
the reduction to positive components follow from
Section~\ref{sec:canon}. A constant coloring extends at zero cost.
\end{proof}

\paragraph{Computation.}
The proof selects a minimizer on a finite set. For rational capacities
one can clear denominators and compare products of rational numbers
raised to integer powers by exponentiating the scaled potential.
Both the family and the bit lengths can be exponential. The algorithmic
results below avoid this minimization.
\section{One pair and a linear list of minimum cuts}
\label{sec:diamond}
Let $D_0$ be a unit edge with a designated left and right endpoint.
For each positive integer $h$, build the diamond $D_h$ from two
parallel branches, each consisting of two copies of $D_{h-1}$ in
series. The branches share only the outer endpoints, have distinct
midpoints, and the copies are otherwise disjoint. Each edge has unit
capacity. We orient the copies from left to right only to describe paths.
All capacities and cuts are undirected. Write $s,t$ for the outer
endpoints and $m,n$ for the numbers of edges and vertices. In counting the levels let
$i$ denote the number of replacements already performed. For every nonnegative height $h$,
\[
      m=4^h,\qquad n=2+2\sum_{i=0}^{h-1}4^i=(2m+4)/3.
\]
The first identity quadruples the edge count at every step. The second
starts with the two endpoints and adds two vertices for each edge
replaced, starting with the single edge at level zero. The last sums
the geometric series.

\begin{theorem}\label{thm:diamonds}
For every positive height $h$ there is a list of at most $m/2$
minimum $s,t$-cuts of $D_h$ with the following property. For any
distribution on dominating trees, including a single tree, some cut
$X$ on the list satisfies
\[
        \frac{\mathbb E_T\,\kappa_T(X)}{g_{D_h}(X)}
                         \ge \frac{23}{108}(h+4).
\]
The expectation is over the tree distribution. The inequality charges
$23/108$ at each height plus four copies of this amount from the
shortest distances, using one law on cuts independent of the tree. All Steiner labels may be
optimized separately for each tree and cut.
\end{theorem}
\begin{proof}
A recursive copy of $D_j$ is a block of height $j$ and depth $h-j$,
the number of recursive steps from the outer block. For every
nonnegative height $h$, give $s,t$ the bits zero and one,
respectively. A block is active when its endpoints disagree.
Fill an inactive block with its common bit. In an active block of
positive height give the two branch midpoints distinct bits in a
uniformly random order, initially using independent coins.
There is then one active child in each branch and every active block
has endpoints in order zero, one. Thus there are $2^d$ active blocks
at each depth $d$ from zero through $h$, by doubling at every step.
At depth $h$ these are exactly the cut edges, so the resulting cut
$X$ has capacity $2^h$.
It is minimum since the graph has $2^h$ edge-disjoint forward paths.
Inductively pair the paths in the two copies in series and take
the union of the families on the two branches.

\begin{center}
\begin{minipage}{\linewidth}\centering
\refstepcounter{figure}%
\begin{tikzpicture}[line width=1pt,line cap=round]
\label{fig:diamond}
\foreach \shift/\bit/\other in {0/0/1,6.6/1/0}{
\begin{scope}[xshift=\shift cm]
\draw[ink!55] (0,0)--(2.05,1.05)--(4.1,0)--(2.05,-1.05)--cycle;
\ifnum\bit=0
\draw[clay,line width=2pt] (0,0)--(2.05,-1.05) (2.05,1.05)--(4.1,0);
\else
\draw[clay,line width=2pt] (0,0)--(2.05,1.05) (2.05,-1.05)--(4.1,0);
\fi
\foreach \a/\b/\c in {0/0/0,4.1/0/1,2.05/1.05/\bit,2.05/-1.05/\other}
\node[draw=ink,circle,inner sep=2pt,fill=white] at (\a,\b) {\c};
\end{scope}}
\node at (5.35,0) {or};
\end{tikzpicture}
\par\raggedright\textbf{Figure \thefigure.}
The two choices in an active block. The thick sides are the two
active children. The transitions in the two branches occur in
opposite halves, a dependence used in the distance estimate.
\end{minipage}
\end{center}

\paragraph{Disagreement on a cycle.}
For a block of height $j$, including a unit edge at height zero,
let $L$ denote the length $2^j$ of a forward path in it. The activity
probability is $L/2^h$ since each of the $h-j$ ancestors passes
activity to a specified child with probability one half.
Now fix a block of positive height and condition on activity. On each fixed
forward path there is a unique transition from zero to one, uniform
among the $L$ edges by induction on the height. For paths in opposite
branches the transitions lie in opposite halves, each order having
probability one half by
Figure~\ref{fig:diamond}. Conditional on this order, the positions
inside those halves are independent and uniform.

These two forward paths form a cycle of circumference $2L$. Round a
point at fraction $u$ along a unit edge to its forward endpoint with
probability $u$ and to its other endpoint otherwise. Round different
points independently of one another and of the coloring.
At a fraction $a$ along a path the resulting bit is one with
probability $a$, by linear interpolation of the uniform transition law.

For any cut law under which this block has positive probability of
activity and the stated conditional transition law holds, we claim
that points of circular distance at least $2L/3$ disagree after
rounding with probability at least $c_*$ conditional on activity,
for $c_*$ chosen as $23/36$. On the same path the order is preserved since the gap
exceeds one edge. The disagreement probability is the difference
in their coordinates, at least $2/3$. On different branches denote
the coordinates in increasing order by $a,b$ and their sum by $q$.
The distance condition puts $q$ in $[2/3,4/3]$, since the two arcs
have lengths $qL$ and $(2-q)L$. If both positions lie in the first
half, at most one bit is one, so the disagreement probability is $q$.
If both lie in the second it is $2-q$ by complementing. In the mixed
case one order forces disagreement and in the other order the two
independent one-probabilities are $2a$ and $2b-1$. Interpolation is
valid since each edge lies in one half. The average over orders is
\[
 \tfrac12+\tfrac12[2a+(2b-1)-4a(2b-1)]
 =3a+b-4ab=q+(2-4q)a+4a^2
 \ge q-(2q-1)^2/4\ge23/36 .
\]
The first equality expands the independent disagreement formula.
The second substitutes $q-a$ for $b$. The first inequality drops the
nonnegative square after completing the square in $a$. The last
takes the smaller endpoint value of the concave quadratic in $q$,
the same at both endpoints.

\paragraph{A length on the proposed tree.}
For positive $h$, fix a dominating tree with capacities $b_f$ on
edges $f$ and any cut law with the block activity probabilities and
conditional joint law of opposite-branch transitions above. Choose
a minimum extension of each cut in the law. Give $f$ length $\ell_f$
equal to $2^h$ times the probability that the extension cuts $f$.
Identify points at zero distance and let $d$ be the resulting tree
distance, with $d_e$ denoting the distance between the endpoints of
a graph edge $e$. For terminals $x,y$,
\[
           d(x,y)\ge 2^h\Pr[x,y\text{ disagree}].
\]
Indeed, disagreement requires at least one crossing on the path
between the terminals. Every $d_e$ is at least one by
the activity probability for a unit edge. Double counting gives
\begin{equation}\label{eq:diamond-cost}
 \frac{\mathbb E_X\,\kappa_T(X)}{2^h}
     =\frac1m\sum_f b_f\ell_f
     \ge\frac1m\sum_{e\in E(D_h)}d_e.
\end{equation}
The equality expands the expected optimal cost and uses $4^h$
edges. The inequality replaces each $b_f$ by its canonical lower
bound, then sums lengths along the paths of the graph edges.

In every positive-height block, take any two forward paths in
opposite branches. Map each unit edge of their cycle to its tree
path at constant speed.
The images of three equally spaced points have a common median, the
point where their three pairwise paths intersect. Each of the three
closed arcs has connected image containing both endpoint images,
so it has a preimage of the median. Pick one such point on each arc.
Their three successive gaps sum to $2L$ and none exceeds $4L/3$,
since a gap spans at most two adjacent arcs. A largest gap and its
complement therefore both have length at least $2L/3$. Its two ends
map to the same point. They lie on distinct unit edges $e,f$,
choosing either incident cycle edge at a vertex.

Round the two points as above. For the first, at fraction $u$ on $e$,
the expected distance to the common image is $2u(1-u)d_e$, by summing
the two rounding outcomes. It is at most $d_e/2$ since the product
is maximized at one half. The analogous bound holds for $f$. Hence
\[
                 (d_e+d_f)/2\ge 2^h(L/2^h)c_*=Lc_* .
\]
The inequality combines the triangle inequality through the common
image with the disagreement estimate, multiplied by the probability
of activity. The equality cancels the normalization. The selected
points may depend on the tree lengths but these are determined by the
law, before a fresh cut is drawn.

\paragraph{Summing over scales.}
Let $A_*$ be $3/(2c_*)$, namely $54/23$. For nonnegative $x$ use the weight $w_L(x)$ given by
\[
                   w_L(x)=\min(2L,A_*x)-\min(L,A_*x).
\]
This is the portion of the interval $[L,2L]$ below the scaled
distance $A_*x$. The selected edges contribute at least $L$ together
since their scaled lengths sum to at least $3L$. If either reaches $2L$
it contributes $L$ alone. Otherwise subtracting $L$ from each scaled
length gives a lower bound on the sum.

Within each block the $L$ edge-disjoint forward paths cover all
$L^2$ unit edges. Pairing across branches gives $L/2$ cycles.
There are $m/L^2$ blocks at this height, so the contribution of this
height is at least $m/2$. Summing over $L$ from two through $2^h$
in powers of two gives
\[
 hm/2\le\sum_e\bigl[\min(2^{h+1},A_*d_e)-\min(2,A_*d_e)\bigr]
            \le A_*\sum_e d_e-2m.
\]
The first inequality sums the $h$ contributions and telescopes the
adjacent intervals. The second drops the upper truncation and uses
that every $d_e$ is at least one and $A_*$ exceeds two.
After division by $m A_*$ the lower bound is $(h+4)/(2A_*)$.
Equation~\eqref{eq:diamond-cost} proves the claimed average.

\paragraph{A list of linear size.}
At depths $d$ from zero through $h-1$, label the active blocks by
branch words
$p\in\{0,1\}^d$, since each branch contains exactly one active child.
Use independent fair bits $A_0,\ldots,A_{h-1},B_0,\ldots,B_{h-2}$,
with the second list empty at height one. In this paragraph these
letters denote bits only. At the block indexed by $p$ use the bit
\[
                      c=A_d+\sum_{i=1}^d p_i B_{d-i}\pmod 2 .
\]
This defines the coin using all branch positions, numbered from one.
Give midpoint $b\in\{0,1\}$ bit one exactly when $b=c$. Thus the
active child in branch $b$ is the first half when the bits agree
and the second otherwise.
On two fixed word paths of length $h$, any set $Q$ of distinct queried
proper prefixes receives independent fair bits, so each answer pattern has
probability $2^{-|Q|}$.
Keep one row of this binary linear system per depth and replace the
other, when present, by the difference of the two rows. The kept
rows have distinct pivots $A_d$. If the paths first differ at position
$j$, the differences at depths from $j$ on have distinct largest
indices $d-j$ among the $B$ variables, each with coefficient one.
This proves full row rank. For a fixed block and a fixed pair of
forward paths, first trace the block's activity and then the transitions.
If the block is inactive, stop at the first ancestor that sends
activity elsewhere. Otherwise each path follows the active half of
its current branch, and hence queries one additional bit per depth.
The two sequences extend the same ancestral prefix. Fix any possible
transcript of this exploration. Prescribing its answers forces the same
queries by induction, since the next query is determined by previous
answers. The queried words thus lie on at most two fixed word paths.
If there are $a$ distinct queries, the transcript has probability
$2^{-a}$ by full row rank, exactly as for independent fair coins.
Shorter paths cause no problem because a subset of independent rows
remains independent.

Use this smaller law from the outset to choose the lengths and
extensions. In particular, tracing any two fixed forward $s,t$-paths
determines the coloring on both paths, since inactive copies are
constant. The transcript argument therefore gives exactly the same
joint coloring law as independent coins, including all marginals
used in the cycle argument.
There are $2^{2h-1}$ seeds, half the edge count by the value of $m$.
Averaging the bound also over any distribution of dominating trees
now gives a single list member attaining at least that average.
\end{proof}

For any integer $n$ at least four, take the largest height $h$ with
$|V(D_h)|\le n$. Such an $h$ exists and is positive since $D_1$ has four vertices. Attach the remaining
vertices as leaves at $s$ by unit edges, giving them its bit in every
witness. The cuts stay minimum since their capacity is unchanged and
the disjoint paths persist. Forgetting the new terminals in a proposed
tree can only reduce the extension costs. The resulting tree still
dominates the old graph since any assignment to the forgotten terminals
pays at least the old graph cut. Prune the resulting nonterminal
leaves, which can copy the adjacent bit at zero cost. This preserves
the optimum with the new terminals free for every cut of $D_h$.
Consecutive diamond sizes grow by a factor of at most four by the
vertex count above, so $h$ is of order $\log n$ with absolute constants.
If $m'$ is the enlarged edge count, the same list has size at most
$m'/2\le (3n-4)/4<n$. The first comparison follows from the diamond
count since each new vertex adds only one edge, and the second follows
since $3n-4$ is smaller than $4n$. Thus for every distribution on dominating trees some
listed minimum cut has expected distortion at least $23(h+4)/108$,
hence at least $c\ln n$ for an absolute constant $c>0$.
\section{Choosing a partition and a size bound together}
\label{sec:entropy-tags}

A partition at an internal node has two consequences for a graph edge.
It can separate the endpoints now. If it keeps them together, it determines
the size of the next cluster in which the edge may be charged. We encode both
effects by assigning a number to each part. Small parts can have large
numbers. Separating two points in parts with the same large number will
be inexpensive in the objective used to choose the partition. The
conversion back to actual capacities will charge the edge for the
decrease in cluster size.

Let $V$ be a set of $N$ points, with $N$ an integer at least two.
Fix a probability measure $\mu$ on $V$ and a subset $Y$ of $V$.
All sizes and masses refer to this ambient set, even when partitioning $Y$.
For a nonempty part $D$ define its \emph{tag} to be a power of two
$t_D$ with nonnegative integer exponent, chosen subject to
\[
 t_D\le 1+\lfloor\log_2(N/|D|)\rfloor .
\]
This is the size constraint. The right side is at least one since $|D|$ is
at most $N$, and can only increase when the part shrinks. Thus the
tag one is always available. For a partition $P$ of $Y$ with such tags and two
points $x,y$ in $Y$, let $\pi_P(x,y)$ be zero if $x,y$ belong to the
same part, one if their
tags differ, and the reciprocal of their common tag otherwise.
We call this number the price of the pair.

A pseudometric is a symmetric nonnegative distance with zero diagonal
and the triangle inequality, allowing distinct points at distance zero.
Fix a pseudometric $d$ on $Y$ and a number $\rho$ strictly between zero
and one. Assume every closed unit ball in $Y$ has $\mu$-mass at most
$\rho$. Give each unordered pair $xy$ in $Y$ a nonnegative weight $c_{xy}$.
Let $M$ be the least positive integer for which
\[
 2^{2^{M+1}}\ge N .
\]
This stopping condition makes the last group of centers in the proof
cover all the points. Taking two binary logarithms shows that $M$ is
of order at most $1+\ln\ln(2N)$.

\begin{lemma}\label{lem:entropy-tags}
There is a distribution on partitions $P$ of $Y$ in which every part
has $\mu$-mass at most $\rho$ and obeys the size constraint. For each
pair $x,y$ it satisfies
\[
 \mathbb E\,\pi_P(x,y)\le 12M d(x,y).
\]
The estimate adds the probability of distinct tags to the discounted
probabilities of separation at equal tags. On rational input one can
deterministically find, in polynomial time, one such partition with
\[
 \sum_{xy}c_{xy}\pi_P(x,y)\le 12M\sum_{xy} c_{xy}d(x,y).
\]
This follows by conditional expectations applied to the weighted sum,
as detailed below. A strict unit-ball mass bound gives the same strict
bound on every output part.
\end{lemma}

\begin{proof}
Use the empty partition if $Y$ is empty. Otherwise the first step is to
choose centers \emph{before} choosing a common radius for all the groups.
This order lets us vary the radius while retaining a cardinality bound
on the points missed by all earlier groups.

\paragraph{A covering property at every radius.}
Fix a positive integer $k$ at most $N$. Initially all points in $Y$
are unmarked. While at least $k$ remain unmarked, choose a center in
$Y$ minimizing the distance to its $k$th nearest unmarked point, allowing
marked centers. This is the least radius whose closed ball contains
at least $k$ unmarked points, counting tied points separately.
Record this distance and mark every point in the closed
ball at this radius. Use a fixed ordering to break ties. Keep the
set $C$ of selected centers, ignoring repetitions. There are at most
$N/k$ steps, since each marks at least $k$ new points. Thus $C$ has
at most $N/k$ elements even if a center is selected at several radii.

For every nonnegative radius $r$, remove all closed radius-$r$ balls
about $C$. Each radius-$r$ ball centered anywhere in $Y$ contains fewer
than $k$ remaining points. To see this, the recorded radii cannot
decrease, since deleting unmarked points cannot decrease a $k$th
distance. After the initial steps with recorded radius at most $r$,
no such ball contains $k$ unmarked points, by the choice of the next
center or the stopping rule. Every point marked in those steps is
removed by the specified balls about $C$.

\paragraph{Groups and assignment.}
For each integer $j$ from zero through $M-1$, choose a tag $h_j$ and a
count $k_j$ by
\[
 h_j=2^j,\qquad k_j=\max\{1,\lfloor N2^{-4h_j}\rfloor\}.
\]
The first definition doubles the tag at each group. The second makes the
logarithm of the number of centers proportional to that tag or smaller.
Run the covering procedure from the original unmarked
set for each count and denote the resulting set by $C_j$. It can be
empty. The last count is one, since four times the last tag is
$2^{M+1}$ and the stopping condition bounds $N$ by two to that power.
Thus even the radius-zero balls of the last group cover $Y$.
For each nonempty group,
\[
 \ln |C_j|\le\ln(N/k_j)\le (4h_j+1)\ln 2\le 4h_j .
\]
The first bound counts the marked points. For the second, rounding
a number at least one down loses at most a factor of two, and a smaller
number is replaced by one. The last uses that every tag is at least
one and five times the natural logarithm of two is less than four.

Draw $r$ uniformly on $[1/2,1]$. Independently of $r$ choose independent
uniform permutations of the center sets. Each point takes the first
group with a center within distance $r$, then the first such center
in that group's permutation. Points with the same group and center
form a part, with the tag of the group. For every such radius and
every choice of permutations all points are assigned, by coverage
in the last group. Each part lies in a closed unit ball, inheriting
its mass bound, including strictness. For a part $D$ in group $j$ after the
initial group, the covering property at the preceding group shows that $D$
has fewer than $k_{j-1}$ points. Indeed it lies in a radius-$r$ ball
and avoids all the preceding centers' balls at that radius. Consequently
the preceding count exceeds one and
\[
 |D|\le N2^{-2h_j}\le Ne^{-h_j}.
\]
The first inequality uses the formula for the preceding count and
the doubling of tags. The second uses that twice the natural logarithm
of two exceeds one. The first bound implies the size constraint,
and the second also gives the natural logarithm bound
$t_D\le 1+\ln(N/|D|)$ by taking logarithms. Both constraints hold
for the initial group by its tag of one.

\paragraph{The expected price.}
For fixed $x,y$ abbreviate their distance by $\delta$. If their tags
differ, some prefix of the groups covers just one of them at radius $r$.
For each nonempty union of centers in such a prefix the two distances
to the union differ by at most $\delta$, by the triangle inequality.
The exceptional radii therefore have probability at most $2\delta$ per
prefix, as the sampling interval has length one half. Summing gives
probability at most $2M\delta$ of different tags.

In a nonempty group $j$ let $m$ be its number of centers. Sort them
as $z_1,\ldots,z_m$ in increasing order of their smaller distance to
the two points, breaking ties arbitrarily. For rank $i$ write $a_i$
for that smaller distance and $b_i$ for the larger. If both points
use this group but get separated by its permutation, the first
center reaching either point reaches only one. For this center to
have rank $i$ it is necessary that
\[
 a_i\le r<b_i\le a_i+\delta.
\]
The first two comparisons say that the closed ball reaches the nearer
point and misses the farther one. The last is the triangle inequality.
Moreover the center must precede all centers of smaller rank in the
permutation, since they too reach at least one point. Each of these $i$ centers
is equally likely to come first, so the probability is $1/i$
independently of the radius. Hence the probability of the indicated
separation in group $j$ is at most
\[
 2\delta\sum_{i=1}^m\frac1i\le 2\delta(1+\ln m)\le 10h_j\delta .
\]
The sum ranges over the possible ranks, using the radius density two.
Integrating the reciprocal function bounds the harmonic sum after
its first term. The last inequality uses the logarithmic bound on
the size of $C_j$ and the lower bound one on $h_j$. Division by
$h_j$ and summation over groups add at most $10M\delta$ to the
different-tag cost, as claimed.

\paragraph{Choosing a partition deterministically.}
Split the radius interval at all point-to-center distances. In each
positive-length interval use its rational midpoint. Once the radius is
fixed, each point's group and eligible centers are fixed. For two points
in the same group, the first eligible center in the union of their two
lists is uniform on the union. The separation probability is therefore
the fraction of that union belonging to just one list. For different
groups the price is one. Choose a midpoint minimizing the resulting
expected weighted price, which cannot exceed its interval-length
average. Reveal one center at a time, always choosing a next center that
minimizes the conditional expected price. Once the revealed prefix reaches
either point the separation event is decided. Otherwise the same fraction
applies to the remaining centers. This computes the exact conditional
expectations in polynomial time. All radii, counts and rational sums have
polynomial bit length, since there are polynomially many terms and
the largest tag is of order at most $\log(2N)$ by minimality of $M$.
\end{proof}

\paragraph{Starting with a larger tag.}
Under the same hypotheses, use any positive number $g$ of groups
with tags $h_j=h_0 2^j$ for $j$ from zero through $g-1$, doubling
from a power of two $h_0$ at least one. Require that the last count
$\max\{1,\lfloor N2^{-4h_{g-1}}\rfloor\}$ be one, ensuring coverage,
and that every closed unit ball in $Y$ satisfy the binary size
constraint for $h_0$ with respect to $N$. The ball bound treats
the first group and the covering argument handles the rest. We do
not use the additional natural-logarithm bound for the first group
in this variant. The factor in the expected and deterministic
price estimates is twelve times the number of groups actually used.
The distribution has finite support since only the center orders and
the comparisons with finitely many distances matter. The same mass
bound, strict if given, holds throughout. On rational inputs the
deterministic algorithm runs in polynomial time for any fixed
polynomial bound on the largest tag in terms of $N$.

\section{Controlling the newly separated edges}
\label{sec:tagged}

Work at a single node with vertex set $V$ of size $N$ at least two.
Use only the induced simple undirected graph with edges $E$ and
nonnegative rational capacities $c$, extended by zero off $E$.
For a vertex set $U$ write $E[U]$ for the edges internal to $U$.
For $X$ contained in $U$ write $k_U(X)$ for the capacity between
$X$ and $U\setminus X$, and abbreviate $k_V$ by $k$. For a vertex
function we use its argument set to denote summation over that set.

Fix a rational probability measure $a$ on $V$ and use the constants
$p=9/10$ and $q=99/100$. These are, respectively, the largest mass
of a set for which we require a bound and the largest allowed mass
of an individual cell. Assume all atoms have mass at most $q$.
A \emph{legal} partition $P$ of any subset $Y$ of $V$ has cells of
mass at most $q$ with tags obeying the size constraint in
Section~\ref{sec:entropy-tags} for the ambient size $N$. Unless
otherwise specified, we partition all of $V$. For each nonnegative
integer $i$, put $L_i=2^i$, the tag with index $i$.
Write $U_i$ for the union of cells with this tag. For an edge $e$ with
ends $x,y$ use $\pi_P(e)$ for $\pi_P(x,y)$ and $c_e$ for its capacity.
Define the price
$F(P)$ of $P$ by
\[
 F(P)=\sum_{e\in E}c_e\pi_P(e).
\]
This definition weights each pair price by the capacity of its edge.
At a vertex $v$ let $s_P(v)$ count, with capacities, the edges from $v$
to other cells. This is the incidence of fresh edges at $v$. In
particular a fresh edge contributes twice its capacity to $s_P(X)$
when both endpoints lie in $X$.

\paragraph{Metric partition bound.}
For a rational factor $A$ at least one, consider the following guarantee.
For every subset $Y$ of $V$, pseudometric $d$ on $Y$ and positive real
radius $R$, suppose every closed radius-$R$ ball in $Y$ has $a$-mass
at most $q$. Then there exists a legal partition $P'$ of $Y$ with
\begin{equation}\label{eq:tag-metric}
 \sum_{e\in E[Y]}c_e\pi_{P'}(e)
   \le \frac{A}{R}\sum_{xy\in E[Y]}c_{xy}d(x,y).
\end{equation}
This holds for $A=12M$ by Lemma~\ref{lem:entropy-tags} with $M$
computed at the ambient size $N$. Indeed, apply the expected price
bound to $d/R$ with measure $a$ and weights zero on nonedges, and
choose an outcome of at most the expected price. For rational $d,R$
the lemma gives a deterministic polynomial-time algorithm.
Later we will replace the entire local test, so those variants need
only the certificates proved below.

\begin{lemma}[Incidence of newly separated edges]\label{lem:tag-fresh}
Fix a rational factor $A$ at least one satisfying \eqref{eq:tag-metric}
and a positive rational tolerance $\eta$. From any legal partition $P_0$,
Algorithm~\ref{alg:local} produces a legal partition $P$ of no larger price such that
for every set $X$ of $a$-mass at most $p$,
\begin{equation}\label{eq:tag-fresh}
 s_P(X)\le 10^5 A
 \left(k(X)+\sum_i L_i k_{U_i}(X\cap U_i)\right)+\eta .
\end{equation}
The sum uses nonempty classes. The estimate adds one test of edges
between different classes and one test within each class.
The returned partition also satisfies the individual inequalities
\eqref{eq:tag-certificate} for all these tests with tolerance
$\tau=\eta/(N+2)$, dividing the error budget among the tests.
Every edit preserves legality and decreases $F$ by at least
$\eta/[4(N+2)(1+\lfloor\log_2 N\rfloor)]$. Thus at most
$4(N+2)(1+\lfloor\log_2 N\rfloor)c(E)/\eta$ edits are needed,
since the initial price is at most $c(E)$.
Given a deterministic polynomial-time subroutine for
\eqref{eq:tag-metric} on rational data for the allowed pairs $(N,A)$,
the running time is polynomial in the binary input length, including
$P_0,A,\eta$, and in $\lceil c(E)/\eta\rceil$.
\end{lemma}

\begin{proof}
At the current partition take each of the following choices of a
domain $U$, a family of tested edges inside $U$, and a number $L$.
Let $s(v)$ be the capacity of tested edges incident to $v$ and write
$S$ for $s(U)$.
\begin{itemize}
\item Use the whole vertex set, all edges with different endpoint tags,
and the number one.
\item For each nonempty $U_i$ use that class, all its internal edges
with endpoints in distinct cells, and the number $L_i$.
\end{itemize}
Every tested edge has price $1/L$. The common tolerance $\tau$ in
the lemma covers at most $N+1$ tests. A \emph{witness} is a subset
$X$ of $U$ satisfying
\begin{equation}\label{eq:batch-cut}
       a(X)\le .9,\qquad s(X)\ge100AL k_U(X)+\tau .
\end{equation}
The first condition limits mass to $p$. The second asks that incidence
exceed a multiple of the internal cut by at least the assigned tolerance.
We will either improve the partition or exclude all witnesses
simultaneously. In the latter case, for every subset $Y$ of $U$ of
mass at most $p$ we can use the looser certificate
\begin{equation}\label{eq:tag-certificate}
 s(Y)\le1100AL k_U(Y)+\tau .
\end{equation}
Indeed absence of a witness gives this with coefficient $100$ in place
of $1100$, and cut capacities are nonnegative.

\paragraph{How to change the partition.}
An \emph{edit} replaces the partition on a subset $Y$ of $U$ by new
legal cells and restricts all previous cells to the complement, retaining
their tags and deleting empty cells. Legality is preserved since
shrinking a cell cannot increase its mass or tighten its size bound.
Let $F_{\rm new}(Y)$ be the price of the new cells on $E[Y]$ alone,
and $\Delta$ the old total price minus
the new total price. Then
\begin{equation}\label{eq:batch-gain}
       4L\Delta\ge s(Y)-6Lk_U(Y)-4L F_{\rm new}(Y).
\end{equation}
To verify this, internal tested edges previously contributed at least
$(s(Y)-k_U(Y))/(2L)$, since each contributes two incidences and the
other tested incidences cost at most the boundary capacity in $U$.
Edges to $U\setminus Y$ can increase the price by at most $k_U(Y)$.
Edges leaving $U$ already have price one when there are any, since
then $U$ is an entire tag class. Edges
disjoint from $Y$ retain their prices. Subtracting the internal price
of the new cells and multiplying by $4L$ gives coefficients $2$ on
incidence and $-(2+4L)$ on the cut. Dropping one copy of the nonnegative
incidence and using that $L$ is at least one yields the stated inequality.

\paragraph{A common relaxation of the witness condition.}
For the current test, $A$ and $L$ are rationals at least one and
$\tau$ is a positive rational. Use a variable $z_v$ in $[0,1]$
for each $v$ of $U$ and a pseudometric
$d$ on $U$ taking values in $[0,1]$. Write $D$ for the sum of
$s(v)z_v$ over $U$ and $V_d$ for the sum of $c_{xy}d(x,y)$ over
$E[U]$. For a real $t$ write $(t)_+$ for its positive part.
Impose, for all vertices $i,j,v$ of $U$,
\begin{align}
 |z_i-z_j|&\le d(i,j),&
 \sum_{i\in U}a(i)z_i&\le .9,&
 D&\ge100AL V_d+\tau ,\label{eq:batch-lp}\\
 \sum_{i\in U}a(i)(z_v-d(v,i))_+&\le .9 z_v .
 \label{eq:batch-ball}
\end{align}
The first constraint makes $z$ Lipschitz with constant one. The second
and third relax the two witness conditions. The last limits the mass
near any vertex with positive $z_v$. Indeed, every witness gives a
feasible solution by taking $z$ to be its indicator and $d$ the absolute
difference of the indicator values. This gives the cut pseudometric,
so the first inequality is tight, the next two are exactly
\eqref{eq:batch-cut}, and the last has left side $a(X)$ inside the
witness and zero elsewhere.

Denote by $\mathcal R$ the bounded polytope obtained by introducing
one variable $w(v,i)$ in $[0,1]$ for each ordered pair in $U\times U$.
Require it to dominate $z_v-d(v,i)$ and use it in place of the positive
part in \eqref{eq:batch-ball}. This is exact under projection, since
the coefficients are nonnegative and the smallest allowed values
equal the positive parts. There are polynomially many rational linear
constraints of polynomial bit length, including the triangle inequalities.
If nonempty, $\mathcal R$ has extreme points, all rational of polynomial
bit length by the determinant bound. Rational linear programming~\cite{GLS}
thus excludes all witnesses by infeasibility or returns such a point
in deterministic polynomial time in the binary input length, including
$A,L,\tau$.

\paragraph{Converting a feasible point into progress.}
Fix a feasible $(z,d)$ for this test at the current legal partition.
We need \eqref{eq:tag-metric} only on subsets of $U$ with the restricted
distances and positive real radii.
For each $t$ in $[0,1]$ let $Y_t$ consist of the vertices of $U$ with
$z_v>t$, the strict upper level set. Let $T$ be the length of the
initial interval on which $a(Y_t)>q$, the condition that one cell
would have too much mass. Use zero for the empty interval.
Then $0\le T<1$ by nonnegativity of length and the mass constraint
in \eqref{eq:batch-lp}. Indeed, integrating $a(Y_t)$ counts each
vertex for its height, giving at least $qT$ and at most $.9$.
At thresholds from $T$ onward, form a single cell of tag one, or no
cell for the empty
set. Indeed monotonicity and the strict level-set convention ensure that
the mass bound holds even at $T$.

Suppose $T$ is positive. By finiteness the set of vertices with
$z_v\ge T$ has mass above $q$, since this set equals $Y_t$ immediately
to the left of $T$. Every closed ball in $U$ of radius $T/23$ has
mass below $q$. Otherwise it meets that set at a vertex $v$, since two
masses of at least $q$ sum to more than one. Every point of the ball
is then within $2T/23$ of $v$ by the triangle inequality. At this
vertex the last row of the relaxation would have left side at least
\[
 q(z_v-2T/23)\ge (21q/23)z_v>.9z_v .
\]
The first bound uses the lower bound $T$ on $z_v$, and the strict
comparison follows from $q$ being $.99$ and $z_v$ positive. This
contradicts \eqref{eq:batch-ball}. Hence for each $t$ below $T$ we
may apply \eqref{eq:tag-metric} to $Y_t$ at radius $T/23$, keeping
the original distances. The internal price is at most $23A V_d/T$,
since all edge lengths and capacities are nonnegative.

For each threshold let $\Delta(t)$ denote the resulting price decrease,
using a fixed tie rule depending only on $Y_t$. Thus $4L\Delta(t)$
is a step function and is integrable. We have
\[
 \int_0^1 s(Y_t)\,dt=D,\qquad
 \int_0^1 k_U(Y_t)\,dt
   =\sum_{ij\in E[U]}c_{ij}|z_i-z_j|\le V_d .
\]
A vertex belongs to the level set for length $z_v$, proving the first
identity. The second counts each edge for the length between its
endpoint values. The bound is the Lipschitz constraint.
Integrating \eqref{eq:batch-gain} now gives
\begin{equation}\label{eq:tag-lp}
  \int_0^1 4L\Delta(t)\,dt
  \ge D-6LV_d-92ALV_d\ge \tau .
\end{equation}
For the first inequality the internal price is zero on the final
interval, and integrating over the initial one cancels the denominator
$T$. If the initial interval is empty the term can be omitted altogether.
For the second inequality use \eqref{eq:batch-lp} and the fact that
$6+92A\le100A$, which follows from the lower bound one on $A$.
Thus some threshold in $[0,1]$ gives a legal edit on $Y_t$ decreasing
the price by at least $\tau/(4L)$.

\begin{procedure}{Partition for a prescribed measure}\label{alg:local}
\item Start with $P_0$ and the rational parameters $A,\tau$ of
Lemma~\ref{lem:tag-fresh}. Form the whole-set test and one test for
each nonempty tag class.
\item For each test solve \eqref{eq:batch-lp}--\eqref{eq:batch-ball}
by rational linear programming. On infeasibility continue to the
next test. If every test is infeasible, return the partition.
\item At a rational feasible point $(z,d)$, try each midpoint $t$ between
successive distinct breakpoints among zero, one and the heights in $U$.
If the strict upper level set $Y_t$ has mass at most $q$, use a single
cell of tag one or no cell if empty. Otherwise use \eqref{eq:tag-metric}
on $Y_t$ with distances $d$ and radius $T/23$. Here $T$ is the largest
positive height for which the vertices at or above it have mass above $q$.
\item Apply any edit of largest decrease among these midpoints and
restart with the new partition.
\end{procedure}

Between consecutive breakpoints the edited set is fixed and so is the
partition chosen by the fixed tie rule. Hence Algorithm~\ref{alg:local}
realizes the averaging bound in \eqref{eq:tag-lp}. The decrease has the
claimed lower bound because $L$ is at most $1+\lfloor\log_2 N\rfloor$
by the size constraint. The price lies between zero and $c(E)$, so the
number of restarts is polynomial in $N$ and $c(E)/\eta$. Each restart
uses only the original graph, the prescribed parameters and the current
partition with integer tags. Thus the rational coefficients do not grow
across restarts. At termination apply \eqref{eq:tag-certificate} to $X$
in the whole-set test and to $X\cap U_i$ in each internal test. These
edge families partition the fresh edges. Adding their bounds gives
\eqref{eq:tag-fresh}, since $1100$ is below $10^5$ and the tolerances
sum to at most $\eta$.
\end{proof}

\paragraph{What the rest of the construction needs.}
Let $W$ be the total capacity and $\lambda$ the minimum nontrivial
cut capacity of the connected input in Section~\ref{sec:active}.
At a node of total capacity at most $W$, fix rational $A$ at least one,
positive rational $\eta$ and a legal initial partition $P_0$. Let
$P_*$ be the positive value of a fixed polynomial in the input length
and $W/\lambda$. Suppose that for every legal partition and each
local test on $U$, an alternative procedure returns
\eqref{eq:tag-certificate} with the same tolerance $\tau$ or makes a
legal edit on a subset of $U$ decreasing the price by at least $W/P_*$.
Then iterating from $P_0$ takes at most $P_*$ edits, since all prices
lie in $[0,W]$. The final partition has no larger price and satisfies
both the individual certificates and their sum \eqref{eq:tag-fresh}
by the same argument. This allows us to improve the dependence on $A$
without changing the tree construction.

\section{Building the hierarchy}
\label{sec:active}

For now let $G$ be a simple undirected graph on $n$ vertices, at least
two, with symmetric nonnegative rational capacities vanishing on loops
and nonedges. Assume the positive-capacity edges connect the graph.
Let $W$ be the total edge capacity and $\lambda$ the minimum cut
capacity over nonempty proper vertex subsets.
We first allow the running time to depend polynomially on
$W/\lambda$. Section~\ref{sec:scale} removes this dependence.
In every use of Lemma~\ref{lem:tag-fresh} choose the same tolerance
$\eta=\lambda/(10^5 n^3)$, so even the accumulated error can be paid
by a single nontrivial cut. Let $A(n)$ be a common upper bound, at
least one, on the local factors $A_N$, each at least one, over node
sizes $N$ from two through $n$.

There is a difficulty with balancing a partition by a mixture of vertex
count and exterior capacity. A child can retain almost every vertex by
losing some of the exterior capacity. New edges exposed at later steps
can restore that capacity. We separate the steps at which this can
happen from those that use the partition lemma.

\subsection{The two types of split}

For a cluster $H$ let $N$ be its cardinality. As before, $k_H(X)$
is the capacity from $X$ to $H\setminus X$ for subsets $X$ of $H$.
For $v$ in $H$, let $b_H(v)$ be the total capacity of edges from $v$
to vertices outside $H$, and let $B_H$ be $b_H(H)$. An incidence of
such an edge at $v$ is either active or inactive. Write $u_H(v)$ for
the active capacity at $v$, $U_H$ for its sum over $H$, and $I_H$
for the inactive capacity $B_H-U_H$. The root has no exterior
incidences. Whenever a split separates endpoints, both new exterior
incidences are active. Inherited incidences keep their status with
one exception given below. All these choices precede any terminal
coloring.

\paragraph{A split by minimum cut.}
At a nonsingleton cluster minimize the function $f_H$ on subsets
$Y$ of $H$, using $\gamma=1/100$ as a fixed discount on active capacity.
\begin{equation}\label{eq:active-peel}
 f_H(Y)=k_H(Y)-\gamma u_H(Y)+2\gamma U_H |Y|/N .
\end{equation}
The definition rewards active capacity on $Y$ and penalizes its size.
For this minimization use a source arc of capacity $\gamma u_H(v)$
and a sink arc of capacity $2\gamma U_H/N$ at each vertex, together
with the internal undirected edges. A source side containing precisely
$Y$ among the vertices of $H$ has cut value $f_H(Y)+\gamma U_H$,
since the source arcs are cut on the complement and the sink arcs on
$Y$.

The empty set gives zero. When the minimum is negative, take a minimizer
$Y$ and its complement $R$ in $H$ as the two children.
On $Y$ only, deactivate all inherited incidences. We call such a
split a \emph{peel}. It requires positive $U_H$ and a nonempty $Y$,
as otherwise the minimum could not be negative. Moreover
\[
 2\gamma U_H |Y|/N<\gamma u_H(Y)\le\gamma U_H,
 \qquad c(Y,R)<\gamma u_H(Y).
\]
The first bound drops the nonnegative cut term from
\eqref{eq:active-peel} at the negative minimum. The second uses
inclusion in $H$. The last instead drops the nonnegative size penalty
from the same negative value. Hence $Y$ has fewer than half the vertices
and
\[
 B_R=B_H-b_H(Y)+c(Y,R)\le B_H .
\]
The identity drops the old exterior incidences in $Y$ and adds the new
ones in $R$. The bound uses the strict cut estimate and the fact that
active capacity is part of total capacity.

\begin{lemma}[The smaller child of a peel]\label{lem:active-peel}
For a subset $Z$ of $Y$, denote by $q_Y(Z)$ the capacity between $Z$
and $R$. Then
\begin{equation}\label{eq:active-local}
 q_Y(Z)\le k_Y(Z)+\gamma u_H(Z)-2\gamma U_H|Z|/N .
\end{equation}
This is the optimality comparison that removes $Z$ from the minimizer.
In particular every subset $C$ of $Y$, including $Y$ itself, satisfies
\begin{equation}\label{eq:active-floor}
 B_C\ge 2\gamma (U_H/N)|C|.
\end{equation}
This lower bound follows by retaining the exterior incidences of $C$
in the original graph.
\end{lemma}
\begin{proof}
Passing from $Y$ to $Y\setminus Z$ changes the internal cut by
$k_Y(Z)-q_Y(Z)$, loses the reward on $Z$ and saves its size penalty.
The total change is nonnegative by minimality, giving
\eqref{eq:active-local}. For the second conclusion,
\[
 B_C=b_H(C)+k_Y(C)+q_Y(C)
 \ge \gamma u_H(C)+k_Y(C)-q_Y(C)
 \ge 2\gamma U_H |C|/N .
\]
The three terms count edges to the exterior of $H$, to $Y\setminus C$
and to $R$. Total inherited capacity dominates discounted active
capacity, and the last term is nonnegative before changing its sign.
The final inequality applies \eqref{eq:active-local} to $C$.
The estimate concerns the original graph, so no future change of
status affects it.
\end{proof}

\paragraph{An ordinary partition.}
When the minimum is zero, use Lemma~\ref{lem:tag-fresh} on the induced
graph of $H$, starting each run with singleton cells of tag one.
If $B_H$ is positive, first try the measure $a$ defined on subsets
$X$ of $H$ by
\[
 a(X)=\tfrac12\bigl(|X|/N+b_H(X)/B_H\bigr).
\]
This is the equal mixture of uniform mass and normalized exterior
capacity. Its atoms have mass between $1/(2N)$ and $3/4$ because
the first summand inside the parentheses is $1/N$ on a singleton
and the second lies in $[0,1]$. Accept the resulting partition $P$
if $F(P)\le B_H/1000$. This test limits the new exterior capacity
of a child retaining almost all the vertices. If the test fails,
or if $B_H$ vanishes, use a new partition for the uniform measure.
In both cases the accepted cells are the children.

\begin{procedure}{Constructing the tree on a connected graph}\label{alg:hierarchy}
\item Compute $\lambda$, fix the tolerance, and start at the full
vertex set. Stop at singleton clusters, making them terminal leaves.
\item At each remaining cluster $H$ minimize \eqref{eq:active-peel}.
For a negative minimum, split off a minimizing set and deactivate the
incidences inherited on that side.
\item Otherwise run Algorithm~\ref{alg:local} with the mixed measure
when defined. If this run is skipped or its price exceeds $B_H/1000$,
run it with the uniform measure instead. Split into the accepted cells.
\item In both cases activate both incidences of every newly separated edge,
attach every child with its canonical capacity, and recurse on the
children.
\end{procedure}

\paragraph{Why it is safe to discard the mixed partition.}
For any subset $X$ of mixed mass at most $9/10$, the mixed run gives
\[
 \sum_{v\in X}\sum_{\substack{e\in E[H]\\e\ni v}} c_e\pi_P(e)
 \le 2200 A(n) k_H(X)+\eta .
\]
Indeed, add the whole-set certificate \eqref{eq:tag-certificate}
to the internal certificates divided by the respective tags.
This prices every incidence exactly. The internal cuts use disjoint
subsets of the edges of the whole cut, contributing a second copy of
the coefficient $1100$. Division by tags at least one does not increase
the total tolerance. If $X$ has at most one tenth of the vertices but
at least one fifth of the exterior capacity, its mixed mass is between
$1/10$ and $11/20$, by the mixture formula. Both shores then have mass
at most $9/10$. Adding their bounds and dividing by two counts the
price once. If the mixed partition was discarded, we conclude
\begin{equation}\label{eq:active-fallback}
 |X|\le N/10,\quad b_H(X)\ge B_H/5
 \quad\Longrightarrow\quad B_H\le 2200000 A(n) k_H(X)+1000\eta .
\end{equation}
The two premises express precisely the size and capacity conditions
above. The conclusion multiplies the price bound by a thousand,
since the rejected price exceeded $B_H/1000$.

\paragraph{A child retaining almost all vertices.}
Call an ordinary descent to a child $D$ a \emph{large step} if $D$
contains more than $999/1000$ of the vertices of $H$. Only an accepted
mixed partition permits such a child, since the uniform mass cap is
$.99$. Then
\[
 b_H(D)\le .981 B_H,\qquad B_D\le .982 B_H\le .99 B_H .
\]
For the first comparison, twice the mixed mass is at most $1.98$,
from which we subtract the fraction of vertices retained by $D$.
For the second, the size constraint forces tag one on $D$, so every
edge from $D$ to the rest of $H$ contributes its full capacity to the
accepted price, at most $.001 B_H$. The last comparison rounds the
coefficient up. This controls a single step. The next lemma controls
the total number of such steps even if the boundary is replenished.

\subsection{Counting ordinary steps}

\begin{lemma}[Ordinary steps on a chain]\label{lem:active-chain}
Every root-to-leaf path has $O(\log n)$ ordinary steps.
\end{lemma}

\begin{proof}
Fix a path. The small side of a peel can transfer a large amount of
exterior capacity from active to inactive status, but it also gives a
permanent lower bound on the exterior capacity per vertex. Use this
lower bound as a unit in which to measure the inactive capacity.

For each cluster $C$ on the path let $D_C$ be the largest value of
$U_H/|H|$ over earlier peels at which the path took the smaller side.
If there were no such peels, take $D_C$ to be zero. Then
\[
 B_C\ge 2\gamma D_C |C|
\]
by \eqref{eq:active-floor} at the maximizing peel, or by nonnegativity
in the empty case. When $D_C$ vanishes there is no inactive capacity,
since only entry into the smaller side can create any. Define the
potential $\Psi_C$ of the cluster by
\[
 \Psi_C=|C|+I_C/D_C ,
\]
with the quotient taken as zero in that case. This potential begins at
$n$ and stays at least one. On an ordinary step or the larger side of
a peel, $D_C$ stays fixed and no new inactive incidence appears, so
the potential cannot increase. On the smaller side $Y$ at $H$,
\[
 \Psi_Y
 \le |Y|+I_H/D_H+|H|\le 2\Psi_H .
\]
For the first bound, old inactive capacity in $Y$ is at most $I_H$,
and its divisor cannot decrease. Newly inactive capacity is at most
$U_H$, and its divisor is at least $U_H/|H|$. The second bound uses
inclusion and the cardinality term in the potential. There are at
most $\log_2 n$ such increases, since each more than halves the size.

\paragraph{Blocks of comparable sizes.}
Mark every smaller side of a peel and every ordinary step that is
not large. Each marked step reduces size by a fixed fraction or
more, giving $O(\log n)$ marked steps. The remaining intervals
contain only large steps and larger sides of peels. Within each such
interval, skip the initial larger sides of peels and start a block
at the next large step. Extend the block while the current cluster
retains at least nine tenths of the size at the start of the block.
Count a step that would first violate this condition separately,
then repeat on the rest of the interval. Each such break consumes a
factor of at most $9/10$ in cardinality since the start of its block.
Consequently there are $O(\log n)$ breaks and blocks in total.

Let $H$ and $C$ be the initial and final clusters of a block with $r$
large steps. Throughout that block the value of $D_H$ stays fixed,
and $B_C\le (.99)^r B_H$ because large steps contract the boundary
by that factor and larger sides of peels never increase it. At $H$
the minimum in \eqref{eq:active-peel} was zero, since the first
step was ordinary. Apply this fact to $X=H\setminus C$, the set lost
during the block. Then
\[
 0\le f_H(X)\le (1+\gamma)B_C-\tfrac45\gamma U_H .
\]
The first inequality is minimality. For the second, the cut of $X$
in $H$ and the active mass $u_H(C)$ are each at most $B_C$. The
reward on $X$ subtracts $\gamma U_H$ less the retained reward, and
the size penalty gives back at most a fifth of $\gamma U_H$ by
the block definition.

Write $K$ for $5(1+\gamma)/(4\gamma)$ and $d$ for $-\ln(.99)$.
The preceding estimate gives $U_H\le K B_C$ by rearrangement.
Hence
\[
 I_H=B_H-U_H\ge (e^{dr}-K)B_C .
\]
The equality is the decomposition by status. The inequality uses the
boundary contraction and the bound on $U_H$. The cluster $C$ is
proper and nonempty, so $B_C$ is positive by connectivity.
If $D_H$ vanishes, $I_H$ also vanishes, and $r$ is bounded by
$(\ln K)/d$. Otherwise
\[
 \Psi_C\le (1+1/(2\gamma))B_C/D_H,\qquad
 e^{dr}\le K+(1+1/(2\gamma))\Psi_H/\Psi_C .
\]
For the first bound apply \eqref{eq:active-floor} to the size term
and bound inactive capacity by the whole boundary. For the second,
divide the lower bound on $I_H$ by $B_C$ and use the first comparison
together with $I_H/D_H\le\Psi_H$, obtained by dropping the cardinality
term. Since the potential cannot increase within a block, taking
logarithms bounds $r$ by a constant times $1+\ln(\Psi_H/\Psi_C)$.
The sum of these logarithmic drops is at most
$\ln n+(\log_2 n)\ln 2$, by the initial and final bounds on the
potential and the number and size of its possible increases. Adding
the marked steps and breaks proves the lemma.
\end{proof}

\subsection{Charging a fixed terminal cut}

\begin{theorem}[Construction with a capacity ratio bound]\label{thm:active-tree}
Algorithm~\ref{alg:hierarchy} constructs one canonical tree of quality
$O(A(n)\log n)$ simultaneously for all cuts. This requires
\eqref{eq:tag-metric} only for the uniform measure and, when $B_H$
is positive, the mixed measure on each nonsingleton cluster $H$.
If a deterministic polynomial-time subroutine supplies this guarantee
with polynomial-time computable factors $A_N$, take $A(n)$ to be their
maximum over sizes two through $n$. The construction then takes
deterministic time polynomial in the binary input length and $W/\lambda$.
\end{theorem}
\begin{proof}
Fix a nonconstant coloring of the terminals. We exhibit one extension.
For a bit $l$ and a cluster $H$ write $X_H(l)$ for the terminals of
$H$ disagreeing with $l$. For analysis assign the incoming bit $l$,
the color of the parent, the value $E_H(l)$ given by
\[
 E_H(l)=2b_H(X_H(l))+u_H(X_H(l)).
\]
Thus an exterior incidence at a disagreeing terminal contributes twice
its capacity, or three times if active. For the root use either bit as
the fictitious parent color. On giving $H$ color $y$, charge
\begin{equation}\label{eq:active-telescope}
 B_H\mathbf 1_{\{y\ne l\}}+
 \sum_{C\text{ child of }H} E_C(y)-E_H(l).
\end{equation}
The indicator is precisely the condition for cutting the incoming
tree edge. These expressions sum to the extension cost, since each
nonroot value cancels and the root value vanishes. At a leaf use the
prescribed terminal color. Its charge is nonpositive because any cut
incoming edge is paid for at least twice in the subtracted value.

\paragraph{A peel.}
Retain the incoming bit. Let $Z$ be the intersection of the smaller
side $Y$ with $X_H(l)$. All inherited terms cancel except that
deactivation on $Y$ subtracts $u_H(Z)$. Write $k_{\rm cross}$ for the
bichromatic capacity between $Y$ and its sibling. The total new
incidence at disagreeing terminals is at most $2q_Y(Z)+k_{\rm cross}$.
Indeed an edge with two disagreeing endpoints meets $Z$, and one with
just one disagreeing endpoint is bichromatic. Each new incidence is
active. Thus the charge is at most
\[
 6q_Y(Z)+3k_{\rm cross}-u_H(Z)
 \le 6k_Y(Z)+3k_{\rm cross}+(6\gamma-1)u_H(Z)
 \le 6k_Y(Z)+3k_{\rm cross}.
\]
The first comparison uses \eqref{eq:active-local}, dropping its
nonpositive size term, and collects the coefficient of $u_H(Z)$.
The second uses the choice of $\gamma$ below one sixth.

\paragraph{An ordinary node.}
Retain the incoming bit unless the mass of $X_H(l)$ exceeds $9/10$
in the measure used for the accepted partition. In that case switch
to the other bit. Let $X$ denote $X_H(y)$ for this choice of $y$.
Its mass is at most $9/10$ by construction, so \eqref{eq:tag-fresh}
bounds the contribution $3s_P(X)$ from new incidences.
Inherited terms cancel on retaining the bit. On switching, their
contribution including the incoming edge is at most
\[
 B_H+3b_H(X)-2b_H(H\setminus X)=-B_H+5b_H(X).
\]
The coefficients three and two are the largest new and smallest
old disagreement multipliers. The equality substitutes total
boundary minus $b_H(X)$ for the boundary on the complement.
At the root the expression is zero because there are no exterior
edges. For a mixed partition a switch leaves mixed mass below one
tenth, hence exterior mass below one fifth of $B_H$, so the expression
is nonpositive. If it is positive for a uniform partition,
then $X$ has fewer than one tenth of the vertices and more than one
fifth of the exterior capacity. A mixed partition must have been
discarded. Charge at most $4B_H$ by the display and apply
\eqref{eq:active-fallback}.

\paragraph{Summing the charges.}
Follow one bichromatic edge down the chain of clusters containing
both its endpoints. The first term of the peel bound charges it
only when both endpoints enter a child of less than half the previous
size, at most $\log_2 n$ times. The crossing term charges it only at
separation. The ordinary whole-set and discarded-partition bounds
charge it $O(A(n))$ per ordinary step, of which there are $O(\log n)$
by Lemma~\ref{lem:active-chain}.

For an ordinary step from $H$ into a common child $D$, the class
term in \eqref{eq:tag-fresh} has multiplier at most
$1+\log_2(|H|/|D|)$ by the tag size constraint. At separation, if
there is such a term, use $1+\log_2 |H|$ since every part is nonempty.
The logarithms sum to at most $\log_2 n$ by cancellation of successive
size ratios, omitting only nonnegative terms at peels. The unit
contributions count ordinary steps. Thus the class terms also cost
$O(A(n)\log n)$ times the edge capacity.

There are fewer than $n$ internal nodes, since every split has at least
two nonempty children. The additive losses are at most
$4003n\eta\le\lambda$, by substituting the choice of $\eta$.
Here three copies of $\eta$ come from the new incidences and at most
four thousand from the discarded partition. The chosen cut has capacity
at least $\lambda$. This absorbs the additive error. A constant
coloring extends constantly, and the canonical capacities ensure the
lower bound for every coloring.

Finally, compute $\lambda$ as the least of the minimum cuts from any
fixed vertex to each other vertex. Every nontrivial cut separates
one such pair. Each internal node needs one minimum cut and at most
two runs of Algorithm~\ref{alg:local}. Exterior and active capacities
are sums of original capacities, so all normalized measures and test
parameters have polynomial bit length. The restart bound of
Lemma~\ref{lem:tag-fresh} is polynomial in the stated parameters, since
each induced graph has total capacity at most $W$. This proves the
time bound.
\end{proof}

\section{Removing the dependence on the capacity ratio}
\label{sec:scale}

A minimum cut may be exponentially smaller than the total capacity in
a binary encoding. Our reduction builds local trees on induced graphs
and recurses only on a quotient. The key to keeping the quality loss
constant is to analyze any fixed coloring at just two consecutive levels,
although the construction may visit many levels.

Throughout this section $n$ is the original number of vertices, at least
two, even in recursive calls. For a graph $F$ let $W(F)$ denote its
total capacity and $g_F(X)$ the cut capacity of a vertex subset $X$.
If it has at least two vertices let $\lambda_{\min}(F)$ denote the
minimum nontrivial cut capacity. Connectivity here refers to the edges
of positive capacity.

\begin{theorem}[Capacity reduction]\label{thm:scale}
Fix a quality bound $\alpha(n)$ at least one. Suppose a routine constructs a
canonical tree of quality at most $\alpha(n)$ for each connected graph $F$
with between two and $n$ vertices satisfying
\[
 W(F)/\lambda_{\min}(F)\le n^{22}.
\]
This is the only ratio promise on calls to the routine. Then one can
construct a canonical tree of quality $O(\alpha(n))$ on every
$n$-vertex undirected graph with nonnegative rational capacities,
using polynomially many such calls on inputs of polynomial binary
length. The additional time is polynomial in the input length
$\mathcal L$ and a bound $B$ on the binary length of each reply,
since the routine may return degree-two Steiner vertices.
In particular a routine polynomial in the input length, $n$ and
the capacity ratio yields a polynomial-time
algorithm on unrestricted inputs.
\end{theorem}

\subsection{Refining a part with a large boundary}

Discard loops and zero capacities, aggregate parallel edges and work
on one connected component at a time. Let $G$ be the current graph.
For a part $D$ of a vertex partition and a vertex $v$ of $D$,
use $b_D(v)$ for the capacity
from $v$ in $D$ to the rest of $G$ outside $D$, and $B_D$ for its sum
over $D$. Consider the potential $\mathcal P$ defined by
\[
 \mathcal P=\sum_D |D|^2 B_D .
\]
This definition gives a smaller coefficient to boundary incidences
of smaller parts. A split can therefore create some new boundary
without increasing the potential.

\begin{lemma}\label{lem:scale-refine}
Suppose the graph $H$ induced by $D$ is connected and its cardinality
$N$ is at least two. Use $K=3\cdot 10^6$, three times the threshold
for the linear program below.
In polynomial time we can either certify that for every subset $X$
of $D$ with at most half its vertices,
\begin{equation}\label{eq:scale-mixing}
 b_D(X)\le K g_H(X),
\end{equation}
or partition $D$ into at least two parts without increasing $\mathcal P$.
The certificate follows from testing cut distances in a linear program,
and a large optimum supplies the distances for the split.
\end{lemma}

\begin{proof}
Abbreviate $b_D,B_D$ by $b,B$, respectively. If $B$ vanishes the
certificate holds by nonnegativity. Otherwise put $q=3N/4$ and
$L=10^6$, the number of vertices counted fractionally in a local
average and the threshold for the optimum, respectively.
For a pseudometric $d$ on $D$ and a vertex $v$ in $D$, let $a_v$
be the mean of the $q$
smallest distances from $v$ to vertices of $D$, counting $v$ itself
and using a fractional last term if needed. Maximize the objective $S$
over these pseudometrics as follows.
\[
 S=\sum_{v\in D} b(v)a_v
 \qquad\text{subject to}\qquad
 \sum_{xy\in E(H)}c_{xy}d(x,y)=1 .
\]
The first identity defines the objective as the boundary-weighted
sum of means. The second fixes the scale by setting total edge
length weighted by capacity to one. The constraint is feasible
by scaling the distance that is one on distinct vertices, since
$H$ has positive total capacity.

\paragraph{Computing and interpreting the optimum.}
For a nonnegative real parameter $t$ the positive-part formula is
\[
 a_v=\max_{t\text{ nonnegative}}
 \left(t-\frac1q\sum_{u\in D}(t-d(v,u))_+\right).
\]
Indeed the slope between successive distances is one minus the number
of smaller distances divided by $q$. At the first distance reaching
the count $q$ this changes from nonnegative to nonpositive, and
substitution gives the desired fractional mean. Use a separate
variable $t_v$ for each vertex and replace each positive part by a
variable bounded below by zero and by $t_v-d(v,u)$. Bound $a_v$
above by the resulting expression. Since all objective coefficients
are nonnegative, maximizing these lower estimates gives the true
optimum. Coordinates with zero coefficient may be reset to their
true means by resetting their thresholds and auxiliary variables
at the same time. All variables can be kept nonnegative and bounded by
$(N-1)/\min_{e\in E(H)}c_e$. Indeed each edge length is at most the
reciprocal of its capacity by normalization, a simple path has at
most $N-1$ edges, and the best $t_v$ can be an actual distance.
This gives a rational linear program of polynomial size, with a
polynomial-bit optimum obtainable in polynomial time~\cite{GLS}.

Write $S$ henceforth for the optimum. If it is at most $L$, consider
a nonempty set $X$ of at most half the vertices and test the cut
pseudometric divided by $g_H(X)$, which is positive by connectivity.
This satisfies the normalization. At any vertex of $X$ at least a
fraction $1-|X|/q\ge1/3$ of the selected neighbors lie outside,
by the size bound and the choice of $q$. Consequently
\[
 \frac{b(X)}{3g_H(X)}\le S\le L .
\]
The first bound counts only the contribution on $X$ and uses optimality.
The second is the branch condition. Multiplying by $3g_H(X)$ gives
\eqref{eq:scale-mixing} because $K$ is three times $L$. The empty set
satisfies the certificate trivially.

For the remaining case $S>L$, the threshold for refinement, use the
optimizing distances. In fact, the large-ball argument below works
with any normalized rational pseudometric of objective value $S$
above $L$. Set $R=S/(100B)$, choosing the radius small compared
to the boundary-weighted mean distance.

\paragraph{If a closed ball of radius $2R$ contains at least $q$ vertices.}
Let $Z$ be such a ball, and let $d(v,Z)$ be the minimum distance from
$v$ to its points. Its diameter is at most $4R$ by the triangle
inequality. Thus $a_v\le d(v,Z)+4R$, since at least $q$ points are
within that distance of $v$. It follows that
\[
 \sum_v b(v)d(v,Z)\ge S-4RB=.96S .
\]
The bound sums the preceding estimates against $b$. The equality
substitutes the definition of $R$. For nonnegative $t$ let $X_t$
consist of points at distance greater than $t$ from $Z$. The integral
of $b(X_t)$ over these thresholds is the displayed sum by counting
each vertex for the length $d(v,Z)$. The integral of $g_H(X_t)$
is at most one, since an edge is cut for the absolute difference
of its endpoint distances to $Z$, at most its length by the triangle
inequality and hence covered by the normalization. There is a level
set $X$ of positive boundary mass with
\[
 g_H(X)\le b(X)/(.96S)\le b(X)/2 .
\]
The first inequality follows by averaging the cut-to-mass ratio,
discarding intervals of zero mass. The second uses that $.96S$ exceeds two because $S$ exceeds a million.
Try rational midpoints between consecutive distinct distances to find it.

Write $u$ for $|X|/N$, at most one fourth because $X$ avoids $Z$.
Splitting off $X$ changes $\mathcal P$, after division by $N^2$, by
\[
 \bigl((1-u)^2-1\bigr) B+(2u-1)b(X)
       +\bigl(u^2+(1-u)^2\bigr)g_H(X)\le 0 .
\]
The two new boundary capacities are $b(X)+g_H(X)$ and
$B-b(X)+g_H(X)$. Weighting them by the squared size fractions
and subtracting $B$ gives the stated expression. The first term
is nonpositive, the coefficient of $b(X)$ is at most negative one
half, and the coefficient of $g_H(X)$ is at most one. The cut bound
therefore proves nonincrease.

\paragraph{If every closed ball of radius $2R$ contains fewer than $q$ vertices.}
Remove one part at a time from a residual set $U$, initially $D$.
We will find a cut of controlled cost in each residual graph and make
sure that no later part is too large compared to the current one.
For a candidate center $v$ in $U$ and nonnegative radius $r$, let
$A(r)$ be the closed ball about $v$ in $U$ using the fixed distances.
Define its volume $\Omega(r)$ by
\begin{align*}
 \Omega(r)={}&\frac{|A(r)|}{N}
   +\sum_{xy\in E(H[A(r)])}c_{xy}d(x,y)\\
 &+\sum_{\substack{x\in A(r),\, y\in U\setminus A(r)\\xy\in E(H)}}
        c_{xy}\bigl(r-d(v,x)\bigr).
\end{align*}
This counts vertex mass, whole lengths of internal edges and partial
lengths of outgoing edges, weighting lengths by capacity. Each partial
length is nonnegative by inclusion of $x$ and at most the edge length
by the triangle inequality and exclusion of $y$. Thus
\[
 |A(r)|/N\le\Omega(r)\le 2 .
\]
The lower bound drops all edge terms. The upper bound adds at most one
in vertex mass to at most one in normalized edge length. As the radius
increases, the volume has only nonnegative jumps, since an entering
edge contributes at least the partial length already counted. Between
events at vertex distances, its derivative is $g_{H[U]}(A(r))$,
the coefficient of $r$ in the last sum. At fixed radius, deleting
vertices from $U$ can only reduce the count and volume, since the
surviving edges retain their terms.

For each remaining center retain an integer $j$ starting at one.
At the current index take radii $r_-,r_+$ given by
\[
 r_-=R(1+2^{-j}),\qquad r_+=R(1+2^{1-j}).
\]
These definitions give an interval of length $R2^{-j}$ whose inner
endpoint becomes the next outer endpoint. Increase $j$ until
\[
 |A(r_-)|\Omega(r_-)\ge \tfrac12 |A(r_+)|\Omega(r_+).
\]
This test keeps both size and volume within a factor of two of their
outer values throughout the interval, since both are positive and
nondecreasing. Recheck it for all surviving centers after every removal,
never decreasing an index. At each center,
\begin{equation}\label{eq:scale-product}
 1/N\le |A(r_+)|\Omega(r_+)\le 2N\cdot 2^{1-j}.
\end{equation}
The lower bound counts the center itself. The upper bound starts
from count at most $N$ and volume at most two, then halves with every
failed test. Deletions cannot spoil it. Thus the test always terminates
and all indices are $O(\log N)$. In particular the bound counts all
failures for that center over the entire sequence of residual
graphs. A successful test may fail after a deletion, but the upper
bound for its outer product is preserved.

Select a center with largest current outer count. Choose an interior
radius $r$ with
\begin{equation}\label{eq:scale-radius}
 g_{H[U]}(A(r))\le (2^j/R)\Omega(r_+)
                 \le (2^{j+1}/R)\Omega(r).
\end{equation}
For the first bound, the integral of the derivative over the interval
is at most the outer volume because the jumps are nonnegative.
Average over the interval length $R2^{-j}$. The second bound uses
the successful product test. One may minimize the cut over rational
midpoints of the positive-length intervals between consecutive distance
events and the two endpoints. Remove the chosen ball and repeat until
$U$ is empty.

\paragraph{Accounting for all removed parts.}
In removal order let $A_i$ be the chosen ball, $s_i$ its size, $h_i$
its cut capacity in the residual graph immediately before removal
and $\Omega_i$ its volume then. At this step the outer product in
\eqref{eq:scale-product} is at least $s_i^2/N$, since the outer ball
contains $A_i$ and its volume includes its vertex mass. Here $j$ is the index of the
chosen center at removal $i$. Consequently
\[
 2^j\le 4(N/s_i)^2,\qquad (s_i/N)^2 h_i\le 8\Omega_i/R .
\]
The first estimate rearranges the upper product bound. The second
substitutes it in \eqref{eq:scale-radius} and multiplies by the squared
size fraction. Every later part has size at most $2s_i$, because at
this step the largest outer count is at most $2s_i$ by the product
test and subsequent deletions and index increases cannot increase
any outer count. Also $\sum_i\Omega_i\le 2$, since vertex contributions
sum to one and each edge contributes at most its normalized length
at the first removal meeting it and nothing thereafter.

Each part has size below $3N/4$, by the assumption on balls, so there
are at least two parts. We conclude
\[
 \sum_i(s_i/N)^2 B_{A_i}
 \le \tfrac{9}{16}B+5\sum_i(s_i/N)^2 h_i
 \le \tfrac{9}{16}B+\frac{80}{R}
 < B .
\]
The first bound charges old incidences at most the square of three
quarters. An edge between two new parts is counted in $h_i$ at the
earlier removal, and both endpoint coefficients cost at most five
times the earlier squared size fraction, since the later size is at
most twice the earlier one. The second inequality applies the weighted
cut bound and the total volume bound. The last uses
$80/R=8000B/S$ by substitution of $R$, and the hypothesis that $S$
exceeds a million. This proves a strict drop in the potential for
the current part. The other parts retain their old boundary capacities.
All computations have polynomial bit complexity, since distances are
fixed rational values and the indices are logarithmic.
\end{proof}

\subsection{The quotient and the attachment points}

\begin{proof}[Proof of Theorem~\ref{thm:scale}]
On a current connected graph $G$ with at least two vertices, let
$m$ be its number of edges and $M$ its maximum edge capacity after
aggregation. Take $\tau=M/n^{20}$, a threshold chosen using the
original vertex count. Call an edge heavy if its capacity is at least
$\tau$. Start with one part and refine any part disconnected in its
induced heavy-edge graph into the components of that graph.
For every remaining uncertified nonsingleton part use
Lemma~\ref{lem:scale-refine}, returning to the connectivity check on
new parts. A singleton automatically satisfies the certificate. Once
a part has the certificate, splitting other parts cannot affect it,
since the exterior capacities in the current graph stay fixed.

There are at most $n-1$ refinements, since each increases the part count.
A split into heavy-edge components introduces crossing edges of total
capacity at most $m\tau$. The old incidences only decrease their
coefficients, and each new crossing edge contributes at most twice
$n^2$ times its capacity. Starting from potential zero and using
nonincrease under the other refinements yields, for every final part $D$,
\[
 B_D\le\mathcal P\le 2n^3m\tau\le n^5\tau .
\]
The first bound retains only the contribution of $D$ with coefficient
at least one. The second sums the possible increases over fewer than
$n$ splits. The last uses the simple graph edge bound $n^2/2$.
The final quantity is strictly smaller than $M$ by the threshold choice.
Thus the endpoints of a maximum-capacity edge must remain together.
The quotient $Q$ obtained by contracting the parts, discarding loops
and adding parallel capacities has fewer vertices than $G$, and
\[
 W(Q)=\tfrac12\sum_D B_D\le n^6\tau .
\]
Every crossing edge appears in two boundaries, giving the identity,
and there are at most $n$ parts, each with the boundary bound above.
Each nonsingleton induced graph has a spanning tree of heavy edges,
so every nontrivial cut has capacity at least $\tau$. Its total
capacity is at most $n^2M$. Thus the ratio is at most $n^{22}$,
as required for the local routine.

For each part $D$ obtain a local tree $T_D$ on the induced graph,
taking a single vertex for a singleton. Choose a vertex $p_D$ of
$T_D$ so that every component after its removal contains at most
half of the terminal weight under $b_D$. Such a weighted median
exists. Starting at any vertex, move to the neighbor in a component
heavier than half if one exists. The reverse side then has less than
half the weight, so the walk never backtracks and must terminate.
Apply the reduction recursively to $Q$ to obtain $T_Q$, using one
vertex for a trivial quotient. Identify each quotient leaf for $D$
with $p_D$. If a terminal has become internal, turn that vertex into a
Steiner vertex and attach a new pendant leaf for the terminal.
This keeps all previous edge splits. Recompute every capacity
canonically in $G$ and write $T$ for the resulting tree.
In bounding extension costs we can always keep
the terminal's former label on the Steiner vertex and assign the
same label to the new leaf, at no extra cost.

\begin{procedure}{Reduction for arbitrary capacities}\label{alg:scale}
\item Process each positive-capacity component separately. Return a
single vertex for a singleton. Otherwise aggregate edges, compute
the threshold and start with one part.
\item Refine by heavy-edge connectivity and Lemma~\ref{lem:scale-refine}
until every part satisfies both conditions. Construct the local trees
using the given routine on nonsingleton parts.
\item Recurse on the quotient alone. Identify its leaves with the local
weighted medians. Restore terminal leaves and set canonical capacities.
\item Join the resulting component trees by zero-capacity edges,
restoring terminal leaves if necessary.
\end{procedure}

Quotient recursion has depth at most $n$, and the induced subgraphs
use only direct calls. Capacities at each level are sums of disjoint
sets of input capacities, so the product of the input denominators
is a common denominator of polynomial bit length. Linear programming,
the ball computations, median walks and canonical capacity
calculations therefore have polynomial cost. Before choosing medians,
reduce each returned canonical tree $T$ on $d$ terminals, with $d$
at least one. Delete any nonterminal leaf, which can always take its
neighbor's color. Suppress any degree-two Steiner vertex. Its two
edges induce the same terminal split up to complementation and hence
have equal canonical capacities. Minimizing over the vertex charges
one such capacity exactly when the neighboring colors differ. Thus
both operations preserve the tree property, canonical capacities,
terminal leaves and all minimum extension costs.

With doubly linked adjacency lists, put all vertices on a worklist
and, after each removal, add its at most two former neighbors.
At most $3|V(T)|$ entries are processed, since each vertex is removed
at most once. Each entry requires only a constant number of list
operations, ignoring stale entries. The reduced tree is a single vertex
for one terminal. For $d$ at least two it has at most $2d-2$ vertices
and $2d-3$ edges by the degree sum, since all remaining Steiner
vertices have degree at least three. Processing the replies thus
takes polynomial time in $\mathcal L$ and $B$.

\paragraph{The cost of attachment.}
Consider a connected step on at least two vertices with positive
rational edge capacities and the certified parts above. Recall
$K=3\cdot10^6$ from Lemma~\ref{lem:scale-refine}. The quotient
terminals are leaves whenever the quotient has at least two vertices.
Fix a coloring with color-one set $X$ in the current graph $G$.
For each part $D$, write $k_D$ here for the cut capacity of $X\cap D$
in $G[D]$. Let $k_{\rm cross}$ denote the total bichromatic capacity
between different parts. Then
\[
 g_G(X)=k_{\rm cross}+\sum_D k_D
\]
by separating the crossing edges according to whether their endpoints
lie in different parts or the same part. For each $D$ choose an optimal
local extension in $T_D$ and denote its cost by $t_D$ and its label at
$p_D$ by $y_D$. We have $t_D\le\alpha(n)k_D$ by the local guarantee,
with both costs zero on singletons.

For any set $A$ inside $D$,
\begin{equation}\label{eq:scale-min}
 \min\{b_D(A),b_D(D\setminus A)\}\le K g_{G[D]}(A).
\end{equation}
Indeed \eqref{eq:scale-mixing} controls the boundary mass on the
side of smaller cardinality, and the minimum cannot exceed that mass.
For each local edge take $A$ to be the set of local terminals separated
from $p_D$ by that edge. Its new capacity is its old capacity plus
$b_D(A)$, because the attachment puts all outside terminals on the
other side. By the median property $b_D(A)$ is the smaller boundary
mass in \eqref{eq:scale-min}. Thus the increase is at most $K$ times
the old capacity, so the local extension costs at most $(1+K)t_D$
after attachment. Also the total boundary mass disagreeing with $y_D$
is at most $Kt_D$. Each disagreeing terminal lies beyond a local edge
cut by the extension, so summing the same bound over these cut edges
covers all of that mass.

There is a second choice of color for the quotient vertex of $D$.
Take $z_D$ to be a majority color of the terminals in $D$ under $b_D$,
breaking ties in favor of the actual color if $D$ is monochromatic,
and arbitrarily otherwise. Such choices always exist, and the
following bounds hold for every resulting $z$. The boundary mass
disagreeing with $z_D$
is at most $Kk_D$ by \eqref{eq:scale-min} applied to $X\cap D$.
For the resulting quotient coloring $z$ we obtain
\[
 g_Q(z)\le k_{\rm cross}+K\sum_D k_D .
\]
Indeed any edge newly made bichromatic by assigning the majority colors
must have changed color at some endpoint. We use $z$ here to avoid
paying $\alpha(n)$ in this estimate.

Choose an optimal extension of $z$ on $T_Q$. For each $D$ with different
$z_D$ and $y_D$, at least half of $B_D$ disagrees with $y_D$, by the
majority rule. Consequently $B_D\le2Kt_D$ by the disagreement bound
at the median. Change the quotient leaf to $y_D$. This costs at most
its pendant capacity $B_D$, or nothing for a trivial quotient.
All previous quotient edges retain their capacities under attachment,
as their splits are unions of whole parts. The labels now agree at
every attachment. We have proved
\begin{equation}\label{eq:scale-onelevel}
 \kappa_T(X)\le (1+3K)\alpha(n)\sum_D k_D+\kappa_{T_Q}(z).
\end{equation}
The coefficient adds $1+K$ for the attached local edges and $2K$
for the changes to quotient leaves, then applies the local guarantee.
The minimum extension cost cannot exceed the cost of this extension.

\paragraph{Only two consecutive levels incur significant cost.}
For definiteness break ties on nonmonochromatic parts in favor of one.
For constant colorings the estimate follows by a constant extension.
Otherwise, as long as all local cuts have cost zero, connectivity of
the local graphs makes their parts monochromatic. The graph cut then
passes exactly to the quotient, and \eqref{eq:scale-onelevel} gives
no local cost. A nonconstant coloring stays nonconstant in this process,
so decreasing graph size ensures that some level has a positive
local cut. Start the analysis there, using $G,M,\tau,Q$ for the data
at that level. The heavy spanning trees imply
$\sum_D k_D\ge\tau$, since any nontrivial local cut crosses at least
one heavy edge.

If $Q$ has one vertex or $z$ is constant, its term vanishes by
constant extension. Otherwise apply \eqref{eq:scale-onelevel} once
more at $Q$. Its largest edge
has capacity at most $n^6\tau$, the bound on its total capacity.
The next quotient $Q'$ therefore satisfies
\[
 W(Q')\le n^6(n^6\tau/n^{20})=n^{-8}\tau .
\]
This uses the same quotient weight bound with the new threshold,
then adds the exponents. Any canonical tree for $Q'$ has cut value
at most $2W(Q')$ for every coloring, by assigning all internal vertices
one color and paying at most the sum of the terminal degrees. Omit
the corresponding terms for trivial quotients. Hence
\begin{align*}
 \kappa_T(X)
 &\le (1+3K)\alpha(n)\left(\sum_D k_D+g_Q(z)\right)
       +2n^{-8}\tau\\
 &\le \bigl((1+3K)(1+K)+2\bigr)\alpha(n) g_G(X).
\end{align*}
The first inequality uses the two applications, since the local graph
cuts at $Q$ cost at most $g_Q(z)$ in total. The second substitutes
the majority bound for $g_Q(z)$ and the decomposition of $g_G(X)$.
It absorbs the last term because $g_G(X)$ is at least $\tau$ and
$\alpha(n)$ is at least one. Canonical capacities give noncontraction.
Across components the same bound holds by addition because connecting
edges have zero capacity and terminal leaves can be restored at no
additional extension cost. Any remaining nonterminal leaves can be
pruned without affecting any cut cost. This completes the proof of
Theorem~\ref{thm:scale}.
\end{proof}

Let $M(n)$ denote the least positive integer $j$ with
$2^{2^{j+1}}\ge n$, the stopping condition of Lemma~\ref{lem:entropy-tags}.
Since $M(n)$ is nondecreasing, we can take $A(n)=12M(n)$,
the largest local factor. By the group count in that lemma, some
absolute constant $C_1$ bounds this factor by $C_1(1+\ln\ln(2n))$.
Theorems~\ref{thm:active-tree} and~\ref{thm:scale} therefore give a
deterministic algorithm, polynomial in the binary input length,
that constructs a canonical tree with rational capacities. For an
absolute constant $C$ at least one, its quality is at most
$C\ln(2n)(1+\ln\ln(2n))$ for every $n$ at least two.

\section{A single round of predictions and minimum cuts}
\label{sec:batch}

We now allow extra time to improve the quality. In the partition
argument the first few groups of centers deal with large balls.
If those balls carry little incidence we can omit them. Otherwise
we exploit the labels of a few of their centers. A first attempt might guess a label,
solve a new linear program and repeat. Such an approach can multiply
the running time by a polynomial at each guess. We instead construct
a polynomial list of collections of sets \emph{before} guessing any
labels. For each collection we try all assignments in a single round.
One minimum cut per assignment suffices.

\begin{theorem}\label{thm:batch}
Let $\mathcal L$ be the binary input length of an undirected graph
on $n$ vertices with nonnegative rational capacities. For any integer
$r$ from two through $n$, a deterministic algorithm constructs one
canonical tree for all cuts with quality
\[
 O\left(\log(2n)\left[1+\log\left(\frac{\log(2n)}{\log(2r)}\right)\right]\right)
 \quad\text{in time}\quad 2^r\operatorname{poly}(\mathcal L).
\]
The constants are absolute.
\end{theorem}

\subsection{Trimming the two tails}

We give a common first step for the deterministic and randomized tests.
Recall the setup of Lemma~\ref{lem:tag-fresh}. The node has $N$
vertices, at least two, nonnegative rational capacities vanishing
on loops, and a rational probability measure $a$ with atoms of mass
at most $.99$. At a legal partition $P$ take either the whole-set
test with tag one or a nonempty class test with its class tag.
Let $U$ be the test domain, $s$ the capacity-weighted tested incidences,
$S$ their total, $L$ the tested tag and $\tau$ the positive rational
tolerance. For this step let $A$ be a rational coefficient of at
least $100$. We seek either an edit that
decreases the price or a certificate that no set $X$ satisfies
\eqref{eq:batch-cut}, the witness condition. If $S<\tau$,
there can be no witness since the incidence of a subset is at most
the total. Henceforth assume $S$ is at least $\tau$.

Use the relaxation $\mathcal R$ of \eqref{eq:batch-lp}
and~\eqref{eq:batch-ball} with additive term either $\tau$ or
$\tau/2$ in the cost constraint and all other constraints unchanged.
Recall that $z$ gives
the vertex values, $d$ the distances, $D$ the sum of $z$ weighted by
$s$, and $V_d$ the sum of the distances on edges of $U$ weighted by
capacity. Let $Y_t$ be the vertices of $U$ with value strictly above
level $t$. Let $T$ be the length of the initial interval in $[0,1]$
on which the $a$-mass of $Y_t$ exceeds $.99$, zero if empty.
As in \eqref{eq:batch-gain}, write $\Delta$ for the decrease in
price and $F_{\rm new}(Y)$ for the price inside the edited set $Y$.
Pair prices are zero within a cell, the reciprocal of the common
tag between distinct cells of equal tag, and one otherwise.

\begin{lemma}\label{lem:batch-trim}
Under these assumptions, given any rational $(z,d)$ feasible with
additive term $\tau/2$, one can find one of the following outcomes
in deterministic time polynomial in the binary length of the setup
and $(z,d)$. The first is a nonempty subset $Y$ of $U$ whose
single-cell edit of tag one gives $4L\Delta\ge .04\tau$, the required
progress bound. The second is a middle set $M$ in $U$ with positive
$T$ and
\begin{equation}\label{eq:batch-window}
 \begin{gathered}
 s(M)\ge .9S,\qquad L k_U(M)\le S/(10A),\\
 T/2\le z_i\le 3T\quad(i\in M),\qquad D\ge .45ST .
 \end{gathered}
\end{equation}
The first bound comes from deleting two tails with little incidence.
The second follows by averaging their boundaries. The next two limits
are the extreme thresholds used for the two tails. The last bound
uses the retained incidence and the lower threshold. In this second
outcome $V_d/T\le S/(50AL)$ by the cost constraint at a sufficiently
high initial level, as shown below. In the edit outcome, $Y$ is
an upper level set at a threshold in $[T,1]$ or, for positive $T$,
a strict lower or upper tail at a threshold in $[T/2,3T/4]$ or
$[2T,3T]$, respectively. Both the cell and the edited partition
are legal.
\end{lemma}

\begin{proof}
First suppose $T\le D/(2S)$, the case in which levels below $T$
can lose at most half the weighted sum. On every level from $T$
through one use $Y_t$ as a single cell of tag one whenever nonempty.
This is legal by the definition of $T$ and the strict level sets.
Let $\Delta(t)$ be the decrease, taken as zero on empty levels. Then
\[
 \int_T^1 4L\Delta(t)\,dt
 \ge D-TS-6LV_d\ge D/2-6LV_d\ge \tau/4.
\]
The first inequality integrates \eqref{eq:batch-gain}. The full
integral of incidence counts each vertex for its height, the omitted
levels cost at most $TS$, and each edge is cut for at most its
distance by the Lipschitz constraint on $z$. The second inequality
uses the case assumption. The last uses the cost constraint with
additive term at least $\tau/2$, since half the coefficient $100AL$
covers $6L$. An interval with at least this average gain exists
because the integration length is at most one.

In the other case $T$ is positive and
\[
             V_d/T\le D/(100ALT)< S/(50AL).
\]
The first inequality drops the positive additive term of the cost
constraint. The second uses the lower bound on $T$ in this case.
Choose a lower threshold in $[T/2,3T/4]$ and an upper one in
$[2T,3T]$. Delete the vertices strictly below the first and strictly
above the second. If the upper threshold exceeds one, its tail is
empty because every height is at most one. Call these two tails $M_-$ and $M_+$, respectively,
and call the remainder $M$. We can achieve
\[
 k_U(M_-)+k_U(M_+)\le 5V_d/T.
\]
Indeed each edge crosses a threshold over length at most its
distance, and the two reciprocal interval lengths sum to $5/T$.
The lower tail has mass below $.01$ since the set at height at
least $T$ has mass above $.99$ by finiteness. The upper tail has mass
at most $.99$ by the choice of $T$. Thus either nonempty tail is legal.
If a tail $Y$ has at least $.05S$ incidence, its single-cell edit gives
\[
 4L\Delta\ge .05S-6S/(10A)\ge .04S\ge .04\tau.
\]
The first inequality uses \eqref{eq:batch-gain} and the combined
boundary estimate. The second uses the lower bound on $A$, and
the third uses the assumed total incidence. Otherwise the two tails together remove less than $.1S$ incidence.
Every edge in $E[U]$ leaving $M$ enters a tail, so the combined boundary bound
and the estimate on $V_d/T$ give the boundary bound
in \eqref{eq:batch-window}. The retained heights lie between $T/2$
and $3T$. Multiplying the lower height by the retained incidence
gives the lower bound on $D$.
The existence argument works for real feasible points as well.
For rational data all threshold choices are effective. Sort the
finitely many breakpoints, try a rational interior point of each
positive-length interval, and use a best outcome. There are only
polynomially many breakpoints, all of polynomial bit length.
\end{proof}

\subsection{An edit or a small collection of balls}

For Theorem~\ref{thm:batch} use the original tolerance $\tau$
in the relaxation. The parameters below are defined for all positive
integers $r,N$. Let $R$ be the smaller of $r$ and $N$ and let
$K$ be the ceiling of $N/R$. Let $h_0$ be the largest power of two
at most $1+\lfloor\log_2(N/K)\rfloor$. It is the largest tag that
is legal by cardinality for every cell with at most $K$ vertices.
Let $J$ be the least positive integer satisfying
\[
                 4\cdot 2^{J-1}h_0\ge\log_2 N .
\]
This stopping condition ensures that the final group of centers in
Lemma~\ref{lem:entropy-tags} covers every vertex. Take $A$ to be
$10^{18}J$ and let $\varepsilon$ be $10^{-10}$. These choices
allow the partition to use small balls and leave a strict margin
in the prediction error.

Call a collection of at most $R$ disjoint nonempty sets $B_j$ in
$U$, each with a center $v_j$ in $U$, a \emph{partial cover}
if their total incidence is at least $S/1000$. Centers need not
belong to their sets. We say the cover works at a feasible point if
\begin{equation}\label{eq:batch-witness}
         \sum_j\sum_{i\in B_j}s(i)d(v_j,i)<\varepsilon D.
\end{equation}
This test requires the total weighted distance to the chosen centers
to be a small fraction of the weighted sum. At the indicator of a
witness, it bounds the weight of vertices whose bits would be
predicted incorrectly by copying their centers.

Apply Lemma~\ref{lem:batch-trim} and return its edit if it gives one.
On the middle set take the radius $b$ to be $T/10^{15}$. Write $C$
for the points of $M$ whose closed $b$-balls in $M$ contain more
than $K$ vertices. Let $Z$ be the closed $2b$-neighborhood of $C$
in $M$, empty when $C$ is empty. Greedily take a maximal subset of
$C$ at pairwise distances strictly above $2b$. Its $b$-balls are
disjoint by the triangle inequality, so the number of centers is
at most $N/K\le R$, by the ceiling in the definition of $K$.
Every point of $Z$ is within $4b$ of a selected center. Indeed,
it is within $2b$ of a point of $C$, which is within $2b$ of a
selected center by maximality.

If $s(Z)\ge S/1000$, the incidence requirement for a partial cover,
assign its points to selected centers within $4b$ and discard empty
pieces. The left side of \eqref{eq:batch-witness} is at most
\[
             4bS\le 10^{-14}D<\varepsilon D/2 .
\]
The first inequality substitutes the chosen radius and the lower
bound on $D$ in \eqref{eq:batch-window}. The second uses the value
of $\varepsilon$ and positivity of $D$.

Otherwise remove from $M$ the closed neighborhood of $C$ of some
radius in $[b,2b]$, removing nothing if $C$ is empty. Denote the
remaining set by $Y$. We can arrange that
\[
 s(Y)\ge .899S,\qquad
 k_U(Y)\le k_U(M)+V_d/b .
\]
The first estimate subtracts the incidence of $Z$ from the lower
bound for $M$. For the second, the only additional edges cross the
chosen threshold of the distance to $C$, a Lipschitz function with
constant one. Averaging over the interval of length $b$ bounds their
capacity by the last term.

Every remaining vertex $v$ has at most $K$ vertices in its closed
$b$-ball in $M$. Denote this ball by $B_v$. We have
\[
              a(B_v)\le \frac{.9}{1-2b/T}<.99.
\]
The first bound follows from \eqref{eq:batch-ball} since every point
in the ball contributes at least its mass times $z_v-b$, and $z_v$
is at least $T/2$. The strict inequality uses the chosen ratio of
$b$ to $T$.

Use the construction of Lemma~\ref{lem:entropy-tags} on $Y$ with
distances divided by $b$ and with $J$ groups whose tags start at
$h_0$ and double. The first group is legal because its parts have
at most $K$ vertices. For every later group the preceding group's
bound on uncovered vertices gives legality with the original $N$.
The last group uses a minimum count of one by the definition of $J$.
The separation calculation of that lemma charges at most twelve
times the scaled distance per group. Thus some legal partition,
found deterministically on rational input, gives
\[
                  F_{\rm new}(Y)\le 12J V_d/b .
\]
This follows by weighting that calculation by capacities and using
the nonnegativity of the contributions outside $Y$.

In the present case the bound on $V_d/T$ in
Lemma~\ref{lem:batch-trim} gives
\[
 4L\Delta\ge
 \left(.899-\frac{6}{10A}
          -\frac{(6+48J)10^{15}}{50A}\right)S\ge .8S .
\]
The first inequality applies \eqref{eq:batch-gain} with the retained
incidence, the original boundary of $M$, the additional threshold
boundary and the new internal price, in that order. For the second,
substitute $10^{18}J$ for $A$ and use that $J$ is at least one.
Thus for the original tolerance $\tau$ every feasible point, even
a real one, yields either a legal edit on a nonempty subset of $U$
with $4L\Delta\ge .04\tau$, by the trimming estimate or the last
display and $S$ at least $\tau$, or a partial cover with weighted
distance at most $10^{-14}D$, strictly below $\varepsilon D/2$
by the choice of $\varepsilon$.

\subsection{A list that works for every feasible point}

The preceding construction gives a cover for one fractional point.
To exploit it we need a list that contains a suitable cover for each
integral witness. The list will work even for all points of the
relaxation simultaneously. We obtain it by updating one fractional
point at a time. Each update moves closer to \emph{every} feasible
point missed by the latest cover.

Use either a dot or angle brackets for the Euclidean inner product.
Write $\|\cdot\|_2$ for the Euclidean norm and $\|\cdot\|_1$ for
the sum of absolute coordinates. For the original tolerance $\tau$,
denote a point of $\mathcal R$ by $x$. It has $m=|U|+2|U|^2$
coordinates, counting one height per vertex and one distance
and one auxiliary variable per ordered pair. If the polytope is
empty, no witness exists. Otherwise start at any extreme point
$x_0$. At each iteration return an edit if one was found.
Otherwise append the cover to the list and define
its coefficient vector $w$ by the linear form
\[
 w\cdot x =
       \frac{\sum_j\sum_{i\in B_j}s(i)d(v_j,i)-\varepsilon D}{S}.
\]
This normalizes the excess over the error threshold by the total
tested incidence. Consequently
\[
                     \|w\|_2\le\|w\|_1\le 2 .
\]
For the first comparison, squaring the sum of absolute values adds
only nonnegative cross terms to the sum of squares.
The second uses disjointness of the pieces, giving total distance
coefficient at most one and total absolute height coefficient at
most $\varepsilon$. In this list construction alone, use $\xi$ for $\varepsilon\tau/(2S)$.
At the current point,
\[
             w\cdot x\le-\varepsilon D/(2S)\le-\xi .
\]
The first bound uses the factor of two saved by the radius choice.
The second uses the original cost constraint, which makes $D$ at
least $\tau$.

Put $y=x+(\xi/4)w$, a step toward the half-space of points missed
by this cover. For any missed point $x_*$ in $\mathcal R$,
\[
 \|y-x_*\|_2^2
 \le\|x-x_*\|_2^2-2(\xi/4)\xi+4(\xi/4)^2
 =\|x-x_*\|_2^2-\xi^2/4 .
\]
The inequality expands the square, uses the negative margin at $x$,
the nonnegative value of the form at $x_*$ and the norm bound on $w$.
The equality collects the two quadratic terms in $\xi$.

\paragraph{Returning to the polytope.}
The following estimates hold for any positive integer $m$, nonempty
compact convex subset $\mathcal R$ of $[0,1]^m$, vector $y$ in
$\mathbb R^m$ and positive $\xi$. Let $p$ denote locally the nearest
point in $\mathcal R$ to $y$. It exists and
is unique by compactness, convexity and strict convexity of squared
distance. For every $u$ in $\mathcal R$,
\[
 \langle p-y,u-p\rangle\ge 0,\qquad
 \|u-y\|_2^2\ge \|p-y\|_2^2+\|u-p\|_2^2 .
\]
The first inequality follows by differentiating toward $u$ at the
minimum. The second expands the square with that nonnegative cross
term. In particular $p$ is no farther than $y$ from any point of
$\mathcal R$.

We need only an approximate projection. Let $\mathcal G$ be the
uniform grid on $[0,1]$ with both endpoints and
$\lceil32m/\xi^2\rceil$ equal intervals. Let $\sigma$ denote their
length. Choose the next point $x'$ by minimizing over $\mathcal R$
the sum over all coordinates of $u$ given by
\[
     \sum_i\left[\max_{t\in\mathcal G}(2tu_i-t^2)-2y_i u_i\right].
\]
The objective is continuous on a compact set, so a minimizer exists.
For our rational polytope and rational $y,\xi$ this is a rational
linear program. Represent each maximum by a variable in $[0,1]$
bounded below by all the indicated affine terms. The grid contains
zero and no tangent exceeds one on this domain. In general the
objective underestimates squared distance from $y$, less the constant
$\|y\|_2^2$, by at most $m\sigma^2$. Indeed the error of the tangent
at $t$ is $(u_i-t)^2$, and there is a grid point within $\sigma$ of
every coordinate. Hence for every minimizer $x'$
\[
 \|x'-p\|_2^2
 \le \|x'-y\|_2^2-\|p-y\|_2^2
 \le m\sigma^2 .
\]
The first inequality uses the projection estimate with $u$ taken
to be $x'$. The second compares the minimum objective with its
value at $p$ and uses the one-sided approximation error. Thus for
every $x_*$ in $\mathcal R$,
\[
       \|x'-x_*\|_2^2-\|p-x_*\|_2^2
             \le 2m\sigma\le \xi^2/8.
\]
The first bound factors the difference of squares. The sum of the
distances is at most $2\sqrt m$ by the unit box and their difference
is at most $\sqrt m\,\sigma$ by the triangle inequality. The second
bound uses the grid size.

Returning to our relaxation, the update decreases squared distance
to every still missed point
by at least $\xi^2/8$, by subtracting this loss from the decrease of
$\xi^2/4$. Initially all squared distances are at most $m$ by the
box constraints. For this count we may apply the same update
after the final cover, even though the algorithm never uses that point.
A list of $\lfloor8m/\xi^2\rfloor+1$ covers
therefore misses no feasible point, since a missed point would
have negative squared distance. Thus from any starting extreme
point, optimal basic projections give either such a list or an
earlier legal edit of the stated decrease.

Write $W$ for the total capacity on the connected input to
Theorem~\ref{thm:active-tree} and $W_{\rm loc}$ for the node's
total capacity. Then $S\le 2W_{\rm loc}\le 2W$ since each tested
edge contributes two incidences and the node induces a subgraph.
Thus $1/\xi\le (4/\varepsilon)W/\tau$ by substitution. On calls of
Theorem~\ref{thm:scale}, the capacity ratio is at most $n^{22}$ and
$\tau$ is at least $\lambda/(10^5 n^3(N+2))$ by the tolerance choices.
The grid size and list length are consequently polynomial in $n$.

The projection program adds $m$ variables and $m|\mathcal G|$
tangent constraints to $\mathcal R$. Only the objective changes
between iterations. Both systems have coefficient bit lengths
polynomial in the original setup length, since grid denominators
have polynomial bit length. The determinant bound gives the same
conclusion for every extreme point of either system, since the
number of variables is polynomial. Thus taking optimal basic
solutions keeps all step points $y$ of uniformly polynomial bit
length as well, by the formula for $w$ and the single update from
each such solution. Rational linear programming suffices
throughout~\cite{GLS}.

\subsection{One minimum cut for a prediction}

For any rational weight function $w$ on $U$ we can
maximize the expression $w(Y)-6Lk_U(Y)$ over all subsets $Y$ of
$U$ by a minimum cut. Scale the internal edge capacities by $6L$,
put a source arc of capacity $w(i)$ at each positive vertex and
a sink arc of capacity $-w(i)$ at each negative vertex. With $Y$
on the source side the cut capacity is the sum of the positive
weights minus the objective, by counting the arcs cut.

First use weights $s(i)-Sa(i)$. For a witness $X$ with more than
$.95S$ incidence, the objective satisfies
\[
 s(X)-Sa(X)-6Lk_U(X)
   > .05S-\frac{6S}{100A}>.04S.
\]
The first bound subtracts the allowed mass $.9$ times $S$ from the
incidence threshold and uses \eqref{eq:batch-cut} for the boundary.
The second uses the lower bound on $A$. Any maximizer with value at
least $.04S$ has mass at most $.96$, since even the total incidence
is only $S$ and the boundary cost is nonnegative. Take it as one cell
of tag one. By \eqref{eq:batch-gain}, $4L\Delta$ is at least the
objective because the cell has zero internal price and the objective
subtracts a nonnegative mass penalty. If this test fails, every witness has incidence at most
$.95S$.

For any rational prediction $f$ with values in $[-1,1]$ on $U$,
write $f_i$ for its value at $i$. Denote the weighted mean by
$\bar f$ and the resulting signed weight by $w_f$, as follows.
\[
       \bar f=S^{-1}\sum_{i\in U}s(i)f_i,\qquad
       w_f(i)=s(i)(f_i-\bar f)/2 .
\]
The first definition averages the prediction with the incidence
weights. The second centers and rescales the prediction to obtain
a signed measure. Its total weight is zero by centering, and the
absolute weight at each vertex is at most its incidence because both
the prediction and its average lie in $[-1,1]$.

Maximize $w_f(Y)-6Lk_U(Y)$. If the result is at least $10^{-6}\tau$,
both shores have incidence at least $w_f(Y)$, since they have signed
weights of opposite sign and equal magnitude. Replace the shore of
smaller $a$-mass by one cell of tag one. This is legal since its
mass is at most one half, and its boundary is the same whichever
shore we take. Thus \eqref{eq:batch-gain} gives $4L\Delta\ge
10^{-6}\tau$ by domination of the signed objective.

For each listed cover, try all sign choices on the pieces, taking
$f$ constant on each piece and zero off their union $B$. Suppose a
witness $X$ remains. Write $p_X$ for the fraction $s(X)/S$. Some cover
works at its indicator. Among the predictions tried is the one with
the sign of membership of each center in $X$, positive for membership
and negative otherwise. Its incorrect signs have total incidence
below $\varepsilon s(X)$ by \eqref{eq:batch-witness}, since each
incorrect sign corresponds to unit cut distance. For this prediction,
\begin{align}
 2w_f(X)&=\sum_{i\in B}s(i)f_i(\mathbf1_X(i)-p_X)\notag\\
         &\ge\min\{p_X,1-p_X\}s(B)-2\varepsilon s(X)
          \ge (1/20000-2\varepsilon)s(X).\label{eq:weak-correlation}
\end{align}
The equality expands the centering and uses the vanishing of $f$
outside $B$. The first inequality credits each correct sign by at
least the smaller of the two fractions, with a loss of at most twice
its incidence for each error. For the second, the preliminary test
ensures that $p_X$ is at most $.95$, so both fractions are at least
$p_X/20$, and the pieces carry at least $S/1000$ incidence.
In particular
\[
 w_f(X)\ge 10^{-5}s(X),\qquad
 w_f(X)-6Lk_U(X)\ge 10^{-6}\tau .
\]
The first estimate divides \eqref{eq:weak-correlation} by two and
substitutes the chosen $\varepsilon$. The second subtracts at most
$6s(X)/(100A)$ by the witness condition, uses that $A$ is at least
$10^{18}$, and uses that $s(X)$ is at least $\tau$.
This proves that exhausting the list and the predictions
without an edit certifies the absence of a witness.

\begin{procedure}{Deterministic test with at most \(r\) signs}\label{alg:trade}
\item Given the current partition and test, pass if the total incidence
is below the tolerance. Otherwise run the preliminary minimum cut
with weights $s(i)-Sa(i)$ and return its edit if successful.
\item Find a basic point in $\mathcal R$, passing if it is empty.
Start an empty list.
\item At the current point trim the two tails and examine the large
balls in the middle. Return any edit obtained. Otherwise append the
cover. If the list now has $\lfloor8m/\xi^2\rfloor+1$ entries, go
to step~4. Otherwise perform the projected update and return to step~3.
\item For every cover and every assignment of signs to its pieces,
run the minimum cut with weights $w_f$. Return the first successful
edit. If all fail, pass.
\end{procedure}

\begin{proof}[Proof of Theorem~\ref{thm:batch}]
Algorithm~\ref{alg:trade} supplies either \eqref{eq:tag-certificate}
or an edit decreasing the price by at least $10^{-6}\tau/(4L)$.
Indeed passing excludes \eqref{eq:batch-cut}, which suffices for the
certificate. In units of $4L\Delta$, trimming gives at least $.04\tau$,
the edit using small balls gives at least $.8S$, and the two minimum
cut tests give at least $.04S$ and $10^{-6}\tau$ respectively.
An edit is needed only when $S$ is at least $\tau$.
The weaker progress bound changes the number of
restarts by at most a constant factor. Keep the original $r$ fixed
throughout quotient recursion. Each node uses the smaller of $r$
and its own size $N$ as $R$, even when the entire connected input
to a recursive call is smaller than $r$. Each partial cover uses at
most $2^R$ minimum cuts for its assignments. All work per assignment
and the work to obtain the list are polynomial on the bounded-ratio
calls. The proof of Theorem~\ref{thm:scale} uses only polynomially
many such calls and otherwise polynomial work. Thus the extra factor
$2^r$ multiplies the polynomial only once, even with quotient
recursion.

It remains to bound the number of groups uniformly over node sizes.
We have
\[
 K\le 2N/R,\qquad h_0\ge \tfrac18\log_2(2R).
\]
The first estimate rounds up a number at least one. For the second,
the first estimate gives $N/K$ at least $R/2$. Thus one plus the
floor of its binary logarithm is at least the larger of one and
$\log_2 R-1$, which is at least a quarter of $\log_2(2R)$. For $R$ at
most four, one suffices. For larger $R$ the subtracted one is at most
half its binary logarithm. Rounding down to a power of two loses at most another factor of two.
If the node is smaller than $r$, the resulting bound with $R$ equal
to $N$ gives a constant number of groups. Otherwise $R$ is $r$ and
doubling from $h_0$ until the stopping condition holds takes
$O(1+\log(\log(2n)/\log(2r)))$ groups. The integer parameters are
computable by comparisons of integer powers. Taking the maximum
coefficient over all node sizes in Theorem~\ref{thm:active-tree}
and applying the quality analysis of Theorem~\ref{thm:scale} proves
the asserted tradeoff.
\end{proof}
\section{A randomized partition from conditional entropy}
\label{sec:entropy-step}

The boundary of a set costs its full capacity. Inside the set, however,
we may pay less for an edge if both endpoints belong to small parts.
How can we choose the set and its parts at the same time?
We will use one real function per size range to choose the set,
and one vector of nonnegative weights to assign its vertices to parts.
Two estimates on sums of squares will control the variations of these
functions. Each estimate loses a square root when we sum over ranges.

Here is the local problem. Let $\mathcal V$ be a set of $N$ vertices,
with edge set $\mathcal E$ and nonnegative rational capacities $c_{uv}$.
Write $k(Y)$ for the capacity leaving a vertex set $Y$ and
$\mathcal E[Y]$ for its internal edges. Unqualified edge sums run
over $\mathcal E$ once. Let $\mu$ be a probability measure on
$\mathcal V$ with positive rational masses and $x_u$ a rational
Euclidean vector of norm at most one for each vertex $u$. Let $x$ send
$u$ to $x_u$. Unsubscripted norms are Euclidean. The variance of a vector
function is its mean squared distance from its mean. Denote by
$d(u,v)$ the squared distance $\|x_u-x_v\|^2$, by $B$ the variance
$\mathbb E_\mu\|x-\mathbb E_\mu x\|^2$, by $V_d$ the sum
$\sum_{uv}c_{uv}d(u,v)$, and by $W_0$ the total capacity.
For any vector function $g$ write $\mathrm{TV}_c(g)$ for
$\sum_{uv}c_{uv}\|g(u)-g(v)\|_1$, using absolute values for scalars.

Use $m$ levels with precisions $s_j$ indexed from one through $m$.
Choose
\[
 m=1+\left\lceil\log_2\left\lceil\log_2(2N)\right\rceil\right\rceil,
 \qquad s_j=2^{j-1}.
\]
The first choice lets the last precision reach the binary logarithm
of twice the number of vertices. The second doubles the precision at
each step. These numbers are independent of the incidence measure
in Section~\ref{sec:tagged}.

\begin{lemma}\label{lem:ent-step}
Fix positive constants $c_0,b_0$ and a sufficiently large fixed
integer $h_*$. There is a constant $C$ depending only on $c_0,b_0,h_*$
for the following guarantees. Assume the triangle inequalities for $d$, minimum
atom mass at least $c_0/N$, and variance $B$ at least $b_0$.
Given a positive rational tolerance $\omega$ and a failure allowance
$\delta\in(0,1)$, there is a randomized algorithm returning, with
probability at least $1-\delta$, one of the following.
\begin{enumerate}[label=(\roman*)]
\item A nontrivial cut $D$ with
\[
 k(D)\le C\sqrt m(V_d+\omega)\min\{\mu(D),1-\mu(D)\}.
\]
This bounds the capacity per unit of mass on the smaller side.
\item A nonempty set $Y$, a power of two $h$ at least $h_*$,
and a partition $\mathcal Q$ of $Y$ into parts of mass at most
$e^{-h/4}$. Let $\mathcal E_{\mathcal Q}$ denote the edges of
$\mathcal E[Y]$ joining distinct parts. The guarantee is
\[
 k(Y)+h^{-1}\sum_{uv\in\mathcal E_{\mathcal Q}}c_{uv}
       \le C\sqrt m(V_d+\omega)\mu(Y).
\]
This bounds the cost per unit of selected mass when an internal
crossing pays a fraction $1/h$ of its capacity.
\end{enumerate}
The running time is
polynomial in the binary input length, $1+W_0/\omega$ and $\ln(2/\delta)$.
\end{lemma}

We first build nested partitions with controlled entropy. A vertex
will then choose a probability distribution on vertices. We require
two properties in the aggregate. The destination should usually be
near the starting vertex, and the distribution of destinations should
nearly reproduce $\mu$. The first property preserves variation in the
data. The second turns a large conditional likelihood ratio at a
destination into a small set of possible starting vertices.

\subsection{Constructing the nested partitions}
Let $P_0$ be the trivial partition, $P_m$ the singleton partition
and $P_j$ a refinement of its predecessor at each intermediate level.
Write $P_j(u)$ for the cell containing $u$. All entropies are in nats,
with zero contributions from zero masses. Write $H_j$ for the entropy
of $P_j$ under $\mu$, the expected negative logarithm of $\mu(P_j(u))$
when $u$ has law $\mu$. Denote by $y_j$ the change of conditional mean
and by $\beta_j$ its second moment, specifically
\[
 y_j=\mathbb E_\mu[x\mid P_j]-\mathbb E_\mu[x\mid P_{j-1}],
 \qquad \beta_j=\mathbb E_\mu\|y_j\|^2,\qquad \sum_j\beta_j=B.
\]
The first expression subtracts the parent mean from the child mean.
The second averages the squared length of that change. The sum gives
the variance because the changes telescope to the centered input and
each is orthogonal to all functions constant on the preceding cells.

For a law $p$ on vertices let $p^j$ be its law on the cells of $P_j$.
Write $D_{\rm KL}$ for relative entropy, the mean under the first
law of the log likelihood ratio against the second. Let $L_j(p)$
be the average, over parents with law $p^{j-1}$, of the relative
entropy of the conditional child law under $p$ against that under
$\mu$. Ignore parents of zero $p$-mass. Then
\[
 L_j(p)=D_{\rm KL}(p^j\|\mu^j)-D_{\rm KL}(p^{j-1}\|\mu^{j-1})
          \le D_{\rm KL}(p^j\|\mu^j).
\]
The identity splits each log likelihood ratio into a parent term and
a conditional term. The inequality drops a nonnegative relative entropy.

Under the minimum atom bound $c_0/N$, the procedure below finishes
after polynomially many restarts per parent, even if a split search
misses a witness. Take $C_s$ to be $2400$, $C_H$ to be $2C_s+1$ and
$K$ any integer at least $\max\{26C_s,1+\ln(1/c_0)\}$. For every
cell $D$ of $P_j$ at a level $j\in\{1,\ldots,m\}$ we obtain
\begin{equation}\label{eq:ent-bounds}
 \sum_{j=1}^m H_j/s_j\le C_H,\qquad \ln(1/\mu(D))\le K s_j .
\end{equation}
The first condition limits total entropy after scaling. The second
keeps the smallest cell at each level large enough for the later
sampling argument. If no split search misses a witness, for every
positive level $j$ and every probability law $p$ we also obtain,
with $C_E$ taken to be $1024$,
\begin{equation}\label{eq:ent-kl}
 \|\mathbb E_p y_j\|^2\le C_E L_j(p)/s_j .
\end{equation}
This controls the change of mean by the information acquired at that
level alone. We prove the first two conditions by accounting for splits
and mergers, and the third by ruling out large directional tails.

\paragraph{From a directional tail to a split.}
In one current cell, center the conditional input and divide it by two,
obtaining a random vector $X$ of mean zero and norm at most one.
Fix a precision $s$ from our list. Suppose some unit vector $u$ and
some positive threshold $a$ witness a large tail. Denote the
projection by $Z$, its upper tail probability by $p_*$, and the
scaled squared threshold by $h$. Thus
\[
 Z=\langle u,X\rangle,\qquad p_*=\Pr[Z\ge a],\qquad
 h=sa^2,\qquad p_*\ge 2e^{-h}.
\]
The first formula projects onto the witness. The second defines the
tail probability. Its weak inequality includes ties at the threshold.
The third rescales the threshold, and the last is the hypothesis
that the tail is large. In particular $h\ge\ln 2$ because a probability
cannot exceed one.

The algorithm tries all nonempty proper upper sets, keeping tied scores
together, in the projection ordering given
by a rational approximation to an independent standard Gaussian
vector $G$. For analysis only, take expectations over $G$ under a
Gaussian law with mean $16\sqrt{s}\,u$ and identity covariance.
Allow any perturbation of $G$ of norm at most $\sqrt{\ln 2}/4$.
Let $A$ contain the points whose projection onto the perturbed vector
reaches $8\sqrt{s}\,a$. Each projection changes by at most $\sqrt h/4$,
by the norm bound and the lower bound on $h$.
Under the shifted law the expected mass lost from the witness tail
is at most $p_*e^{-29h}$. Indeed each such point has projected mean
at least $16\sqrt h$, with noise variance at most one, so even with
perturbation the Gaussian tail exponent is at least
$(8-1/4)^2h/2$. Similarly the expected mass admitted from below
$a/4$ is at most $e^{-7h}$ since the corresponding mean is at most
$4\sqrt h$ and the exponent is at least $(4-1/4)^2h/2$.
Write $(x)_+$ for $\max\{x,0\}$. Using $b$ for the absolute size of a negative projection, the expected
negative contribution satisfies
\[
 \mathbb E_G\mathbb E_X[(-Z)_+\mathbf1_A]
 \le \sup_{b\in[0,1]} b\exp\!\left(-s(31a/4+16b)^2/2\right)
 \le \frac{a e^{-29h}}{120h}.
\]
The first bound takes the worst Gaussian upper tail for a point
with projection $-b$, including perturbation. The second keeps at
least $29h$ from the square of the first term and $120hb/a$ from
the cross term, then uses the bound one on $z e^{-z}$ for
nonnegative $z$. Both mass bounds and this moment bound hold also
for the worst admissible perturbation, by using the enlarged tail
events pointwise.

Apply Markov's inequality with thresholds $p_*/2$, $p_*/16$ and
$p_*a/100$, respectively. The sum of failure probabilities is
at most
\[
 2e^{-29h}+8e^{-6h}+\frac{100}{240h}e^{-28h}<\frac12 .
\]
The three summands divide the preceding bounds by their thresholds
and use the large-tail hypothesis. The strict inequality follows
by substituting $\ln 2$ for the smallest allowed $h$.
On success, writing $q_A$ for the mass of $A$, we obtain
\[
 q_A\ge p_*/2\ge e^{-h},\qquad
 \mathbb E[Z\mid A]\ge(a/4)(1-1/8)-2a/100\ge a/6 .
\]
The retained tail gives the first bound, and the witness gives
the second. For the third, at most an eighth of $A$ falls below
$a/4$, and the negative contribution divided by $q_A$ is at most
$2a/100$. The final comparison simplifies the coefficients.
The split is nontrivial since the original mean is zero.
The variance of the two conditional means is at least $q_Aa^2/36$
by the contribution of $A$ alone. Denoting the binary entropy by
$H_{\rm bin}$, we have
\[
 H_{\rm bin}(q_A)\le q_A(1+\ln(1/q_A))\le q_A(1+h)
                         \le (5/2)q_A h .
\]
The complement contributes at most $q_A$ by the tangent bound for
the logarithm. Next use the lower bound on $q_A$, then the lower
bound $\ln 2$ on $h$. Consequently the variance gain exceeds
$H_{\rm bin}(q_A)/(100s)$ even on the halved data.

The shifted Gaussian likelihood ratio against the original law has
second moment $e^{256s}$ by the normal moment generating function.
Cauchy--Schwarz applied to this ratio times the event indicator
therefore gives probability at least $e^{-256s}/4$ under the
original law. This is inverse polynomial since the largest precision
is less than twice $\lceil\log_2(2N)\rceil$. The algorithm needs
neither the witness nor its threshold.

\paragraph{Splitting and merging within a parent.}
Use the following procedure at each intermediate level, processing
each parent separately. Start with one child, the whole parent.
Within its conditional law let $\mathcal B$ denote
the variance of the current child means on the original data and $H$
the entropy of the current children. Maximize locally the potential
$\mathcal B-H/(C_s s_j)$.

Search within each nonsingleton current child by the Gaussian test, evaluating
the variance gain and binary entropy conditionally in that child.
For a split into $A$ and its complement in that child, write $q_A$
for the conditional mass of $A$ and $x_A,x_{A^c}$ for the two means.
Accept exactly when the halved-data gain
$q_A(1-q_A)\|x_A-x_{A^c}\|^2/4$ reaches $\widehat H/(110s_j)$,
using a rational estimate $\widehat H$ of $H_{\rm bin}(q_A)$ with
relative error at most $1/100$. This accepts every split guaranteed
above and ensures actual gain at least the true entropy divided by
$120s_j$. Returning to the original data can only increase the gain.
Multiplying both increments by the child mass converts this comparison
to the parent law. Thus each accepted split raises the potential by
at least the entropy increment divided by $C_s s_j$.

Also merge two children $A,B$, of masses $a$ and $b$ in increasing order,
when a rational estimate of $\ln(b/a)$ reaches the midpoint
$(17/2)C_s s_j$ of $8C_s s_j$ and $9C_s s_j$. Use additive error
less than $C_s s_j/4$. Every executed merger then has log ratio above
the lower endpoint, and absence of a merger bounds every log ratio by
the upper endpoint. If $x_A,x_B$ are the child means, the variance
loss is
\[
 \frac{ab}{a+b}\|x_A-x_B\|^2\le 4a .
\]
The expression results from replacing the two means by their weighted
average. The bound uses the original unit ball and the fact that the
prefactor is at most the smaller mass. The entropy saving is at least
$a\ln(b/a)$ from the smaller child alone. The potential thus increases
by at least $4a$.

Restart the tests in this parent after every change. Finish only when
no merger applies and every current child passes the split search.
The potential starts at zero and never exceeds four by the diameter
bound. Each nonempty piece has conditional mass at least $c_0/N$.
In a split the smaller piece therefore contributes at least
$(c_0/N)\ln 2$ to the entropy increment. Thus each change raises the
potential by at least $c_0/(2NC_s s_j)$, since $\ln 2$ exceeds $1/2$
and the merger gain is at least $4c_0/N$. Hence
$\lceil8NC_s s_j/c_0\rceil$ restarts per parent suffice even if a
split search misses a witness. In Section~\ref{sec:precision3} we bound the probability
of any such miss.

Nonnegativity of the potential gives conditional entropy at most
$4C_s s_j$. Hence the largest conditional mass is at least
$e^{-4C_s s_j}$, since entropy dominates the negative logarithm
of the largest mass. The merger test then gives minimum conditional
mass at least $e^{-13C_s s_j}$. The sum of precisions through level
$j$ is less than $2s_j$ by geometric growth. Multiplying conditional
masses along each path proves the second part of \eqref{eq:ent-bounds}
with $K$ any integer at least $26C_s$ and at least $1+\ln(1/c_0)$.
The latter choice covers the last, forced singleton partition by the
input mass bound.

Averaging the nonnegative parent potentials at any intermediate level
gives $H_j-H_{j-1}\le C_s s_j\beta_j$. Here the entropy increment
averages the conditional entropies, and $\beta_j$ averages the
corresponding variances of child means. Therefore
\[
 \sum_j H_j/s_j\le 2C_s B+1\le 2C_s+1 .
\]
For the first inequality, expand intermediate entropies into their
increments. Each reciprocal precision and its successors sum to at
most twice that reciprocal, and the last term contributes at most
$\ln N/s_m$, hence at most one. For the second, the variance is at
most the second moment of vectors in the unit ball. Use the last
constant as $C_H$.

\paragraph{From the absence of splits to relative entropy.}
Condition on the history before a split search. If any direction
and threshold witness a large tail in the current child, fix one such
pair for the analysis. The success bound for that pair bounds the
probability that the search accepts no split. A union bound over
searches therefore suffices even though there are infinitely many
directions. On the event of no missed search, each final child has
no such witness. This also holds for a singleton by centering.

Within a parent at level $j-1$ let $Z$ be the projection of the
centered \emph{original} data onto any unit direction. For $j>1$
apply the preceding conclusion to the two signs of $Z/2$ at threshold
$a/2$ and precision $s_{j-1}=s_j/2$. Adding the two probabilities
gives $\Pr(|Z|\ge a)\le 4\exp(-s_j a^2/8)$ for every positive $a$.
For the first level the same bound follows from $|Z|\le 2$ by the
diameter bound and $4\exp(-1/2)>1$. With $Z'$ an
independent copy within that parent, the symmetric variable $Z-Z'$
has two-sided tail at most $8\exp(-s_j a^2/32)$ by the union bound
at half the threshold. For each positive integer $k$ its moment of
order $2k$ is at most $8 k!(32/s_j)^k$ by integrating this tail
against $2k a^{2k-1}\,da$. Thus for real $t$,
\[
 \mathbb E e^{tZ}\le\mathbb E e^{t(Z-Z')}
 \le 1+8(e^{32t^2/s_j}-1)\le e^{256t^2/s_j}.
\]
The first step is Jensen's inequality over the centered copy.
The second uses the vanishing odd moments, the even moment bounds
and the fact that $(2k)!$ dominates $(k!)^2$. The last uses the
constant and linear terms in the eighth power of one plus the
nonnegative expression in parentheses.

Let $v$ be the conditional child mean of $y_j$ under an arbitrary
child law and let $D_*$ be the relative entropy of that law against
the conditional prior. For every vector $a$,
\[
 \langle a,v\rangle
 \le D_*+\ln\mathbb E_\mu[e^{\langle a,y_j\rangle}\mid\text{parent}]
 \le D_*+256\|a\|^2/s_j .
\]
For the first bound subtract the mean log likelihood ratio, apply
Jensen's inequality to the logarithm and extend the sum to all prior
atoms. For the second apply conditional Jensen within each child
and the preceding exponential moment estimate in the direction of
$a$ (the zero vector is immediate). Taking $a$ to be $s_jv/512$
and collecting terms gives $\|v\|^2\le 1024D_*/s_j$ by completing
the square. Averaging over parents under $p$ and using convexity
of the squared norm proves \eqref{eq:ent-kl} with $C_E$ set to $1024$.

\subsection{Retaining variance on a range of levels}
The partitions separate scales, but transporting a vertex can mix
them. We show that transporting only a small distance in expectation
preserves a constant amount of variance near any interval that
originally carried at least a third of it.

Assume \eqref{eq:ent-bounds} and \eqref{eq:ent-kl} with nonnegative
constants. Let $U,W$ be any coupled vertices with both marginals $\mu$.
For each vertex $u$ write
$z_j(u)$ for the conditional mean of $y_j(W)$ given $U=u$,
so only the starting vertex is fixed in this expectation.
For positive levels $i$ preceding $j$ in this sequence,
\begin{equation}\label{eq:off3}
 |\mathbb E\langle y_i(U),y_j(W)\rangle|
 \le\sqrt{C_E\beta_i H_i/s_i}\,2^{-(j-i)/2}.
\end{equation}
To prove this, condition on $P_i(U)$ and apply \eqref{eq:ent-kl}
to the conditional law of $W$. For each conditioning cell, the increment
$L_j$ is at most the relative entropy on $P_j(W)$ by the chain rule.
Averaging this entropy gives the mutual information between $P_i(U)$
and $P_j(W)$ since $W$ has marginal $\mu$. It is at most $H_i$ by
nonnegativity of the conditional entropy of $P_i(U)$ given $P_j(W)$.
Consequently the conditional mean of $y_j(W)$ has second
moment at most $C_E H_i/s_j$. Cauchy--Schwarz against $y_i(U)$
and geometric growth of the precisions give \eqref{eq:off3}.
The same bound holds with $U$ and $W$ interchanged by symmetry.
Only from here on do we require expected distance at most $b_0/100$.

Using $r$ for the separation of two levels, choose a fixed
positive integer $q$ such that
\[
 2\sqrt{C_E C_H}\sum_{r=q+1}^{\infty}2^{-r/2}<b_0/20 .
\]
The series starts one level beyond the allowed separation $q$.
The bound is attainable by convergence of the geometric series.
Fix an integer cutoff $m_0$ at least three, to be chosen below.
For $m$ at least $m_0$, split the levels into three consecutive
intervals with respective endpoints $e_1,e_2,m$ given by
\[
 \left\lfloor10\log_2\lceil\log_2 m\rceil\right\rfloor,\qquad
 \left\lfloor10\log_2 m\right\rfloor,\qquad m .
\]
For smaller $m$, use just the first interval ending at $e_1=m$,
so it covers every level. Let $I$ be a heaviest interval
under weights $\beta_i$, let $B_I$ be its weight, and let $J$
consist of all levels within $q$ positions of $I$. Then
\[
 \mathbb E\left\langle\sum_{i\in I} y_i(U),x_W-\mathbb E_\mu x\right\rangle
       \ge B_I-\sqrt{B_I b_0/100}\ge b_0/4 .
\]
In the first bound replacing $x_W$ by $x_U$ gives $B_I$ by
orthogonality. The displayed error bounds the replacement by
Cauchy--Schwarz and the expected distance assumption. The second
bound uses that $B_I$ is at least $b_0/3$ and the error is then
at most $\sqrt{3/100}$ times $B_I$.

Expand the second vector into its levels. For each fixed index
difference, Cauchy--Schwarz and \eqref{eq:ent-bounds} bound the sum
of $\sqrt{\beta_i H_i/s_i}$ over the earlier indices by
$\sqrt{B C_H}$. Thus the total absolute contribution beyond $q$
positions in either direction is below $b_0/20$ by \eqref{eq:off3}
and the choice of $q$. In each remaining term replace $y_j(W)$ by
$z_j(U)$ using conditional expectation. We obtain
\[
 \frac{b_0}5\le (2q+1)\sqrt{B_I\sum_{j\in J}\mathbb E\|z_j(U)\|^2}.
\]
This subtracts the distant contribution and applies Cauchy--Schwarz
on each of at most $2q+1$ remaining diagonals.
Since each $z_j$ has mean zero and $B_I$ is at most one, the sum of
variances is at least the square of $b_0/(5(2q+1))$.

For a sufficiently small positive constant $c_*$ take the marginal
tolerance $\rho$ to be $c_*/(Nm^2)$. Now keep the law of $U$ exact,
allow the law of $W$ an $\ell_1$ error of at most $\rho$ from $\mu$,
and require expected distance at most $b_0/200$.
Couple $W$ to an exact marginal by
keeping the common mass of the two laws. This changes the vertex
with probability at most $\rho$, increases the expected distance
by at most $4\rho$, and changes each $z_j$ by a function of squared
$L^2(\mu)$ norm at most $16\rho$ by Jensen's inequality and the
norm bound two on $y_j$. Centering contracts this norm. Choose $c_*$
so $4c_*$ is at most $b_0/200$ and $4\sqrt{c_*}$ is at most
$b_0/(10(2q+1))$. Then with $b_1$ the square of this last fraction,
\begin{equation}\label{eq:keep3}
          \sum_{j\in J}\operatorname{Var}_\mu(z_j)\ge b_1 .
\end{equation}
Indeed the exact coupling meets the original distance condition,
and its direct sum of centered functions has norm at least
$2\sqrt{b_1}$. The change has norm at most $4\sqrt{m\rho}$, hence
at most $\sqrt{b_1}$ by the chosen tolerance.

\subsection{How the optimizing law varies}
\label{sec:b3part-hessian}
Keep the nested partitions of the nonempty finite set $\mathcal V$
from the trivial partition to singletons, with $m$ positive levels
and strictly positive prior $\mu$. Allow arbitrary positive precisions
for now. For each cell $D$ at a positive level $j$, write $D^-$ for
its unique parent and $\pi_D$ for $\mu(D)/\mu(D^-)$.
The denominator is positive by the prior assumption.
Cells are indexed by level, so a repeated cell still has a specified
parent. For a law $p$ let $p_D$ denote the cell mass and $r_D$
the ratio $p_D/p_{D^-}$ whenever the denominator is positive.
Use $p_w$ for the mass of a vertex $w$.
For each cell at a positive level let $\psi_D$ be a continuous convex
function on $[0,1]$, twice continuously differentiable at positive
arguments, with derivatives taken from the left at one.
Define the regularizer $F$ by
\[
 F(p)=\sum_{j=1}^m\frac1{s_j}\sum_{D\in P_j} p_{D^-}
 \left[r_D\ln(r_D/\pi_D)+\psi_D(r_D)\right].
\]
This weights each conditional relative entropy and its additional
convex penalty by the parent mass and the reciprocal precision.
At zero parent mass take the continuous value zero. For a real vector
$a$ indexed by vertices write $\operatorname{osc}(a)$ for the
difference between its largest and smallest entries. Given a positive
number $\lambda$, denote by $p(a)$ the law maximizing
$a\cdot p-\lambda F(p)$ over the simplex.

\begin{lemma}\label{lem:b3part-hessian}
For any strictly positive prior $\mu$, positive $\lambda$ and
positive precisions doubling at each step, any two score vectors
$a,a'$ satisfy
\[
 \left(\sum_{j=1}^m\left(
       \frac{\|p^j(a')-p^j(a)\|_1}{s_j}
                 \right)^2\right)^{1/2}
 \le \frac{\operatorname{osc}(a'-a)}{\lambda}.
\]
This bounds the changes of all the cell laws together. The
level-zero difference vanishes because the total mass is fixed.
For each cell we may add a positive linear combination of hinges
to $\psi_D$ or replace $\psi_D$ by such a combination. Each hinge
has the form $(r-b)_+$ for conditional mass $r\in[0,1]$ and a fixed
threshold $b$.
\end{lemma}
\begin{proof}
By the identity for $L_j$, the entropy part of $F$ is a positive
combination of the relative entropies on $P_j$. Each coefficient
is the current reciprocal precision minus the next, taking the next
to be zero at the last level. The last coefficient is thus $1/s_m$.
The other terms are convex by the perspective operation, which sends
a convex function $\phi$ to the function $(x,y)\mapsto y\phi(x/y)$
on the cone of admissible pairs. This follows by weighting the two
arguments of $\phi$ in proportion to their denominators.
Strict convexity of the final relative entropy gives a unique
maximizer. It is interior since moving toward $\mu$ from the boundary
gives a negative infinite directional derivative of the final relative
entropy, whereas the other convex terms have directional derivatives
bounded above by their secant slopes.

Consider the segment from $a$ to $a'$ parameterized on $[0,1]$.
In the smooth case its optimizer $p$ is differentiable by the implicit
function theorem, because the last entropy gives a positive definite
Hessian on the simplex tangent space, the space of vectors with
coordinate sum zero. Write $q$ for the derivative
of $p$, and $q_D$ for its sum on $D$. Write $f$ for $(a'-a)/\lambda$
and $f_j$ for its conditional mean on $P_j$ under $p$. Define $R_j$
on each cell by the ratio $q_D/p_D$, including level zero where
the derivative of total mass vanishes. The $R_j$ are conditional
means of the final ratio under $p$. Thus both sequences are
martingales for the current $p$. Let $\Delta$ denote first
differences in the level index.

The next identity holds for any interior law $p$ and tangent vector $q$
with the same definitions of the ratios.
On a cell $D$ at level $j$ put $b_j$ equal to $1+r_D\psi_D''(r_D)$,
at least one by convexity. The smooth $F$ is twice continuously
differentiable at $p$ since all cell masses are positive, with
\[
     \nabla^2 F(p)[q,q]
       =\sum_{j=1}^m\frac1{s_j}\mathbb E_p[b_j(\Delta R_j)^2].
\]
Indeed the second differential of a perspective is
$\phi''(x/y)(dx-(x/y)dy)^2/y$ by differentiation. Here the
difference inside the square is $p_D\Delta R_j$ and the entropy
contributes curvature $1/r_D$. Substitution gives the formula.

We differentiate with varying penalties to cover both uses below.
On $[0,1]$ let the score $a(t)$ and smooth penalties defining
$F_t$ vary, with interior maximizers $p(t)$. At a given parameter
assume $a(t),p(t)$ differentiable and $\nabla F_t(p)$ jointly
differentiable in $(t,p)$ there, using one-sided derivatives at the
endpoints. Take $p=p(t)$ and $q=\dot p(t)$ at this parameter.
Use $f$ for $\dot a(t)/\lambda-\partial_t\nabla F_t(p)$,
holding $p$ fixed in the partial derivative, and $f_j$ for its
conditional means as before. For another tangent vector $q'$ use
$R'_j$ for its corresponding ratios. At each $t$, the score minus
$\lambda\nabla F_t(p(t))$ pairs to zero with $q'$ by stationarity
under the mass constraint. Differentiating this pairing with $q'$
fixed and dividing by $\lambda$ yields
\[
 \sum_{j=1}^m\frac1{s_j}\mathbb E_p[b_j\Delta R_j\Delta R'_j]
       =\sum_{j=1}^m\mathbb E_p[\Delta f_j\Delta R'_j].
\]
The left side is the bilinear form of the preceding Hessian.
The right side expands $f\cdot q'$ as the expectation of $fR'_m$,
using orthogonality of distinct martingale differences and zero
mean of $R'_m$. Return to the score segment with fixed penalties,
so $f$ is again $(a'-a)/\lambda$. Fix one level $j$ and use the tangent vector with
entries $p_w\Delta R_j(w)$. Its only nonzero difference is at level
$j$, because that increment has conditional mean zero on each parent.
It follows that
\[
 \sum_j\mathbb E_p[(\Delta R_j/s_j)^2]
    \le\sum_j\mathbb E_p[(\Delta f_j)^2]
    =\operatorname{Var}_p(f)\le \operatorname{osc}(a'-a)^2/(4\lambda^2).
\]
First use the lower bound one on $b_j$ and Cauchy--Schwarz for the
test at each level, then sum the squared bounds. The equality uses
orthogonality. The last inequality measures deviations from the
midpoint of the range instead of the mean.

The $\ell_1$ norm of the derivative of the law on $P_j$ is
$\mathbb E_p|R_j|$ by the definition of the ratios. Moreover
\[
 \sum_j\frac{(\mathbb E_p|R_j|)^2}{s_j^2}
 \le\sum_j\frac{\mathbb E_p[R_j^2]}{s_j^2}
 \le\frac43\sum_j\frac{\mathbb E_p[(\Delta R_j)^2]}{s_j^2}.
\]
The first step is Jensen's inequality. The second expands the second
moments by orthogonality and sums reciprocal squared precisions from
each increment onward, a geometric series of ratio $1/4$.
Combining its factor $4/3$ with the preceding factor $1/4$ leaves $1/3$
before taking a square root.
The triangle inequality for the integral of the derivative gives the
claim. For hinges, approximate uniformly by smooth convex functions.
Their perspectives converge uniformly since parent masses are at
most one, and compactness and uniqueness give convergence of the
optimizers. The stated inequality passes to the limit.
\end{proof}

\paragraph{Decomposing the mass of a child.}
Let $\mathcal H$ be a nonempty finite list of consecutive powers of two
from $2^{k_0}$ through $2^{k_1}$ for nonnegative integer exponents.
For each $h\in\mathcal H\cup 2\mathcal H$ (the listed scales and their doubles) define
the excess mass $A_{D,h}$, and for $h\in\mathcal H$ define the difference $B_{D,h}$,
by
\[
 A_{D,h}(p)=(p_D-e^h\pi_D p_{D^-})_+,\qquad
 B_{D,h}(p)=A_{D,h}(p)-A_{D,2h}(p).
\]
The first measures mass above a multiple of the conditional prior.
The second retains only the increment between adjacent thresholds.
For any nonnegative $p_D,p_{D^-},\pi_D$, these increments are
nonnegative by monotonicity and sum over $\mathcal H$ to at most $p_D$
by telescoping.

In order to bound the support of a label we must also exclude parents
whose probability is exceptionally small. Fix a number $\xi\in(0,1)$,
let $\delta_h$ denote $\xi e^{-h/2}$, and let $\chi$ be the ramp
$t\mapsto\min\{1,(t-1)_+\}$. For a refinement $P_j$ of $P_{j-1}$
and laws $p,\mu$ with positive $\mu$-mass on every parent, use the clipped weights
\[
 B'_{D,h}(p)=B_{D,h}(p)
    \chi\left(\frac{p_{D^-}}{\delta_h\mu(D^-)}\right).
\]
This turns off the weight below the parent threshold and retains it
in full above twice that threshold. For every $h\in\mathcal H$,
\[
 \sum_{D\in P_j}(B_{D,h}-B'_{D,h})\le2\delta_h,\qquad
 B'_{D,h}>0\ \Longrightarrow\ p_D>\xi e^{h/2}\mu(D).
\]
The loss is at most the total mass of parents below twice their
thresholds. Positivity requires both a parent above its threshold
and a positive excess for the child. Multiplying these two strict
conditions proves the last bound.

For strictly positive $\mu$ and any two probability laws
$p,\widetilde p$ on $\mathcal V$, use their marginals on children
and parents, with entries $p_D,p_{D^-}$ and $\widetilde p_D,\widetilde p_{D^-}$.
Then
\begin{equation}\label{eq:ent-clip}
 \sum_{h\in\mathcal H}\sum_{D\in P_j}|B'_{D,h}(p)-B'_{D,h}(\widetilde p)|
      \le \|p^j-\widetilde p^j\|_1+
                       4\|p^{j-1}-\widetilde p^{j-1}\|_1 .
\end{equation}
To see this, interpolate the measures linearly. For each child
at most one threshold interval has a nonzero derivative in the
child mass, and this derivative is one before clipping. At that
interval the absolute derivative in the parent mass is at most
$r_D$. At saturated intervals the parent derivatives have magnitudes
$(e^{2h}-e^h)\pi_D$, which sum to at most $r_D$ by telescoping.
These derivative rules hold almost everywhere along the segment.
If $p_D=e^h\pi_D p_{D^-}$ throughout an interval, take the derivative
of that hinge to be zero in \emph{both} differences containing it.
The affine piece and the zero piece have the same derivative along
that interval. A parent of identically zero mass contributes zero. The ramp adds a derivative bounded
in magnitude by $2B_{D,h}/p_{D^-}$, since on its linear piece the
parent mass is at most twice its threshold. This adds at most $2r_D$
after summation over $h$. The child ratios sum to one in a parent.
Integrating now proves \eqref{eq:ent-clip}. Without clipping,
under the same hypotheses apart from $\xi$, we obtain
\[
 \sum_{h\in\mathcal H}\sum_{D\in P_j}|B_{D,h}(p)-B_{D,h}(\widetilde p)|
      \le \|p^j-\widetilde p^j\|_1+
                       2\|p^{j-1}-\widetilde p^{j-1}\|_1 .
\]
Indeed, omitting the ramp removes its contribution to the parent term.

\paragraph{Changing the coefficients of the hinges.}
For each level $i$ from one through $m$ let $\mathcal H_i$ be a finite set
of positive scales. For a nonnegative array $t$ indexed by $i$ and
$h\in\mathcal H_i$, define
\[
 F_t(p)=\sum_{i=1}^m\frac1{s_i}
 \left(L_i(p)+\sum_{h\in\mathcal H_i}t_{ih}h\sum_{D\in P_i}A_{D,h}(p)\right).
\]
Here we use the same excess formula at arbitrary positive scales,
so each conditional penalty adds $t_{ih}h(r_D-e^h\pi_D)_+$ per
scale and zero-mass parents contribute zero. For a fixed score $a$
and positive $\lambda$, let $p(t)$ maximize $a\cdot p-\lambda F_t(p)$
on the simplex. Here it suffices that the sum of the positive
precisions through each level $k$ be less than $2s_k$. This makes
the precisions strictly increasing, so the preceding strict convexity
and interiority arguments still apply. For any cell $D$ at a positive
level $j$ and two nonnegative arrays $t,t'$,
\begin{equation}\label{eq:b3part-offset}
 |\ln p_D(t')-\ln p_D(t)|
       \le 4s_j\sum_{i=1}^m\sum_{h\in\mathcal H_i}\frac h{s_i}|t'_{ih}-t_{ih}|.
\end{equation}
This bound on \emph{logarithms} will let us keep small probabilities
small when averaging over random coefficients.

For the proof, smooth each hinge by averaging its threshold multiplier
$e^h$ against a smooth density supported in a short interval about
that value. Use the same density for all children of each parent.
For a fixed positive multiplier $b$, call a child $C$ active if its
ratio exceeds $b\pi_C$. Write $C_i(w)$ for the cell of vertex $w$
at level $i$. For the derivative calculation extend cell masses linearly
in the atom masses, including the root mass $\sum_w p_w$. This
preserves every derivative tangent to the simplex.
At differentiability points the derivative in coordinate
$w$ of the sum of excess masses at level $i$ is
\[
 {\bf1}_{C_i(w)\ {\rm active}}-
     \sum_{\substack{C\ {\rm active\ child}\\\text{of }C_{i-1}(w)}}b\pi_C .
\]
The first term differentiates the child mass and the second the
common parent mass. The subtracted sum is at most the sum of the
active child ratios, hence at most one. The absolute derivative
remains at most one after averaging.

Along the segment of coefficients, use $f$ for the negative partial
derivative along that segment of the gradient of $F$, evaluated with
the law held fixed. Thus
\[
 \operatorname{osc}(f)\le2\sum_{i,h} h|t'_{ih}-t_{ih}|/s_i .
\]
This uses the derivative bound for each hinge sum and counts the
two extrema. The differentiated optimality equation of
Lemma~\ref{lem:b3part-hessian} holds with this $f$, since both
penalty derivatives carry the same factor $\lambda$. Testing against
all differences at level $i$ shows that
$b_i\Delta R_i/s_i-f_i$ is constant on each parent, being orthogonal
to every function of the children with mean zero there. Solving for
this constant gives
\[
 \Delta R_i=\frac{s_i}{b_i}
 \left(f_i-\frac{\mathbb E_p[f_i/b_i\mid P_{i-1}]}
                    {\mathbb E_p[1/b_i\mid P_{i-1}]}\right).
\]
Indeed the parent mean of the left side vanishes, which determines
the weighted average on the right. This yields
$|\Delta R_i|\le s_i\operatorname{osc}(f)$ because the weighted
average and $f_i$ lie in the same range and $b_i$ is at least one.
Sum through level $j$ to bound the logarithmic derivative $R_j$,
using that the sum of precisions is less than $2s_j$. Integration
proves \eqref{eq:b3part-offset} in the smooth case. The logarithms
converge under uniform approximation of the hinges by interiority
of the limiting optimizer.

\subsection{Sharing one random price across levels}

Return to the integer precisions $s_j=2^{j-1}$ of the construction,
with the nested partitions and cell bounds of \eqref{eq:ent-bounds}.
The selected interval $I$ determines a set $\mathcal H$ of powers
of two. Each will specify a discount as in Section~\ref{sec:tagged}.
Here we call them tags, reserving the conversion to the legal tags
of the tree for Section~\ref{sec:ent-tree}.
For the first interval the set is empty. For the second interval
take $a$ to be $\lceil\log_2 m\rceil^5$, and for the third take
$a$ to be $m^5$. In these latter two cases use all powers $2^k$
with nonnegative integer $k$ from the smallest such power at least
$a$ through the largest at most $K\max_{j\in J}s_j$. An empty
$J$ or a range containing no such power gives the empty set.
We take $m_0$ large enough that $a$ is at least $\max\{1,h_*\}$
and the range contains a power of two in both cases.

For a law $p$ let $R_h(p)$ aggregate the child weights for tag $h$
over the retained levels $J\subseteq\{1,\ldots,m\}$. Given a vector $t$ of prices in $[1,3/2]$
indexed by the tags, define a penalty $F_t$ as follows.
\[
 R_h(p)=\sum_{j\in J}\frac{h}{s_j}\sum_{D\in P_j} B_{D,h}(p),
 \qquad
 F_t(p)=\sum_{j=1}^m\frac{L_j(p)}{s_j}+\sum_{h\in\mathcal H}t_h R_h(p).
\]
The first definition weights each increment by the threshold divided
by the precision. The second adds a single price for each such
aggregate to the entropy cost. Here $L_j(p)$ sums
$p_D\ln(r_D/\pi_D)$ over $D\in P_j$ by conditioning on the parent,
with zero contribution for zero child or parent mass.
At any positive level $j$ the hinges vanish
identically above $Ks_j$, since $\pi_D$ is at least $\mu(D)$, which
is at least $e^{-Ks_j}$ by \eqref{eq:ent-bounds}. Thus if
$\mathcal H$ is nonempty, the last subtracted hinge at twice
the largest tag vanishes at every retained level. Expanding
the remaining differences, the coefficient of $h A_{D,h}/s_j$ on a
retained level for a listed tag is $t_h-t_{h/2}/2$, using zero for
a missing predecessor. This is at least $1/4$ by the price range.
Both estimates of the preceding subsection therefore apply for
any positive $\lambda$, restricting \eqref{eq:b3part-offset} at each
retained level $i$ to tags at most $Ks_i$.

Sample the prices independently with common density $f$ given by
$960(z-1)^2(3/2-z)^2$ on $[1,3/2]$ and zero elsewhere. The factor
normalizes the density by integration. Fix a small positive rational
$\epsilon$ and a vector $\eta$ of offsets on the vertices. For
each starting vertex $u$, let $V(u,t)$ be the optimal value and
$p_{u,t}$ the unique maximizing law in
\begin{equation}\label{eq:resp3}
 V(u,t)=\max_p\left\{
        -\sum_w p_w\big(d(u,w)/2+\eta_w\big)-\epsilon F_t(p)
          \right\}.
\end{equation}
This optimizes the negative travel cost adjusted by the offsets and
regularized at strength $\epsilon$. Draw $U$ from $\mu$ independently
of $t$ and choose $W$ with law $p_{U,t}$ conditionally on both.
Use offsets for which the marginal of $W$ has $\ell_1$ error at most
$\rho$ and the expected distance is at most $b_0/200$.
Section~\ref{sec:precision3} constructs such offsets.

For that construction we record the cost of staying at $U$.
Write $\delta_U$ for the point mass there. For a law $p$ and a cell
$D$ at a positive level we have
\[
 \sum_h h B_{D,h}(p)\le 2p_D\ln(1/\pi_D),\qquad
 \mathbb E_{U,t}F_t(\delta_U)\le 4C_H .
\]
For the first bound each nonzero increment is at most $p_D$ and
requires a tag below $\ln(1/\pi_D)$, since conditional mass is at most
one. Such dyadic tags sum to at most twice that logarithm.
For the second, at a point mass the conditional entropy cost on its
path is precisely the negative log conditional prior. Its expectation
at level $j$ is the entropy increment. The first bound and the
maximum price multiply this cost by at most three in the additional
penalty. Apply \eqref{eq:ent-bounds} after adding the entropy itself.

\paragraph{Why some tag has significant mass.}
Consider the second and third intervals with $m$ at least $m_0$.
The conditional mean
$z_j(u)$ averages $\mathbb E_{p_{u,t}}y_j$ over prices.
Consequently
\[
       \sum_{j\in J}s_j^{-1}\mathbb E_{U,t} L_j(p_{U,t})\ge b_1/C_E .
\]
This follows from \eqref{eq:keep3} by bounding each variance by
the second moment, applying Jensen over prices and using
\eqref{eq:ent-kl}. For any strictly positive law $p$, in particular
$p_{U,t}$ at fixed $U,t$, and any cell $D$ of $P_j$ with $j\in J$,
let $r$ denote the log likelihood ratio $\ln(r_D/\pi_D)$. Discard terms $p_D r$
with $r$ below $4a$. The loss in the display is at most
$4a\sum_{j\in J}1/s_j$ because the cell masses sum to one at each
level. This tends to zero since the interval endpoints ensure the
minimum precision in $J$ is at least $2^{-q-1}a^2$ and the precisions
double. Take the cutoff large enough that the loss is at most
$b_1/(2C_E)$.

Each remaining $r$ is at most $Ks_j$ by the cell mass bound.
Choose a power of two $h$ in $[r/4,r/2]$, which is a listed tag.
Indeed the interval spans a factor of two, starts at or above $a$
and ends at or below $Ks_j$. The first bound below holds for every
such $h$, and the second for every cell at every retained level.
\[
 h A_{D,h}(p)\ge p_D r(1-e^{-2})/4,\qquad
 \sum_h h B_{D,h}(p)\ge \tfrac12\sum_h h A_{D,h}(p).
\]
The first bound uses the lower endpoint for $h$ and the upper one
in the factor $1-e^{h-r}$, since $r$ is at least four. The second
shifts the index of the negative terms one place, halving the
coefficient and using the vanishing last hinge. Taking $b_2$ to be
$b_1/(32C_E)$ yields
\begin{equation}\label{eq:retain3}
              \sum_{h\in\mathcal H}\mathbb E_{U,t} R_h(p_{U,t})\ge b_2 .
\end{equation}
Indeed the retained entropy contributes at least $b_1/(2C_E)$
and the two comparisons retain at least a sixteenth of it.
This argument applies to any family of laws continuous in the
prices with the stated marginal and expected distance bounds.
Zero child masses contribute zero and may be skipped in the
logarithmic calculation.

\paragraph{Small support after averaging.}
Take $\xi$ to be $1/2$ in the cutoff. For each tag $h$ use labels
$(j,D)$ with $j\in J$ and $D\in P_j$. Write $q_{h,j,D}(u)$ for the coordinate
$(j,D)$ of the vector $q_h(u)$ of label weights, and $b_h(u)$ for
the total weight before clipping. We use
\[
   q_{h,j,D}(u)=\frac h{s_j}\mathbb E_t B'_{D,h}(p_{u,t}),
   \qquad b_h(u)=\mathbb E_t R_h(p_{u,t}).
\]
The vector averages the clipped weights. The scalar averages the
original total weight without clipping. We claim that, for each
coordinate, even the set of vertices $u$ with $B'_{D,h}(p_{u,t})$
positive at \emph{some} price $t$ has $\mu$-mass at most $e^{-h/4}$.
This set contains the support of $q_{h,j,D}$.
The marginal condition alone controls an average over
prices, whereas a single favorable price could activate a coordinate.

Write $s_{\max}$ for the largest precision in $J$. For each cell $D$
at a level in $J$,
\[
 |\ln p_{u,t}(D)-\ln p_{u,t'}(D)|
      \le 12 K m s_{\max}\,\|t-t'\|_\infty .
\]
Apply \eqref{eq:b3part-offset}. Each combined coefficient changes
by at most $3/2$ times the price change in sup norm. At a given
level the sum of potentially nonzero tags is at most twice $K$
times that precision, by geometric growth. Indeed only hinges of
tag at most $Ks_j$ can contribute. Summing over at most $m$ levels
and multiplying by $4s_{\max}$ gives the displayed constant.

About any $t_0\in[1,3/2]^{\mathcal H}$ take the box of sup-norm
radius $r=(12Kms_{\max})^{-1}$, intersected with the price domain.
For $K,m,s_{\max}$ at least one its probability is at least
$(c r^3)^{|\mathcal H|}$ for a universal positive constant $c$.
Indeed each coordinate interval contains a segment of length $r$
and the density vanishes only quadratically at the endpoints.
For fixed $K,q$, in the second interval there are $O(1+\ln m)$ coordinates and
$s_{\max}$ is at most $2^q m^{10}$. In the third there are $O(m)$
coordinates and $s_{\max}$ is at most $2^m$. Thus the negative log
box probability is respectively $O((1+\ln m)^2)$ and $O(m^2)$.
Both are $o(a)$ uniformly over $t_0$ by the choices of the minimum tag.

If a price activates the clipped coordinate, its probability of $D$
exceeds $e^{h/2}\mu(D)/2$ by the cutoff. The probability drops by
a factor at most $e$ throughout its box by logarithmic sensitivity.
Increase the cutoff on $m$ so the negative log box probability plus
$\ln(2e)$ is at most $a/6$. We obtain
\[
 \mathbb E_t p_{u,t}(D)\ge e^{h/3}\mu(D),\qquad
 \mathbb E_{U,t}p_{U,t}(D)\le \mu(D)+\rho\le 2\mu(D).
\]
The first bound integrates over the box. The second invokes the
aggregate marginal error. The third uses the minimum atom mass and
the additional choice that $c_*$ is at most $c_0/2$.
By Markov's inequality the mass of all such vertices is at most
$2e^{-h/3}$, bounded by $e^{-h/4}$ once the minimum tag exceeds
$12\ln 2$. The argument works even for the union over all prices.

\paragraph{Boundary cost.}
For any vertices $u,v$ and prices $t\in[1,3/2]^{\mathcal H}$, the
scores $w\mapsto -(d(u,w)/2+\eta_w)$ and their counterparts for $v$
differ pointwise by at most $d(u,v)/2$ since $d$ is a pseudometric.
Thus $|V(u,t)-V(v,t)|\le d(u,v)/2$ by maximizing over the same laws,
and the score difference has oscillation at most $d(u,v)$.
For each $h\in\mathcal H$ and $t\in(1,3/2)^{\mathcal H}$, the
partial derivative exists and satisfies
\[
 \partial_{t_h}V(u,t)=-\epsilon R_h(p_{u,t}).
\]
This follows by bounding a difference quotient with the two
optimizing laws, which converge to the same law by uniqueness and
compactness. Define $\ell$ to be $f'/f$ where $f$ is positive and zero
elsewhere. Under the product price law, independence of the prices implies
independence of $\ell(t_h)$. These variables are square-integrable,
hence integrable, since the two density zeros are quadratic. They have mean zero by
integration of $f'$ and common finite positive variance $J_f$, the
Fisher information. Thus the variables divided by $\sqrt{J_f}$ are
orthonormal in $L^2$. For every $u,v$ and $h\in\mathcal H$ we have
\[
 \epsilon(b_h(u)-b_h(v))=
      \mathbb E_t[(V(u,t)-V(v,t))\ell(t_h)] .
\]
Indeed integrate the derivative against the price density by parts.
The vanishing density removes the endpoint terms. Consequently
for some positive constant $C'$ depending only on $\epsilon,K$ we have
\begin{equation}\label{eq:ent-scalar}
 \sum_{h\in\mathcal H} |b_h(u)-b_h(v)|
   \le \sqrt{|\mathcal H|J_f}\,d(u,v)/(2\epsilon)
   \le C'\sqrt m\,d(u,v).
\end{equation}
First apply Bessel's inequality with the
orthonormal functions $\ell(t_h)/\sqrt{J_f}$ and the pointwise bound
on the value difference, then Cauchy--Schwarz over tags. The second
step counts powers of two through $Ks_m$. Sharing a price across all
levels at a given tag is what makes this count sufficient.

\paragraph{Cost inside the selected set.}
Increasing $C'$ if needed, we have
\begin{equation}\label{eq:ent-vector}
 \sum_h \frac{\|q_h(u)-q_h(v)\|_1}{h}
 \le \mathbb E_t\sum_{j\in J}
     \frac{\|p^j_{u,t}-p^j_{v,t}\|_1+
             4\|p^{j-1}_{u,t}-p^{j-1}_{v,t}\|_1}{s_j}
 \le C'\sqrt m\,d(u,v).
\end{equation}
First move the norm inside the expectation and use
\eqref{eq:ent-clip}, canceling the tag in each weight. Next apply
Cauchy--Schwarz over levels and Lemma~\ref{lem:b3part-hessian}
with $\lambda$ taken to be $\epsilon$. The parent term uses the
preceding precision, half the present one, and the level-zero term
vanishes. Thus both square roots result from summing bounds on
squares, once over tags and once over levels.

\paragraph{Choosing a set and its parts.}
Define $r_h(u)$ by $(b_h(u)-4K e^{-h/2})_+$. Then
\[
 b_h(u)-\|q_h(u)\|_1
    \le e^{-h/2}\sum_{j\in J\,:\,Ks_j\ge h} h/s_j
    \le 2K e^{-h/2}.
\]
The first bound charges the clipping loss only at levels whose
largest possible active threshold reaches $h$. The second sums a
geometric series starting at a term of size at most $K$.
Thus $r_h(u)$ is at most the corresponding row sum. The scalar
variation bound persists because taking the positive part is
nonexpansive. For large enough minimum tag the sum of
$4K e^{-h/2}$ over the tags is at most $b_2/2$, so
\eqref{eq:retain3} gives total expected scalar mass at least $b_2/2$.

For a nonnegative threshold $l$ let $Y$ consist of vertices whose
$r_h$ exceeds $l$. Give each such vertex the label law obtained by
normalizing $q_h(u)$ to sum to one. To couple these laws, repeatedly
propose a uniform label and an independent uniform height in $[0,1]$,
using the same proposals for all vertices. Each vertex takes the
first label whose height is below its probability under that vertex's
law. The resulting marginal is the prescribed law by proportionality
of the acceptance probabilities. Vertices taking the same label form
one part, of mass at most $e^{-h/4}$ by the support bound.

For two laws $P,Q$ on the labels indexed by $i$, the first proposal
accepted by either is accepted
by both with probability $\sum_i\min(P_i,Q_i)/\sum_i\max(P_i,Q_i)$
by comparing common and union areas. Thus the probability of
disagreement is at most $\|P-Q\|_1$ since the denominator is at least
one. Integrating over $l$, the boundary cost is
$\mathrm{TV}_c(r_h)$ because each edge crosses exactly between its
endpoint thresholds. The expected internal crossing cost integrates
to at most $2\mathrm{TV}_c(q_h)$. Indeed both endpoints are present
for a length at most the smaller row sum. The normalized distance
is at most twice the original $\ell_1$ distance divided by the
larger row sum, by first dividing both vectors by the larger sum
and then correcting the smaller vector. The integral of the selected
mass is $\mathbb E_\mu r_h$ by integrating each vertex indicator.
Summing over tags with internal cost discounted by $1/h$ gives
\[
 \sum_h\left(\mathrm{TV}_c(r_h)+\frac{2}{h}\mathrm{TV}_c(q_h)\right)
       \le 3C'\sqrt m\,V_d
       \le \frac{6C'}{b_2}\sqrt m\,V_d\sum_h\mathbb E_\mu r_h .
\]
The first bound sums \eqref{eq:ent-scalar} and twice
\eqref{eq:ent-vector} over edges with their capacities. The second
uses the lower bound on total expected scalar mass. By averaging,
some nonempty threshold set thus meets (ii) with factor $6C'/b_2$
and $V_d$ in expectation over its label assignment for exact weights.

For rational rows enumerate zero and the values $r_h(u)$, the left
endpoints of the constant-set threshold intervals for strict upper sets.
For each selected set make the coupling deterministic by conditional
expectations. Partition the proposals by label and by all height
thresholds of unassigned vertices, including zero. The first proposal accepted by any remaining vertex
has the area distribution on the union of accepting rectangles.
For two unassigned endpoints the exact future disagreement probability
is
\[
  \frac{\sum_i\big((P_i-Q_i)_+(1-Q_i)+(Q_i-P_i)_+(1-P_i)\big)}
       {\sum_i\max(P_i,Q_i)} .
\]
The first numerator term counts a first union hit accepted only by
the first endpoint, followed by a different label at the second
endpoint under fresh proposals. The second term reverses the roles.
A joint hit causes agreement. For one assigned endpoint use the
other endpoint's own law and for two assigned endpoints the realized
cost. These pair costs compute the conditional expectation after
each possible rectangle, a rational number for rational data.
Choose a positive-area rectangle in the accepting union minimizing
this expectation, so it cannot increase by averaging.
It assigns at least one vertex, so at most $|Y|$ rounds suffice.

\paragraph{The first interval.}
When $I$ is the first interval there are no prices and $J$ consists
of the positive levels through $\min\{m,e_1+q\}$. In this case the
vectors $z_j$ themselves give a cut. Some level $j$ of $J$ has
variance at least $b_1/|J|$ by \eqref{eq:keep3}. Each $z_j$ has
norm at most two and
\[
 \|z_j(u)-z_j(v)\|\le 2 s_j d(u,v)/\epsilon .
\]
Indeed the expectation of $y_j$ depends only on the law on $P_j$,
its norm is at most two, and the change in the law is bounded by
Lemma~\ref{lem:b3part-hessian} and the score oscillation.

Project onto a vector of independent uniform signs. For a fixed
vector $v$ write $Z_v$ for this projection. Then
\[
 \|v\|/\sqrt3\le\mathbb E |Z_v|\le \|v\| .
\]
For the first inequality apply H\"older's inequality to
$|Z_v|^{2/3}|Z_v|^{4/3}$ with exponents $3/2$ and $3$.
This bounds the second moment by the first absolute moment to
power $2/3$ times the fourth moment to power $1/3$. Expanding the powers, the
second moment is $\|v\|^2$ and the fourth is at most $3\|v\|^4$
since sign monomials with an odd exponent vanish. The second
inequality uses Cauchy--Schwarz.

For a fixed projection let $D_*$ denote the mean absolute difference
of the projected $z_j$ on two independent vertices of law $\mu$,
and let $C_*$ denote its graph variation. Over random projections,
\[
 \mathbb E D_*\ge b_1/(2\sqrt3|J|),\qquad
 \mathbb E D_*^2\le16,\qquad
 \mathbb E C_*\le 2s_j V_d/\epsilon .
\]
The first uses the lower projection bound and the fact that
the squared distance averages twice the variance while the diameter
is at most four. The second uses Jensen's inequality over the vertex pair.
Averaging the projected square over the signs gives the squared
Euclidean gap, at most sixteen. The third sums the upper projection bound over edges with
their capacities. Choose a constant $K'$ at least $32/(\epsilon b_1)$.
The difference
\[
 D_*-\frac{C_*}{K'|J|s_j(V_d+\omega)}
\]
then has expectation at least $b_1/(4\sqrt3|J|)$ by substitution.
Its positive part has second moment at most sixteen, so by
Cauchy--Schwarz the difference is positive with probability at least
$c_{\rm prob}/|J|^2$ for a positive constant $c_{\rm prob}$ depending
only on $b_1$. For a real threshold $l$ let $D_l$ be the strict upper
level set of this projection. The integral
of $2\mu(D_l)(1-\mu(D_l))$ over $l$ is $D_*$ since the two independent
vertices are separated for precisely the length of their gap.
The corresponding integral of cut capacities is $C_*$ by the same
identity on edges. Thus a positive difference yields a nontrivial
cut of ratio at most $2K'|J|s_j(V_d+\omega)$, using that the
product of the two masses is at most the smaller mass.

Try all levels of $J$, testing thresholds among the projected values
since the strict upper set is constant between consecutive values,
including the left endpoint. For a failure allowance $\delta\in(0,1)$,
$\lceil |J|^2\ln(2/\delta)/c_{\rm prob}\rceil$ independent projections
per level suffice by the exponential bound on the probability of
missing every success at the good level. This is at most
$C_T|J|^2\ln(2/\delta)$ for a constant $C_T$ depending only on $b_1$.
This gives alternative (i) since $|J|s_j=O_{q,m_0}(\sqrt m)$
by the first interval endpoint. Indeed the
largest precision there, even allowing $q$ extra positions, is
$O_q((1+\ln m)^{10})$ and the number of levels is
$O_q(1+\ln m)$. Their product is bounded by a constant times
$\sqrt m$ after increasing the constant on the fixed initial range
where the first interval covers all levels. Thus the ratio constant
in (i) need only depend on $q,m_0,b_1,\epsilon,K'$.

\subsection{Balancing the marginal and controlling finite precision}
\label{sec:precision3}
We now complete the proof of Lemma~\ref{lem:ent-step}. To separate
the optimization from its numerical implementation, first consider
the exact objective. All estimates of expectations in the algorithm
will use fresh independent samples.

\paragraph{Choosing the offsets.}
Let $\mathcal D$ denote the following convex function of $\eta$ and
let $g$ be its gradient.
\[
 \mathcal D(\eta)=\mathbb E_{U,t} V(U,t)+\langle\mu,\eta\rangle,
 \qquad g(\eta)=\mu-\mathbb E_{U,t}p_{U,t}.
\]
The function adds the desired marginal's linear term to an average
of maxima of affine functions. The derivative of each maximum is
the negative optimizing law by the same difference quotient argument
as for prices. These derivatives are bounded, so the expectation can
be differentiated. The discrepancy to be controlled is exactly this
gradient.

The negative of the optimized expression in \eqref{eq:resp3} is
$\epsilon/s_m$ strongly convex in Euclidean norm. Indeed the last
relative entropy has coefficient $\epsilon/s_m$, and its diagonal
second derivatives before scaling are $1/p_w$, at least one. The
bound extends by continuity to the boundary. Consequently at any
law $p$ the excess over the minimum is at least
$\epsilon\|p-p_{u,t}\|_2^2/(2s_m)$ by quadratic growth at a minimizer.
Let $L_*$ denote $s_m/\epsilon$. The optimizer is $L_*$-Lipschitz
in the offsets. To see this, write the quadratic growth inequality
at each of two optima with the other as competitor. Addition cancels
every term except the offset difference paired with the difference
of the laws. Cauchy--Schwarz and division by the latter norm, when
nonzero, give the assertion. Averaging gives the same Lipschitz
bound on $g$.

The objective has the following bounds.
\[
 \mathcal D(0)\le0,\qquad \mathcal D(\eta)\ge-4\epsilon C_H .
\]
The first follows from nonnegative costs and penalties. The second
tests $\delta_U$ and cancels the expected offset, using the earlier
point mass estimate.

Start at zero. Let $a_0$ denote $\rho/(8N)$. Estimate $g$ by a
dyadic vector $\widehat g$ of Euclidean error at most $a_0$. Stop
when the estimated norm is at most $3a_0$. Otherwise subtract
$\widehat g/L_*$ from $\eta$. For an update the change
$\Delta\mathcal D$ satisfies
\[
 \Delta\mathcal D
 \le \frac{-\langle g,\widehat g\rangle+\|\widehat g\|_2^2/2}{L_*}
 \le -\frac{\|\widehat g\|_2^2}{6L_*}.
\]
The first inequality integrates the gradient Lipschitz bound along
the step. For the second, the error term is at most
$a_0\|\widehat g\|_2$, less than one third of the squared norm
because the stopping test failed. Each update therefore decreases
the objective by more than $3a_0^2/(2L_*)$, since the estimated norm
exceeds $3a_0$. The total possible decrease is at most $4\epsilon C_H$
by the preceding bounds on $\mathcal D$. A cap of
$2+\lceil4\epsilon C_H L_*/a_0^2\rceil$ iterations thus suffices
when all estimates meet their tolerance. At termination
$\|g\|_1\le4\sqrt N a_0\le\rho$. The first bound combines the stop
test and the error bound and converts the Euclidean norm to $\ell_1$.
The second substitutes the choice of $a_0$.

We also need a distance guarantee. For any offset reached on the
successful event, $\mathcal D(\eta)$ is nonpositive. Test the point
mass on a coordinate of minimum offset. Its penalty is at most
$4Km$ by the point mass comparison level by level and the bound
on the negative log conditional prior in \eqref{eq:ent-bounds}.
Thus
\[
    (c_0/N)\operatorname{osc}(\eta)
       \le \langle\mu,\eta\rangle-\min_w\eta_w
       \le 2+4\epsilon Km.
\]
The first inequality counts the mass on a maximum offset. The
second uses the test law, half the squared diameter as travel cost,
and the nonpositive objective. Translate the offsets to minimum
zero, which does not change the optimizing law. By comparison of
that law with $\delta_U$,
\[
   \tfrac12\mathbb E d(U,W)
       \le 4\epsilon C_H + \rho\operatorname{osc}(\eta).
\]
Here we dropped the optimizer's nonnegative penalty and bounded
the error in the average offset by the marginal error times the
range.

\paragraph{Choice of constants.}
Use $C_s,C_H,C_E$ and the integer $K$ specified with
\eqref{eq:ent-bounds}--\eqref{eq:ent-kl}. Choose $q$ by the geometric
tail bound following \eqref{eq:off3}. Take $b_1$ to be $(b_0/(10(2q+1)))^2$
and $b_2$ to be $b_1/(32C_E)$ as in the variance and retained mass
bounds. Choose positive rational $\epsilon$ at most one with
$4\epsilon C_H$ at most $b_0/800$. Choose a positive rational $c_*$
at most $\min\{b_0/800,b_1/16,c_0/2\}$ with
$c_*(2+4\epsilon K)/c_0$ at most $b_0/800$. These independent upper
bounds enforce the earlier variance and mass constraints and can all
be met by decreasing $c_*$.
The oscillation bound and the formula for $\rho$ now bound the
second term by $b_0/800$ as well. This yields expected distance
at most $b_0/200$ whenever the objective is nonpositive and the
marginal error is at most $\rho$. Finally choose $m_0$ so that for all
$m$ at least $m_0$ the sequence $q,e_1,e_2,m$ is strictly increasing.
For each of the last two intervals require $a$ at least $h_*$, larger
than $12\ln 2$ and at most $Ks_{\max}$, with a nonempty tag set.
Require $4a\sum_{j\in J}1/s_j$ at most $b_1/(2C_E)$,
the negative log probability of every price box of radius
$(12Kms_{\max})^{-1}$ plus $\ln(2e)$ at most $a/6$, and
$\sum_{h\in\mathcal H}4Ke^{-h/2}$ at most $b_2/2$.
Such a common cutoff exists by the respective limits above.
All these choices are independent of the instance. Rational
lower bounds on $b_0,c_0$ may be fixed at the outset.

\paragraph{Computing a response.}
Fix $c_0,\epsilon,K$ as above and use the specified tag sets.
For rational offsets and prices and accuracy $\alpha$ equal to $1/k$
for an integer $k$ at least two supplied in unary, we can find a
rational law within $\alpha$ in $\ell_1$ of $p_{u,t}$ in time
polynomial in the data length and $k$. For other rational tolerances
in $(0,1)$ round their reciprocals up to the next integer.
Use the expression of the entropy as a positive combination of
relative entropies on the partitions. Choose a positive integer $M$
and approximate each occurrence of $x\ln x$ on the unit interval,
taking $0\ln 0$ to be zero, by the maximum of its tangents
$(1+\ln t)x-t$ on the grid of positive multiples of $1/M$ through
one. Every tangent is a lower bound by convexity. At the first grid
point $t$ at least $x$, the tangent error satisfies
\[
 0\le x\ln(x/t)+t-x\le 1/M .
\]
Convexity gives the lower bound. For the upper bound the log term
is nonpositive, with continuous value zero at the origin, and the
gap to the grid point is at most the mesh. The maximum of all
tangents is at least as accurate.

Take the uniform objective error at most $\epsilon\alpha^2/(8Ns_m)$.
Polynomial grid size and polynomially accurate rational coefficients
suffice because the number of weighted terms and their multipliers
are polynomial. In particular all tag exponential factors are at
most $e^{2Ks_m}$, polynomial in $N$ for fixed $K$, and the logarithms
in the tangent and prior terms have arguments at least
$\min\{1/M,c_0/N\}$. The linear terms with rational offsets are used
exactly. Keep the nonnegative combined hinge coefficients exact.
An error of at most $\gamma$ in a slope or intercept changes the
affine form by at most $\gamma$ per changed coefficient because all
masses lie in the unit interval. The maximum changes by at most the
largest error among the forms, even when its maximizing index changes.
Thus one may divide the remaining budget by an upper bound on the
sum of the weighted coefficient counts.
Each maximum of affine forms can be minimized by putting an upper
variable above all of them. The resulting rational linear program
is solvable in polynomial time~\cite{GLS}. Its optimal law has true
objective error at most twice the uniform error by comparison with
the true optimizer. Quadratic growth and the norm conversion factor
$\sqrt N$ therefore give the claimed accuracy.

The required elementary functions can be evaluated by range reduction
and Taylor series. For logarithms on $[1,2]$ expand twice the inverse
hyperbolic tangent at $(x-1)/(x+1)$, whose absolute value is at most
a third. The resulting series for $\ln x$ converges geometrically.
For exponentials of arguments of logarithmic size the factorial
remainder gives polynomially many terms at the required precision.
The rational split and merger tests above thus take polynomial
time. Gains are rational and each nontrivial binary entropy is at
least $(c_0/N)\ln 2$ since the smaller outcome has probability at
least $c_0/N$ and contributes at least its mass times $\ln 2$.

\paragraph{Averages over prices.}
For fixed offsets we need conditional means over prices of the
entries of $p_{u,t}$, $R_h(p_{u,t})$ and
$hB'_{D,h}(p_{u,t})/s_j$. These quantities are polynomially bounded
and polynomially Lipschitz in the law by the variation estimates
for clipped and unclipped weights. The cutoff denominator
$\delta_h\mu(D^-)$ is at least inverse polynomial by the minimum
atom bound and the tag range. By \eqref{eq:b3part-offset} at level
$m$ the log probability of each vertex is Lipschitz in the shared
prices with constant at most $12Kms_m$. The same holds for the
probability itself, since the exponential on the nonpositive
half-line has derivative at most one.

For a rational additive tolerance $\tau\in(0,1]$ let $k_{\rm tol}$
denote $\lceil1/\tau\rceil$. The following grid sizes are polynomial
in $N+k_{\rm tol}$ with constants depending only on
$c_0,\epsilon,c_*,K,C_H$. Round each price to the left endpoint
of one of $G$ equal bins. Compute bin probabilities by integrating
the polynomial density. Round down to a common dyadic denominator
$2^b$ and distribute the missing units among bins to preserve
total mass, changing each probability by at most $2^{-b}$.
Choose $G$ and $2^b$ large enough that the mesh and probability
rounding each contribute at most $1/(8k_{\rm tol})$ to each mean.
This is possible by the preceding bounds since the total variation
error of the product is at most the sum of the coordinate errors.

At a sampled price use a rational law with $\ell_1$ error at most
$1/(48Kk_{\rm tol})$. This changes each entry by at most
$1/(8k_{\rm tol})$. Indeed, \eqref{eq:ent-clip} bounds the Lipschitz
constant for a weighted clipped entry by $5K$ since active tags
satisfy $h/s_j\le K$ by the cell bound. Its unclipped
version gives $6K$ for $R_h$ since $\sum_{j\in J:Ks_j\ge h}h/s_j$
is at most $2K$. Allow another $1/(8k_{\rm tol})$ for arithmetic,
giving at most $1/(4k_{\rm tol})$ error at the sampled price.
For any failure allowance $\delta\in(0,1)$, Hoeffding's inequality
and a union bound over entries give the remaining half of the tolerance
with $\operatorname{poly}(N+k_{\rm tol})\lceil\ln(2/\delta)\rceil$
independent samples, since the entries are polynomially bounded.

For the gradient, estimate the rows to coordinate accuracy $a_0/(2N)$
using response error at most $a_0/(16N)$. Average with weights
$\mu(u)$ and subtract from $\mu$. Round each
coordinate downward to a grid of step $2^{-b_g}$ with $b_g$ taken to be
$\lceil\log_2\lceil 2N/a_0\rceil\rceil$. This adds at most $a_0/(2N)$
per coordinate, so the Euclidean error is at most $a_0$ by the
$\ell_1$ bound. Even on failure the rounded coordinates have magnitude
at most $1+a_0$ since the sampled rows are laws. The fixed grid,
fixed rational step and iteration cap keep all offset bit lengths
polynomial.

\paragraph{Rational weights and final rounding.}
Take $\zeta$ to be the largest power of two at most
\[
 \min\left\{\frac{b_2}{16},\frac{b_1}{100m},
                \frac{\omega}{32(W_0+\omega)},\frac1{16}\right\}.
\]
This preserves a constant fraction of the required mass and variance
and absorbs the extra variation into the tolerance $\omega$.
Its reciprocal is polynomial in the input length and
$1+W_0/\omega$. In the last two intervals take $M_0$ to be one
plus the number of scalar and label entries at one vertex over
all tags. Set the entry tolerance to $\zeta/(4M_0)$. Estimate each
entry of $q_h$ to this tolerance. Estimate the average $b_h(u)$
of $R_h$ and the correction $4K e^{-h/2}$ to half this tolerance
each. Taking the positive part of their difference estimates
$r_h(u)$ within the entry tolerance by the triangle inequality and
the Lipschitz constant one of the positive part.
Subtract the entry tolerance, take positive parts and round downward
by at most another such tolerance to a common nonnegative dyadic grid.
Every resulting entry is at most its true value on the successful event. In
particular no support grows. Decrease each rounded scalar further
if necessary to its rounded label sum. The extra decrease is at
most the loss of that label sum since each exact scalar was at
most its exact label sum.

Estimation, subtraction and downward rounding together lose at most
three copies of the tolerance per entry before the scalar adjustment.
This gives total label error at most $\zeta$ and total scalar error
at most $2\zeta$ per vertex. The integrated scalar mass remains at
least $b_2/4$ by the first tolerance. The sum of scalar and discounted
vector variations increases by at most $6\zeta W_0$ by the triangle
inequality at both endpoints. Including the factor two for normalizing
the label rows in the coupling gives at most $8\zeta W_0$ additional
cost, covered by the third tolerance. For each tag $h$, enumerate
zero and all rounded scalar values at that tag. On the corresponding
nonempty strict upper sets, conditional expectations now give (ii)
with factor $4(3C'+1)/b_2$ and $V_d+\omega$ by the remaining mass
bound. All candidate ratios are rational and can be compared exactly.

In the first interval use a rational response within $\zeta/2$
in $\ell_1$ to approximate every $z_j(u)$ to Euclidean error at
most $\zeta$. Each vector still has norm at most two as a mean
under a probability law. Its variance changes by at most $8\zeta$,
using the difference of the second moment and squared norm of the
mean, each changing by at most $4\zeta$. Thus the variance argument
still holds with $b_1/2$ in place of $b_1$ by the second tolerance.
The capacity-weighted sum of Euclidean changes across edges increases
by at most $2\zeta W_0$, so the sign projection proof applies with
$V_d+\omega$ in the variation bound. Doubling the original $K'$
accounts for the reduced variance, yielding a nontrivial cut of
ratio at most $4K'|J|s_j(V_d+\omega)$.

To fix $C$ in the statement, let $C_J$ be a constant dominating
$|J|s_j/\sqrt m$ throughout the first interval, including the
finite initial range. Use the larger of $4K'C_J$ (with the original
$K'$) and $4(3C'+1)/b_2$. The former bounds the sign projection
ratio after doubling. The latter pays for the three variation
terms, absorbs the additive cost of rounding, and divides by the
remaining integrated mass.

\paragraph{Gaussian sampling and the failure budget.}
For positive integers $d_*,s$ and a positive rational mesh $\gamma$
at most $1/(100\sqrt{d_*})$, couple a finitely supported rational
grid sample to the standard Gaussian in dimension $d_*$ within
Euclidean error $\gamma\sqrt{d_*}$ except with probability at most
$e^{-256s}/8$. The error is below $\sqrt{\ln 2}/4$ by the mesh
choice. The failure target is inverse polynomial in $N$ for our
precisions since $s$ is less than twice $\lceil\log_2(2N)\rceil$.
For the algorithm take mesh $1/(100d_*)$ and truncate each
coordinate at a polynomial bound so the total omitted probability
is at most half this target by a Gaussian tail estimate. Compute the bin probabilities to
inverse-polynomial absolute accuracy and use dyadic probabilities
as above, with total error over coordinates and bins at most the
other half. Gaussian density integrals on the truncated interval
can use the exponential Taylor series with polynomially many terms
since the squared truncation point is polynomial and the factorial
remainder decays geometrically beyond a sufficiently large multiple
of that square. One may normalize the truncated integrals by their
sum. Conditional on coupling success, the grid error is within the
allowed perturbation. The robust event for any large-tail witness
$(u,a)$ on centered, halved data has probability at least $e^{-256s}/4$.
Subtracting the coupling failure probability leaves at least
$e^{-256s}/8$ per trial for a nontrivial upper set $A$ in the sampled
projection with halved-data variance gain exceeding
$H_{\rm bin}(q_A)/(100s)$. Rational lower bounds
within a constant factor suffice to set the repetition count.

\begin{procedure}{Finding a cut or a partition by conditional entropy}\label{alg:entropy}
\item On the input of Lemma~\ref{lem:ent-step}, use the specified
$m$ levels and doubling precisions. At each intermediate level
and for each parent, apply the capped
split and merger tests with fresh discretized Gaussian projections,
keeping tied scores together. Append the singleton partition.
Use one interval below $m_0$ and three otherwise. Select $I$ of
largest $\beta$-sum, its $q$-neighborhood $J$ and the associated
tags $\mathcal H$.
\item Starting with zero offsets, estimate the gradient of $\mathcal D$
using the rational linear programs and fresh discretized price samples.
Round down with mesh $2^{-b_g}$. Stop when $\|\widehat g\|_2$ is
at most $3a_0$. Otherwise subtract $\widehat g/L_*$ from $\eta$ and
repeat up to the cap of $2+\lceil4\epsilon C_H L_*/a_0^2\rceil$ iterations.
\item For the first interval, approximate the conditional means
at the final offsets using response tolerance $\zeta/2$. Draw independent
uniform sign projections for each level of $J$ and return the
nontrivial strict upper set of minimum capacity per unit of smaller mass.
\item For the other intervals, estimate $q_h$ and $b_h$ using
separate fresh batches. Subtract the entry tolerance from the
estimated label and scalar weights, take positive parts, round
downward and cap each scalar by its rounded label sum. For every
tag and nonempty strict upper set, partition by conditional
expectations. Return the set, partition and tag of least ratio
of discounted cost to selected mass.
\item Report failure if a restart or iteration cap is exhausted
before convergence or if the required list of candidates is empty.
\end{procedure}

In Algorithm~\ref{alg:entropy}, divide the failure allowance over
a deterministic polynomial upper bound on the number of split searches,
gradient and final estimates, and batches of sign projections.
The preceding bounds on progress and iterations supply this upper
bound. Use independent repetitions within a search or projection
batch, with count proportional to the reciprocal success lower bound
times the logarithm of the inverse assigned allowance. The probability
of missing every success is then at most that allowance by the
exponential bound on a product of failure probabilities. For each
estimate use the corresponding concentration bound. All guarantees
apply conditionally on any history with no earlier failure, using
fresh randomness. Summing over the possible first failures gives
total failure probability at most $\delta$.
The caps apply also on failure, and only the repetitions and sample
sizes require the logarithmic dependence on the inverse failure
probability. This completes the proof of Lemma~\ref{lem:ent-step}.
\section{From the entropy bound to a single tree}
\label{sec:ent-tree}

The previous section controls a boundary inside a graph and the
cost of a partition on one side of that boundary. We need the
costs in \eqref{eq:batch-gain}, which refer to the whole test
domain and to the tested incidences. A minimum cut will let us
pass from one pair of quantities to the other.

\begin{theorem}\label{thm:ent-tree}
For an undirected graph on $n$ vertices with nonnegative rational
capacities and a failure allowance $\delta\in(0,1)$, a randomized
algorithm constructs one canonical tree in time polynomial in the
binary input length and $\ln(2/\delta)$. With probability at least
$1-\delta$ the tree has quality
\[
               O\!\left(\log(2n)\sqrt{1+\ln\ln(2n)}\right)
\]
simultaneously for all terminal cuts.
\end{theorem}

We replace the test of Lemma~\ref{lem:tag-fresh} by a randomized
test. Fix any legal partition and any such test at a node of
$N$ vertices, with $2\le N\le n$. Recall that $U$ is the test domain,
$s$ counts tested incidences, $S$ is their sum, $L$
is the tested tag, $\tau$ is the tolerance and $W$ is the total
capacity on the connected input to Theorem~\ref{thm:active-tree}.
Thus $W$ and $\tau$ are positive, the nonnegative capacities
inside $U$ sum to at most $W$, and $S$ is at most $2W$ by incidence counting.
Only the two probability measures $a$ used in that theorem occur.
At every vertex $i$ of the node,
\[
                    1/(2N)\le a(i)\le 3/4 .
\]
The lower bound uses the uniform component of weight at least one
half. For the upper bound the uniform measure gives at most one
half, and the other measure averages the uniform measure with
a probability measure. These bounds apply even outside $U$.
As before, pass immediately if $S$ is below $\tau$.

\paragraph{Choice of parameters.}
For a positive integer $k$ let $m(k)$ be the number of levels in
Lemma~\ref{lem:ent-step} on $k$ vertices. Apply that lemma with
atom constant $.24$, variance constant $10^{-5}$ and a fixed
admissible $h_*$ of at least $64$. Denote its resulting constant
by $C$. Fix an absolute integer $C_0$ at least the larger of $10^6$
and $10^{12}C$. Use the coefficient
\[
                  A=C_0\lceil\sqrt{m(n)}\rceil .
\]
The ceiling makes this coefficient integral, and using the original
$n$ covers every smaller call. Its lower bound will pay for pruning
and for the loss in converting the discount to a legal tag.

\subsection{Obtaining squared Euclidean distances}

Use the relaxation of Lemma~\ref{lem:batch-trim} with additive
term $\tau/2$, retaining all the box, pseudometric and linear
constraints. In addition require a symmetric positive semidefinite
matrix $\Gamma$ indexed by $U$. For vertices $i,j$ use the substitutions
and constraint
\[
 z_i=\Gamma_{ii},\qquad d(i,j)=z_i+z_j-2\Gamma_{ij},\qquad
                      d(i,j)\le z_i+z_j .
\]
The first substitution takes squared norms in the Gram
representation. The second expands squared distances. The last
constraint rules out negative inner products and holds for every
indicator vector. In particular a witness $X$ yields the matrix
$\mathbf1_X\mathbf1_X^\top$, with the original additive term $\tau$.

\paragraph{Why rational feasibility suffices.}
Use the independent entries of $\Gamma$ and, for each ordered pair
$v,i\in U$, a variable $y_{vi}$ in the unit interval. Impose
\[
 z_v-d(v,i)\le y_{vi},\qquad \sum_{i\in U}a(i)y_{vi}\le .9z_v.
\]
The first constraint makes $y_{vi}$ dominate the positive part,
and the second gives \eqref{eq:batch-ball} upon projection since
all weights are nonnegative. Count each unordered edge of $U$ once
in $V_d$. For a witness $X$ use the indicator matrix above and
take the positive parts themselves as auxiliary entries. This
gives a point $x_W$ feasible even at tolerance $\tau$. If there is
a witness, the relaxation contains a ball of inverse-polynomial
radius in these coordinates. Here and below the polynomial bound
uses the ratio bound in Theorem~\ref{thm:scale}.

Let $I$ be the identity and $\mathbf1$ the all-ones column on $U$.
Take the reference point $x_0$ with matrix $(I+\mathbf1\mathbf1^\top)/4$.
All heights and all distances between distinct vertices are
one half. The least eigenvalue is at least one quarter since the
second summand is positive semidefinite. For the auxiliary variables
use $.51$ on the diagonal and $.01$ elsewhere. In the row indexed
by $i$ their weighted sum is at most
\[
          .51a(i)+.01(1-a(i))\le .385 < .45 .
\]
The weak bound uses the upper bound on the individual mass. The
strict bound compares the result with nine tenths of the reference
height. Remove identities involving repeated indices after substitution.
All geometric and box inequalities then have constant slack. The
only possible violation is the inequality involving $D$ and $V_d$.

Mix the reference point into the witness point with weight
$\theta=\tau/(10^5ALW)$, chosen to preserve the witness's margin.
This is positive and less than one because $S$ is at least $\tau$
and at most $2W$ by incidence counting. The value of the linear
form $D-100ALV_d$ at the mixture is at least
\[
           (1-\theta)\tau-100\theta ALW\ge 3\tau/4 .
\]
Indeed the witness contributes at least $\tau$ before multiplication
by its weight, while the reference point has nonnegative $D$ and edge
sum at most $W$. The displayed bound substitutes the chosen mixing
weight and uses that $\tau$ is at most $2W$. Thus there is slack at
least $\tau/4$ above the relaxed requirement. The other linear margins
and the least eigenvalue are at least an absolute positive multiple
of $\theta$ by convexity.

After dividing the cost row by $W$, bound the row $\ell_1$-norms
by $B=\max\{8,2+400AL\}$. Indeed, each off-diagonal distance has coefficient
norm four, each triangle row has norm at most eight after cancellation,
and the normalized edge weights sum to at most one and the normalized
incidences to at most two. A perturbation in the
independent matrix entries changes the operator norm by at most
$\sqrt2$ times its Euclidean length, by the Frobenius norm bound
and symmetry. Thus the relaxation at tolerance $\tau/2$ contains
the closed ball about $(1-\theta)x_W+\theta x_0$ of radius
$r=\min\{\theta/100,\tau/(4W)\}/(4(1+B))$. Each nontrivial
linear inequality at the reference point except the cost row has
slack at least $.01$, and the eigenvalue margin at the mixture
is at least $\theta/4$. If $W/\tau\le C_r n^k$ for a positive
constant $C_r$ and a nonnegative integer $k$, then
$r^{-1}\le10^{11}C_r C_0^2 n^{k+4}$.
Indeed the minimum is $\theta/100$, $1+B\le403AL$ since $AL\ge1$,
and both $L$ and $\lceil\sqrt{m(n)}\rceil$ are at most $n$
by the tag and level bounds. Every feasible point has all coordinates
in $[-1,1]$ by the auxiliary boxes and positive semidefiniteness
with diagonal bounded by one. Its squared norm is therefore at most
$2|U|^2$ by counting coordinates.

For separation, test the linear inequalities first, returning the
nonzero normal of any violated row. On a symmetric rational matrix
of any order (including zero), symmetric elimination either certifies positive
semidefiniteness or gives a rational vector $v$ with
$v^\top\Gamma v<0$. Thus the linear functional
$\Gamma'\mapsto-v^\top\Gamma'v$, with zero auxiliary coefficients,
is positive at the query and nonpositive on every feasible matrix
by positive semidefiniteness. A negative pivot gives such a vector in one
coordinate of the current matrix. For a zero diagonal entry at
$i$ in the current matrix $M$ and a nonzero off-diagonal entry
$M_{ij}$, let $e_i,e_j$ be the corresponding coordinate vectors.
Use the vector
\[
 w=e_j-\frac{M_{jj}+1}{2M_{ij}}e_i,\qquad w^\top Mw=-1.
\]
The first formula chooses a rational coefficient with a nonzero
denominator. In the second, the square term at $i$ vanishes and
the cross term subtracts $M_{jj}+1$ from $M_{jj}$.
A zero row and column may be removed. Undoing the elimination gives the desired
vector. Both the matrix test and the resulting separation oracle
run in polynomial time with polynomial output bit length by the
determinant bounds on the pivots and the linear solves. The rational ellipsoid method
with these radii and separation oracle~\cite{GLS} returns a feasible
point or excludes a ball of the prescribed radius. The latter
outcome excludes every witness by the mixing argument. This implication
is one-sided. The algorithm may miss a feasible region of empty
interior, but such a region contains no witness. Conversely the
rounding below works for any feasible point, including a fractional
one when no witness exists.

\subsection{Pruning the middle set}

Apply Lemma~\ref{lem:batch-trim} to the rational point $(z,d)$
from a feasible rational $\Gamma$ at tolerance $\tau/2$.
If there is no immediate edit, retain its notation $M,T,d,D,V_d$.
In particular, $M\subseteq U$ has $s(M)\ge .9S$ and
$Lc(M,U\setminus M)\le S/(10A)$ by \eqref{eq:batch-window}.
The positive threshold $T$ is rational since the levels change only
at rational heights. Take a reward coefficient
$\alpha$ of $10^{-5}$ for mass and a penalty coefficient $\zeta$
of $1/100$ for removing incidence. Over all
subsets $X$ of $M$ maximize
\[
     \alpha S a(X)+100L c(X,U\setminus M)
                  -\zeta s(X)-100L k_M(X).
\]
Only the last term is nonlinear in the indicator, so the source
and sink construction in Section~\ref{sec:batch} applies with
internal capacities multiplied by $100L$. Choose any maximizer $X$
(one exists by finiteness)
and let $H$ be $M\setminus X$. Comparison with the empty set gives
\[
   \zeta s(X)\le(\alpha+10/A)S\le .02\zeta S,\qquad
                     s(H)\ge .88 S.
\]
The first bound drops the internal cut penalty, uses total mass at
most one and bounds the exterior reward by \eqref{eq:batch-window}.
The second substitutes the two constants and uses that $A$ is at
least $10^6$. The third subtracts the deleted incidence from the
lower bound on $s(M)$.

For every subset $Y$ of $H$, including $H$ itself, comparison
with $X\cup Y$ yields
\begin{equation}\label{eq:prunet}
 \alpha S a(Y)+100L c(Y,U\setminus H)
                   \le\zeta s(Y)+100L k_H(Y).
\end{equation}
Indeed adding $Y$ gains its mass reward and its reward on edges
leaving $M$. Edges to $X$ cease paying the cut penalty. Together
these two edge terms count every edge from $Y$ to the outside of
$H$ in $U$. The new costs are exactly the lost incidence and the
edges to the remainder of $H$. If $H$ passes the mass test $a(H)\le .99$ for a cell of tag one,
take $Y$ to be $H$.
The last term in \eqref{eq:prunet} vanishes. Hence
$L k_U(H)\le (\zeta/100)s(H)$ by dropping the mass term and
dividing by $100$. Since $s(H)$ is positive, $H$ is nonempty.
The mass test makes the single cell legal, and restricting the old
cells to the complement preserves legality. The edit then gives $4L\Delta$
at least half of $s(H)$ by \eqref{eq:batch-gain}, since the new internal
price is zero and $6\zeta/100$ is below one half.

Suppose henceforth that $a(H)$ exceeds $.99$. Since $s(H)$ is
also positive, we can define on $H$ the strictly positive probability measure
\[
              \mu=\tfrac12\bigl(s|_H/s(H)+a|_H/a(H)\bigr).
\]
The two terms normalize the tested incidences and the original mass
separately. Their average permits both types of estimates. We have
\[
     |H|>.98N,\qquad \mu(i)\ge 1/(4N)\ge .24/|H|\quad(i\in H).
\]
The first bound counts the omitted vertices using their minimum
$a$-mass. The second keeps just the contribution of $a$ in the
mixture. The third uses that a quarter of $.98$ exceeds $.24$.

Use the principal submatrix of $\Gamma$ on $H$, divided by $3T$, as a
Gram matrix. Its diagonal is at most one by \eqref{eq:batch-window},
and its squared distances are $d/(3T)$, hence obey the triangle
inequalities. We realize it by rational vectors of squared norm
at most one, with dimension and total encoding length bounded by a
universal polynomial in the encoding length of $\Gamma|_H/(3T)$.
Use symmetric elimination to express the matrix as a sum of
rational rank-one forms multiplied by positive rational pivots.
For a pivot $p/q$ in positive integers, expand $pq$ in binary.
Each power of two is a square or twice a square according to the
parity of its exponent. Dividing the resulting squares by $q^2$
expresses the pivot as a sum of rational squares. The corresponding
scaled columns give rational coordinates of polynomial size by the
determinant bounds and the number of binary digits.

For each $v$ in $H$ let $B_v$ now denote the closed $d$-ball in $H$
of radius $T/100$. Then
\[
                a(B_v)\le .9/(1-.02)<.92 .
\]
For the first inequality each vertex in the ball contributes at
least its mass times $.98z_v$ in \eqref{eq:batch-ball}, since $z_v$
is at least $T/2$. The second compares the quotient with $.92$.
The complement in $H$ has $a$-mass above $.07$ by subtracting
$.92$ from $.99$, so the second summand in the mixture contributes
at least $.035$ to its $\mu$-mass. The variance of the
realized vectors is half the mean squared distance of two independent
draws. This identity follows by expanding the square and using
independence for the cross term. The variance is therefore at least
$.035/600>10^{-5}$, since outside each ball the scaled distance
exceeds $1/300$ and $.035$ is larger than $.006$.

\subsection{Transferring the partition cost}

Apply Lemma~\ref{lem:ent-step} with the chosen $C,h_*$ to the
positive-capacity edges induced by the pruned set $H$, using these
vectors and the mixed measure $\mu$. Take $\omega=S/(AL)$, the
tolerance that matches the scale of the cost constraint. Write
$\gamma$ for $10^{-11}$. Every valid output yields a nonempty set $Y$
in $H$ and a legal partition $\mathcal Q$ of $Y$ for $N,a$ with
\begin{equation}\label{eq:helpercost}
       L\bigl(k_H(Y)+F_{\rm new}(Y)\bigr)\le \gamma S\mu(Y).
\end{equation}
We derive this estimate by scaling the distances and converting
each of the two outputs of the lemma to an edit.

In case (i) take the shore of smaller $a$-mass as one cell of
tag one. This is legal because its $a$-mass is at most one half,
and its new internal price vanishes. Its $\mu$-mass is at least the smaller of the two
$\mu$-masses, so the lemma's estimate applies with $\mu(Y)$.
In case (ii) retain the selected set and the partition. For each
part $D'$ and returned power of two $h$,
\[
             a(D')\le 2e^{-h/4},\qquad |D'|/N\le4 e^{-h/4}.
\]
The first bound uses the normalized $a$ component of the mixture
and the part mass guarantee. The second combines that guarantee
with the minimum atom $1/(4N)$. Thus the mass is below $.99$
and the binary logarithm of $N/|D'|$ is at least $h/8$.
Indeed taking logarithms gives the lower bound
$(h/4-\ln 4)/\ln 2$, which dominates $h/8$ for $h$ at least
$64$. The common tag $h/8$ is therefore legal, and the internal
price is eight times the discounted internal cost.

For both cases, the scaled edge sum on $H$ is at most
$V_d/(3T)\le S/(150AL)$ by the bound on $V_d/T$ in
Lemma~\ref{lem:batch-trim}. Consequently
\[
 L\bigl(k_H(Y)+F_{\rm new}(Y)\bigr)
 \le 8 C\sqrt{m(n)}\,\frac{151S}{150A}\,\mu(Y)
 \le \gamma S\mu(Y).
\]
The first inequality applies Lemma~\ref{lem:ent-step} including
the tolerance and the tag conversion, using monotonicity of the
number of levels. In particular the tolerance adds $S/(AL)$ to
at most $S/(150AL)$. The second uses that $8\cdot151/150$ is below
ten together with the definition of $A$ and the
choice of $C_0$. This proves \eqref{eq:helpercost}.

We must control edges leaving $H$ and express the mass bound in
terms of incidence. Since both $s(H)/S$ and $a(H)$ exceed one
half, the mixture formula and pruning give
\[
 S\mu(Y)\le s(Y)+S a(Y)
          \le (1+\zeta/\alpha)s(Y)
                   +(100\gamma/\alpha) S\mu(Y).
\]
The first inequality bounds the two normalizing factors in the
mixture. The second drops the exterior term in \eqref{eq:prunet}
and uses \eqref{eq:helpercost} to bound the remaining boundary.
The coefficient of $S\mu(Y)$ on the right is $.0001$ by the values
of $\alpha$ and $\gamma$, so
\[
 S\mu(Y)\le 2100s(Y),\qquad
 Lk_U(Y)\le 2Lk_H(Y)+(\zeta/100)s(Y).
\]
The first estimate divides the incidence coefficient $1001$ by
$.9999$ and rounds up generously. The second adds $Lk_H(Y)$ to
the bound on the exterior contribution from \eqref{eq:prunet}
after dropping its mass term. We conclude
\[
 \begin{aligned}
 4L\Delta
 &\ge(1-6\zeta/100)s(Y)-12L\bigl(k_H(Y)+F_{\rm new}(Y)\bigr)\\
 &\ge(1-6\zeta/100-12\cdot2100\gamma)s(Y)
 \ge s(Y)/2\ge S/(16800N).
 \end{aligned}
\]
The first line applies \eqref{eq:batch-gain} to the boundary
bound and increases the coefficient of the nonnegative internal
price from four to twelve in the subtraction. The second line
first uses \eqref{eq:helpercost} and the incidence bound on
$S\mu(Y)$, then substitutes $\zeta$ and $\gamma$, and finally
uses that $Y$ contains an atom of mass at least $1/(4N)$.

\begin{procedure}{Randomized local test for the hierarchy}\label{alg:transfer}
\item Given a legal partition and a test as above with failure allowance
$\delta_{\rm call}\in(0,1)$, pass if $S$ is below $\tau$. Otherwise
run the rational ellipsoid method at tolerance $\tau/2$ with outer
ball about zero of squared radius $2|U|^2$ and inner radius $r$ as
above. Pass if every ball of radius $r$ is excluded. Otherwise retain
the rational feasible point.
\item Apply Lemma~\ref{lem:batch-trim} to its $(z,d)$. If it gives
an edit, go to step~4. Otherwise prune $M$ by minimum cut. If $H$
is nonempty and legal as one cell of tag one, use it and go to step~4.
\item Use $T$ to realize $\Gamma|_H/(3T)$ and form $\mu$. Apply
Lemma~\ref{lem:ent-step} with tolerance $S/(AL)$, fresh fair coins
and allowance $\delta_{\rm call}$. In case~(i) use the shore of
smaller $a$-mass as one cell of tag one, choosing $D$ on ties.
In case~(ii) require a power of two $h$ at least $h_*$ and retain
the partition with tag $h/8$.
\item Check that $Y$ is a nonempty subset of $U$, that both
$\mathcal Q$ and the edited partition are legal, and that the price
decreases by at least $\tau/(10^5LN)$. Report failure on any failed
check, subroutine failure, malformed output or timeout. Otherwise
return the edit.
\end{procedure}

\begin{proof}[Proof of Theorem~\ref{thm:ent-tree}]
Use Algorithm~\ref{alg:transfer} for each local test in the
hierarchy. The last display gives a price decrease of at least
$\tau/(10^5LN)$ because $S$ is at least $\tau$ and four times
$16800$ is below $10^5$. The immediate edits from trimming and
pruning satisfy the same bound by their stronger estimates.
The legality and decrease tests need only rational arithmetic.

The total price stays between zero and $W$. Thus the number of
restarts is polynomial on every call of Theorem~\ref{thm:scale},
where $W/\tau$ is polynomial and the tags are logarithmically bounded.
The capacity $W_0$ in the partition lemma is at most $W$, so
$W_0/\omega\le ALW/\tau$ by the tolerance choice and the lower
bound on $S$. This gives polynomial time for that lemma as well.

For clarity, let $n$ denote the original input size in vertices
throughout this count. A uniform upper bound $P$ on the number of
calls to Lemma~\ref{lem:ent-step} is
\[
 P=2n^4(n+1)\bigl(1+10^{10}n^{27}(n+2)\bigr).
\]
The four factors of $n$ allow for the original components, quotient
levels per component, direct calls per level, and internal nodes
per direct call. Each node tries at most two measures, and a scan
uses at most $n+1$ tests. The parenthesis counts the initial scan
and one more per edit. Indeed the decrease check bounds the
number of edits in one run by $10^5 n^2 W/\tau$, since both $L$
and $N$ are at most $n$. The tolerance is at least
$\lambda/(10^5 n^3(n+2))$ by its definition at the possibly
smaller connected input. Substitution and the ratio bound
$W/\lambda\le n^{22}$ from Theorem~\ref{thm:scale} give the
displayed count. Use $\delta/P$ as the allowance per call,
rounding down to a power of two as in the introduction. The logarithm of the reciprocal allowance is at most
$\ln(1/\delta)$ plus a logarithmic term in the input length.
On failure the algorithm may return an arbitrary canonical tree.
Conditional on the history at each call the probability that the
partition guarantee fails is at most the assigned allowance, by
fresh randomness. A union bound over the calls bounds the probability
of any such failure by $\delta$.

On the complementary event a test passes only if the total incidence
is below $\tau$ or the ellipsoid method excludes the specified ball.
The incidence bound in the first case and the witness margin in the
second rule out every witness. All certificates
\eqref{eq:tag-certificate} therefore hold simultaneously. The analysis
of Theorems~\ref{thm:active-tree} and~\ref{thm:scale} applies to the
resulting single tree with quality $O(A\log(2n))$. The choice of
$A$ gives the claimed bound. The probability calculation involves
only the calls of the construction, even though the conclusion
quantifies over every terminal cut.
\end{proof}
\subsection{Proof of the main theorem}\label{sec:parameters}
\begin{proof}[Proof of Theorem~\ref{thm:summary}]
For existence use Theorem~\ref{thm:arb1}. In the reverse direction
Theorem~\ref{thm:diamonds} applies to a distribution concentrated on
any proposed tree. The padding argument following that theorem gives
the lower bound for every sufficiently large order. Taking the
worst case over graphs gives the claimed order of growth.

For the deterministic polynomial construction use the factor from
Lemma~\ref{lem:entropy-tags}, twelve times the number of groups at the
original size. Theorem~\ref{thm:active-tree} multiplies this by
$O(\log(2n))$, and Theorem~\ref{thm:scale} removes the capacity
restriction at constant loss. For the randomized construction,
Theorem~\ref{thm:ent-tree} uses the same two theorems with the local
factor proportional to the square root of the number of levels in
Lemma~\ref{lem:ent-step}. Both counts are $O(1+\ln\ln(2n))$ since
their scales double up to logarithmic size. Only the randomized
construction incurs a failure probability.

Finally choose $r$ to be the ceiling of $n^\xi$ in
Theorem~\ref{thm:batch}. This integer lies between two and $n$ since
$n$ is at least two and the exponent is strictly between zero and one.
It is computable by binary search using integer powers after clearing
the fixed denominator of $\xi$. We have
\[
                \log(2r)\ge \log 2+\xi\log n\ge \xi\log(2n).
\]
The first inequality uses rounding up and monotonicity. The second
uses the upper bound one on $\xi$. Hence the bracket in the tradeoff
is at most $1+\log(1/\xi)$, a constant for a fixed exponent.
The number of sign assignments accounts for the stated exponential
factor in the running time.
\end{proof}
\section{An application to thin perfect matchings}\label{sec:application}

A single tree is especially useful when one must choose one combinatorial
object that obeys every cut constraint. The following application uses
the reduction of Haqi and Oveis Gharan~\cite[Section~4]{HOG}.
Their Theorem~1.4 gives $O(\log n\log\log n)$ thinness when edges
outside the fractional support are permitted. We give the short
argument to make clear which form of the tree guarantee is used.

Let $V$ have even cardinality $n$ at least two, and let $x$ be a point of the
perfect matching polytope, that is, a convex combination of incidence
vectors of perfect matchings. Regard $x$ as weights on unordered
pairs, extending by zero. For a set of pairs $F$, write $x(F)$ for
the sum of their weights. For a set $S$ of vertices write $\partial S$
for all pairs with exactly one endpoint in $S$. Call a perfect matching
$M$ \emph{$\alpha$-thin} with respect to $x$ if
\[
                  |M\cap\partial S|\le \alpha\,x(\partial S)
                          \qquad(S\subseteq V).
\]
This comparison defines thinness by the number of matching edges
crossing each cut relative to its fractional value. We allow any pair
in the output. For the bipartite variant the input matchings respect a
given bipartition and the output may use any pair across the bipartition.

\begin{corollary}\label{cor:matching}
In either variant there exists an $O(\log n)$-thin perfect matching.
For rational $x$ the deterministic polynomial-time bound is
$O(\log(2n)(1+\ln\ln(2n)))$, and the deterministic tradeoff in
Theorem~\ref{thm:batch} also applies. For the same inputs and any
$\delta\in(0,1)$, the randomized polynomial-time bound is
$O(\log(2n)\sqrt{1+\ln\ln(2n)})$ with probability at least $1-\delta$,
given $\lceil\log_2(1/\delta)\rceil$ in unary. All implied constants
are absolute.
\end{corollary}
\begin{proof}
Use a canonical tree $T$ of quality $\alpha$ for capacities $x$. Root it at a
Steiner vertex, subdividing an edge into two edges of its original
capacity if necessary. This preserves the minimum cost for either
choice of endpoint bits. Each leaf sends its terminal upward.
At each internal node pair unmatched terminals from its
children as long as possible, requiring opposite classes in the
bipartite variant. Pass the rest to the parent. In the unrestricted
case the number passed from a cluster $C$ is its cardinality modulo
two. It is at most $x(\partial C)$ because each perfect matching in
the convex combination must leave an odd set at least once.
In the bipartite case all passed vertices have the same class, so
their number is the absolute difference of the class sizes in $C$.
Each perfect matching respecting the bipartition sends at least this
many edges out of $C$, proving the same bound after averaging.
The root passes no vertex in either case, by parity or equality of
the two class sizes.

Write $M$ for the resulting matching. A terminal passed upward from
a subtree is matched outside it. Thus the unique paths of the chosen
pairs load each tree edge by at most its canonical capacity. For any terminal set $S$,
\[
           |M\cap\partial S|\le\kappa_T(S)\le\alpha\,x(\partial S).
\]
The first inequality counts each separated pair on at least one edge
of a minimum extension and uses the load bounds. The second is tree
quality. The pairing takes polynomial time and adds no loss.
Apply Theorems~\ref{thm:summary} and~\ref{thm:batch}.
\end{proof}

\paragraph{Ordinal preferences.}
Consider disjoint finite sets of equally many buyers and items, with
$n$ their total number, at least two. Each buyer gives a strict linear
order on all items consistent with an unknown metric $d$ on their
union. If buyer $b$ ranks $i$ ahead of $j$, then $d(b,i)\le d(b,j)$,
allowing arbitrary tie breaking. A rule receives only the rankings
and returns a bipartite perfect matching or, for a randomized rule,
a distribution over such matchings. It has distortion
at most $D$ if for every profile and every consistent metric its
expected matching cost is at most $D$ times the optimum for that
metric. Cost here is the sum of the buyer--item distances.
Anari, Charikar and Ramakrishnan~\cite[Proposition~3]{ACR} related
derandomization in this model to thin matchings.
Haqi and Oveis Gharan~\cite[Corollary~1.6]{HOG} obtain a factor
$O(\log^2 n\log\log n)$ in this conversion.

\begin{corollary}\label{cor:ordinal}
If there is a randomized rule of distortion at most $D$, there exists
a deterministic rule of distortion $O(D\log^2 n)$ with an absolute
implied constant.
\end{corollary}
\begin{proof}
For each profile take the marginal matching vector $x$ of the rule.
Choose a bipartite matching $M$ as in Corollary~\ref{cor:matching}
with thinness $\alpha$ of order at most $\log n$, breaking ties
by a fixed order. Both choices depend only on the profile.

Fix any consistent metric $d$. By~\cite{FRT} there is a random
dominating tree metric $\rho$ for which each pair has expected
distance at most $O(\log n)$ times its distance in $d$.
For any metric $a$ and pair weights $y$ let $a(y)$ denote the sum
of distances weighted by $y$, identifying a matching with its
incidence vector. Then
\[
       d(M)\le \mathbb E\,\rho(M)
       \le \alpha\,\mathbb E\,\rho(x)
       \le O(\alpha\log n)\,d(x).
\]
The first comparison uses domination on every pair in $M$. For the
second, each tree distance is the sum of lengths of edges separating
the pair. Sum the thinness inequalities for the corresponding cuts
with their nonnegative lengths, then average over trees. The last
bound uses expected stretch separately for each pair of positive
weight. By linearity, $d(x)$ is the expected cost of the given rule.
Substituting its distortion and the bound on $\alpha$ proves the
claim for every consistent metric. This argument is existential
and requires no way to compute the marginals efficiently.
\end{proof}
\section{An alternative construction via sparsest cut}
\label{sec:search}
A sparsest-cut algorithm can find a coloring that decreases the
potential of Section~\ref{sec:exist}. The reduction loses one factor
of order $\log n$. We first give the precise form of the
Chang--Naor--Ren guarantee~\cite[Theorem~3]{CNR} that we use, including
the treatment of zero demand and the bit complexity. We derive it
from their single-scale random zero set theorem~\cite[Theorem~4]{CNR}.

Let $C$ and $D$ be symmetric nonnegative rational matrices on $N$
vertices, giving capacities and demands. Discard their diagonals since
loops cross no cut. For a pair function $f$, write $C[f]$ for
$\sum_{i<j} C_{ij}f_{ij}$ and define $D[f]$ analogously. For a shore
$S$, let $\chi_S$ indicate the pairs separated by $S$. A cut is
admissible if $D[\chi_S]>0$. Its sparsity is $C[\chi_S]/D[\chi_S]$.
A positive off-diagonal demand is necessary and sufficient for an
admissible cut, since one can isolate one endpoint. This convention
matters even on a unit-capacity triangle. With a single unit demand
between vertices one and two, each admissible cut has sparsity two,
whereas isolating vertex three would divide two by zero.

Let $T$ be the set of endpoints of positive off-diagonal demands, $m$ its size
and $s$ the number of positive ordered demand entries after discarding
loops. When an admissible cut exists,
\[
                         2\le m\le\min\{N,s\}.
\]
Indeed a demanded pair has two endpoints, and by symmetry every
endpoint indexes a distinct nonzero row.

\begin{cutrounding}
For the matrices $C,D$ above, no connectivity assumption is needed.
There is an absolute constant $K>0$ and a deterministic algorithm
running in time polynomial in the binary encoding length of $(C,D)$.
It reports infeasibility if there is no admissible cut. Otherwise it
returns the $N$-bit indicator of an admissible cut $\widehat S$ such
that for every shore $S$, with natural logarithms,
\[
 C[\chi_{\widehat S}]D[\chi_S]\le
 K\sqrt{\log m}\,C[\chi_S]D[\chi_{\widehat S}] .
\]
\end{cutrounding}

For an admissible comparison cut, division by the two positive
demands gives the approximation guarantee. When $D[\chi_S]=0$ the
left side vanishes and the right side is nonnegative. The output
itself must have positive demand in either case.
This implies the $O(\sqrt{\log s})$ bound by monotonicity,
also when the support bound counts diagonal entries. The endpoint
bound will let us apply the algorithm directly to dense demands.

\subsection{Combining the scales on the demand endpoints}
\label{sec:scalechoice}

\paragraph{Theorem (terminal embedding).}
Let $T$ be any subset of at least two of the $N$ vertices, and
write $m$ for its size. Let $d$ be a metric of \emph{negative type}
on all vertices. Thus $d$ is positive on distinct pairs, satisfies
the triangle inequality and is realized by squared distances in a
finite-dimensional Euclidean space. There is a positive absolute constant
$K_0$ such that for some positive integer $p$ there exist a map
$F$ into $\mathbb R^p$ and a positive number $A$ at most
$K_0\sqrt{\ln m}$ satisfying
\begin{equation}\label{eq:terminal-map}
 \|F(i)-F(j)\|_2\le d(i,j)\quad\text{for all pairs},\qquad
 \|F(i)-F(j)\|_2\ge d(i,j)/A\quad\text{for }i,j\in T .
\end{equation}
Only the second inequality uses the terminal set. We prove this
normalized form because an upper bound on all pairs is essential
for controlling the capacity.

\paragraph{Choice of threshold.}
The measured descent argument in the full version
of~\cite{CNR}, Section~10, passes from (293) to (295) using a ball-size
ratio $R$ of at least two. With the natural logarithms in (296)--(298),
$\lfloor\log R\rfloor$ can still vanish, as it does at $R=2$.
We use a finite threshold distribution for counting measure that
gives the full logarithm. Draw one integer $J$ from $1,\ldots,m-1$
with probabilities
\[
 \Pr[J=j]=\frac{\log((j+1)/j)}{\log m},\qquad
 \Pr[u\le J<v]=\frac{\log(v/u)}{\log m}
       \quad(1\le u\le v\le m,\ \ u,v\text{ integers}).
\]
The first formula assigns positive masses. The second follows by
telescoping and gives total mass one at the two extreme endpoints.

For $x\in T$ and radius $r$, let $B(x,r)$ be the closed ball in $T$
and write $d(x,U)$ for the distance to a nonempty subset $U$.
The restriction of $d$ to $T$ still has negative type, by restricting
the realizing vectors. By~\cite[Theorem~4, (6)]{CNR} there are
absolute constants $\beta,\delta>0$ and $\kappa>1$ such that at
each scale $\tau>0$ there is a random nonempty set $U_\tau\subseteq T$
with the following property. For every ordered pair $x,y\in T$ with
$d(x,y)\ge\tau$,
\begin{equation}\label{eq:cnr-local}
 \Pr\left[y\in U_\tau,\quad
 d(x,U_\tau)\ge
 \frac{\beta\tau}{\sqrt{1+\log\bigl(|B(x,\kappa\beta\tau)|/
                                         |B(x,\beta\tau)|\bigr)}}\right]
 \ge\delta .
\end{equation}
Here the endpoint names are interchanged relative to (6).

\paragraph{One random set for all pairs.}
Fix integers $b\le-2$ and $a\ge2$ with $2^b\le\beta$ and
$2^a\ge\kappa\beta$. These constants cover the two radii in
\eqref{eq:cnr-local}. Give each $z\in T$ the integer label
\[
        k(z)=\max\{j\in\mathbb Z: |B(z,2^j)|\le J\}.
\]
The maximum exists because the ball starts with one point and
eventually contains all $m$ points, while $1\le J<m$.
Independently of $J$ and of each other, choose $I$ uniformly from
$b,\ldots,a-1$ and $H$ uniformly from $0,1,2$. Group the labels into
triples $\{r-1,r,r+1\}$ centered at integers $r$ congruent to $H$
modulo three. These triples partition the integers because their
centers are spaced three apart.

Conditionally on these choices, assign a set to each occupied
triple, independently across triples. For center $r$ take all of $T$
with probability one half and a fresh copy of $U_{2^{r-I}}$
otherwise. Include $z$ in a set $Q$ exactly when the set assigned
to its own triple contains $z$. If the result is empty, replace it
by $T$. Only finitely many choices are involved.

\paragraph{Separation probability.}
Fix distinct $x,y\in T$ and take the unique integer $q$ with
$2^q\le d(x,y)<2^{q+1}$. Orient the pair so that the ball about
$x$ at radius $2^{q+b}$ has no more points than the ball about
$y$ at that radius. Put
\[
 u=|B(x,2^{q+b})|,\qquad v=|B(x,2^{q+a})|,\qquad R=v/u .
\]
These are the small and large ball sizes and their ratio.
The two small balls are disjoint since twice their radius is
less than $2^q$. Both lie in the large ball about $x$, by the triangle
inequality and $2+2^b\le 2^a$. Thus $v\ge 2u$ and $R\ge2$.
Consider the event $E$ that $k(x)=q+I$ and $k(x)$ is a triple center.
Then
\[
                  \Pr[E]=\frac{\log R}{3(a-b)\log m}.
\]
Indeed $u\le J<v$ is equivalent by monotonicity to
$q+b\le k(x)<q+a$. On that event exactly one choice of $I$ aligns
the scale and one choice of $H$ centers the triple. Multiplying their
probabilities by the threshold probability gives the formula.

On $E$ write $k=k(x)$. Every $z\in T$ within $2^{q+b-1}$ of $x$
has label in this same triple. In fact $k\ge q+b$, so $z$ is within
$2^{k-1}$ of $x$. The triangle inequality gives
\[
 B(z,2^{k-1})\subseteq B(x,2^k),\qquad
 B(x,2^{k+1})\subseteq B(z,2^{k+2}).
\]
For the first inclusion the two radii add to $2^k$. For the second,
$2^{k+1}+2^{k-1}$ is less than $2^{k+2}$. By maximality of $k$ the
first ball on the right has size at most $J$ and the second ball on
the left has size greater than $J$. Hence $k-1\le k(z)\le k+1$.

Fix $J,I,H$ satisfying $E$. Ask that the triple of $x$ use its
random zero set at scale $2^q$ and that this set realize the event
in~\eqref{eq:cnr-local}. The scale is correct because $k-I=q$.
If $y$ is in a different triple, ask also that its triple use all
of $T$. These choices have conditional probability at least
$\delta/4$ by independence and the two fair choices. In either case
$y\in Q$, so the empty-set replacement does not occur. The growth
ratio in~\eqref{eq:cnr-local} is at most $R$ by the choices of $a,b$.
Every point of $Q$ with label in the triple of $x$ belongs to the
selected zero set and therefore obeys the resulting separation.
All points with labels in other triples are farther than $2^{q+b-1}$
from $x$ by the two ball inclusions. Write $c_0=\min\{\beta,2^{b-1}\}$
to cover both bounds. On this success event $d(y,Q)=0$ by membership
and $d(x,Q)\ge c_0\,2^q/\sqrt{1+\log R}$ by separation. Hence
\[
 \mathbb E|d(x,Q)-d(y,Q)|^2
 \ \ge\ \Pr[E]\,\frac{\delta}{4}\,\frac{c_0^2\,2^{2q}}{1+\log R}
 \ \ge\ \frac{\delta c_0^2}{48(a-b)}
          \frac{\log R}{1+\log R}\frac{d(x,y)^2}{\log m}.
\]
The first inequality keeps just the contribution of this event.
The second substitutes the probability of $E$ and uses
$2^{2q}\ge d(x,y)^2/4$ by the choice of $q$. The ratio of logarithms is at least
$\log 2/(1+\log 2)$ by monotonicity.

Finally, on \emph{every} vertex $i$ use the coordinates
$\sqrt{\Pr[Q=U]}\,d(i,U)$ indexed by nonempty $U\subseteq T$.
Each distance function is $1$-Lipschitz by the triangle inequality.
Thus the squared norm of a difference is at most $d(i,j)^2$, since
the probabilities sum to one. On $T$ it is the expectation just
bounded below. Taking square roots proves~\eqref{eq:terminal-map}.
These coordinates serve only as an existence proof. The algorithm
will never enumerate the subsets or sample their distribution.

\subsection{Polynomial-time rounding}
\label{sec:cut-oracle}
\begin{proof}[Proof of the sparsest-cut guarantee]
Check first for a positive off-diagonal demand. If there is none,
report infeasibility. If a demand joins two components of the graph
of positive capacities, return one of the two components. Its
capacity is zero and the demand crossing it is positive, so this
is optimal. Otherwise every admissible cut separates the ends of
a positive-capacity path and therefore cuts a positive edge.

Write $W_C,W_D$ for the sums of capacities and demands over unordered
pairs and $c_*,d_*$ for their respective least positive entries.
These quantities exist by the preceding tests. For the optimal
sparsity $\rho$ we have
\[
                       c_*/W_D\le \rho\le W_C/d_* .
\]
Indeed every admissible cut has capacity between $c_*$ and $W_C$
and demand between $d_*$ and $W_D$.

\paragraph{Feasibility with a prescribed radius.}
For a symmetric matrix $X$ let
$\Delta_{ij}(X)=X_{ii}+X_{jj}-2X_{ij}$, the squared distance
in its Gram representation when $X$ is positive semidefinite.
We use two semidefinite feasibility problems. Both require a
positive semidefinite matrix with diagonal entries at most one.
Use the rational separation oracle of Section~\ref{sec:ent-tree}
in the ellipsoid algorithm of~\cite[proof of Theorem~3.2.1]{GLS}.
It either returns a rational feasible matrix or rules out a ball of
a prescribed radius in the independent entries. Indeed, in dimension
$M=N(N+1)/2$, the number of entries on or above the diagonal, use
volume tolerance $(r_0/M)^M$ for prescribed radius $r_0$.
The oracle accepts only exactly feasible centers. On a violation,
normalize a separating normal by its largest absolute entry, or
reject the guess immediately for a false constant row. If no center
is accepted, the final enclosing ellipsoid has volume at most the
tolerance. This excludes an $r_0$-ball, which contains a cube of
side $2r_0/M$ since its half-diagonal is $r_0/\sqrt M$.

The origin-centered ball of radius $N$ contains the
feasible set since all entries have magnitude at most one by
Cauchy--Schwarz. A perturbation of Euclidean norm $h$ in the
independent entries changes each entry by at most $h$, each squared
distance by at most $4h$ by its formula, and each triangle row by at
most $12h$ by addition. Its operator norm is at most $Nh$ by the
maximum absolute row sum. We give explicit inner radii below.
Only a ball at a sufficiently large guess is needed. At smaller
guesses the algorithm proceeds to the next guess if no point
is returned.

\paragraph{Finding a metric.}
Double $r$ starting at $c_*/W_D$ up to and including the first
guess at least $W_C/d_*$. At each guess put
$P=W_C+2rW_D$ and $\theta=rd_*/(4P)$. Thus $0<\theta\le1/8$
since $P\ge2r d_*$. Seek a matrix $X$ as above whose squared
distances $d_{ij}=\Delta_{ij}(X)$ satisfy
\begin{equation}\label{eq:cut-first}
 \theta/4\le d_{ij}\le1,\qquad
 d_{ij}\le d_{i\ell}+d_{\ell j},\qquad
 \frac{C[d]-2rD[d]}{P}\le-2\theta .
\end{equation}
Impose the pair and triangle rows on distinct indices. The first
two conditions make $d$ a genuine metric of negative type. The last
one bounds its ratio, with $P$ chosen so that changing every distance
by at most $4h$ changes this row by at most $4h$, by the triangle
inequality.

Suppose $r\ge\rho$. Let $S$ be an optimal shore, $w$ its indicator
vector and $I_N$ the identity matrix. Consider
\[
                       X_0=(1-\theta)ww^\top+\theta I_N/4.
\]
The first Gram matrix has cut distances $\chi_S$, and the second
has all off-diagonal distances $1/2$. Thus the least eigenvalue of
the mixture is at least $\theta/4$, its diagonal is at most
$1-3\theta/4$, its distances are between $\theta/2$ and
$1-\theta/2$, and each triangle has slack at least $\theta/2$.
The last fact uses the cut triangle inequalities and slack $1/2$
for the constant distances. The normalized cost row at the cut is
at most $-rd_*/P=-4\theta$, by optimality and positive demand.
At the constant distances it is at most $W_C/(2P)\le1/2$ by
dropping the demand term. Hence at $X_0$ it is at most
\[
                   -4\theta(1-\theta)+\theta/2\le-3\theta,
\]
using $\theta\le1/8$. The perturbation bounds therefore give an
inner radius $\theta/(100N)$, since all margins are at least
$\theta/4$. Use this radius at every guess with its own $\theta$.

Stop at the first returned matrix. This happens by the first
guess at least $\rho$, so $r\le2\rho$ by doubling from a lower
bound. The resulting metric satisfies
\[
                 C[d]/D[d]\le2r\le4\rho .
\]
The denominator is positive by the lower distance bound and the
first inequality follows from the cost row of~\eqref{eq:cut-first}.

\paragraph{Finding a Euclidean map.}
Write $\eta$ for the minimum off-diagonal distance in $d$. Choose
a map as in~\eqref{eq:terminal-map} for the existence argument.
We may take $1\le A\le\sqrt m$ while retaining
$A=O(\sqrt{\log m})$. The lower bound follows by comparing the
two inequalities on a terminal pair. For the upper bound use the
better of that map and the vector of distances to the $m$ individual
terminals divided by $\sqrt m$. The latter map is nonexpansive by
the triangle inequality, and on a terminal pair the coordinate of
one endpoint alone gives the required lower bound for $A=\sqrt m$.

Double a guess $L$ from one through the first power of two at least
$2m$. Seek a positive semidefinite $Y$ with diagonal at most one
whose squared distances $h_{ij}=\Delta_{ij}(Y)$ satisfy
\begin{equation}\label{eq:cut-second}
 h_{ij}\le d_{ij}^2\quad (i\ne j),\qquad
 h_{ij}\ge d_{ij}^2/L^2\quad (i\ne j,\ i,j\in T).
\end{equation}
These are linear rows in $Y$, since $d$ is now fixed.
For $L\ge 2A$, translate the witness map so that one image is zero
and divide all vectors by two. Its Gram matrix has diagonal at
most $1/4$ by the upper bound on $d$. Add $\varepsilon I_N$ to
this Gram matrix, where $\varepsilon=\eta^2/16$. This gives least
eigenvalue at least $\varepsilon$ and increases each off-diagonal
squared distance by $2\varepsilon$. The upper bound on the resulting
squared distance is
\[
                   d_{ij}^2/4+2\varepsilon\le 3d_{ij}^2/8
\]
because $\eta\le d_{ij}$. On terminal pairs the distance before
adding the identity was already at least $d_{ij}^2/(4A^2)$ in
squared units, hence at least $d_{ij}^2/L^2$. All margins are at
least $\varepsilon$, including the diagonal margin since $\eta\le1$.
Use radius $\varepsilon/(100N)$ by the same perturbation bounds.
Thus a feasible matrix is returned by the first guess at least
$2A$, and the accepted $L$ is at most $4A$.

Both searches have polynomially many guesses because the logarithm
of each search range is polynomial in the input length. The first
search uses rational data and radii of polynomial bit length and
returns a matrix of polynomial bit length by the ellipsoid bound.
Consequently $\eta$, its square and all data and radii in the
second search also have polynomial bit length. Neither search
requires the values of the geometric constants.

\paragraph{Returning a cut deterministically.}
Realize $Y$ by rational vectors $y_i$ of polynomial dimension $p$
and bit length, as in Section~\ref{sec:ent-tree}. In brief, rational
symmetric elimination reduces the task to expressing each positive
rational pivot as a sum of rational squares. For a pivot $u/v$ in
positive integers, expand $uv$ in binary and divide by $v^2$.
Every even power of two is a square and every odd power is twice
a square, so two squares per bit suffice.

We enumerate a polynomial-size family of four-wise independent
uniform signs. Let $b'$ be the smallest integer with
$2^{b'}>(p+1)^3$. Greedily choose $p$ columns in the binary vector
space of dimension $b'$, each outside all sums of at most three
distinct earlier columns, including the empty sum. There are at
most $1+p+p^2+p^3$ forbidden vectors, so a scan always succeeds.
Any dependence of at most four columns would express the last
as a forbidden sum. For a uniform binary seed of length $b'$, use
as signs $(-1)$ raised to the binary inner products of the columns
with the seed. Any at most four of these inner products are jointly
uniform by full row rank of the corresponding linear map. Enumerate
all seeds, at most $2(p+1)^3$ by minimality.

Let $\sigma$ be the sign vector. For any vector $v$ in the same
dimension,
\[
 \|v\|_2/\sqrt3\le\mathbb E|\langle\sigma,v\rangle|\le\|v\|_2 .
\]
Indeed the second moment is $\|v\|_2^2$ and the fourth is at most
$3\|v\|_2^4$, since only even multiplicities survive in the expansion.
H\"older's inequality bounds the second moment by the first absolute
moment to power $2/3$ times the fourth moment to power $1/3$,
yielding the lower bound, trivially also for the zero vector.
Cauchy--Schwarz gives the upper bound.

For each seed sort the projections $\langle\sigma,y_i\rangle$.
Test the cuts between successive distinct values and keep the
least sparsity among admissible cuts over all seeds. To analyze
this rule let $f_{ij}=|\langle\sigma,y_i-y_j\rangle|$. Weight each
threshold cut by the length of its interval times the seed
probability. A pair is separated for total interval length $f_{ij}$
at that seed, so the total weighted capacity and demand are
$\mathbb E C[f]$ and $\mathbb E D[f]$. The moment bounds
and~\eqref{eq:cut-second} imply
\[
 \mathbb E C[f]\le C[d],\qquad
 \mathbb E D[f]\ge D[d]/(\sqrt3 L)>0 .
\]
The upper bound uses every pair. The lower bound needs only pairs
in $T$, which carry all demand. Thus an admissible cut occurs.
Writing $\widehat\rho$ for the best returned sparsity gives
\[
 \widehat\rho\le\frac{\mathbb E C[f]}{\mathbb E D[f]}
 \le\sqrt3 L\,\frac{C[d]}{D[d]}
 \le 4\sqrt3 L\rho .
\]
For the first inequality each tested cut has capacity at least
$\widehat\rho$ times its demand, including the zero-demand cuts
by nonnegativity. The next two use the preceding expectation bounds
and the first search, respectively. Since $L\le4A$ this proves
the claimed factor. The projections, sorts and comparisons use
only polynomially many rational operations on polynomial-bit data.
\end{proof}

\subsection{Applying the oracle to a binary hierarchy}

\begin{proposition}\label{prop:descent}
Suppose a deterministic polynomial-time algorithm returns an admissible
cut of sparsity within a nondecreasing factor $\beta(N)$ of the minimum,
with $\beta(N)$ at least one for all orders $N$ at least two.
Require this guarantee only for symmetric nonnegative rational
$N\times N$ matrices with zero diagonal, connected positive-capacity
support and demands equal to the graph capacities plus the demands
$Z$ of a binary hierarchy. Then for any undirected graph on $n$ vertices,
$n$ at least two, with nonnegative rational capacities, one obtains
a canonical tree of quality $O(\beta(n)\log(2n))$ in deterministic
polynomial time. In particular, the algorithm of Section~\ref{sec:cut-oracle}
yields $O(\log^{3/2}(2n))$ quality. Both implied constants are absolute.
\end{proposition}
\begin{proof}
First work with connected positive support and a polynomial bound
on $W/\lambda$ as in Theorem~\ref{thm:scale}. Use the notation of
Section~\ref{sec:exist}. Compute $\lambda$ as the minimum of the
minimum cut values from a fixed vertex to every other vertex.
Every nontrivial cut separates at least one of these pairs. Let $\zeta$ be the tolerance $\lambda/1000$
and $L$ the integer $100\lceil\log_2(2n)\rceil$.
Here $n$ denotes the order of the current connected graph.
Each restart keeps the modified hierarchy.

\begin{procedure}{Descent on binary trees}\label{alg:descent}
\item Start with any rooted binary hierarchy. Compute all boundaries
from the input graph initially and at every restart.
\item Scan all path regroupings and estimate their changes in
$\mathcal A$ to absolute error at most $\zeta/8$. If an estimate is
below $-3\zeta/4$, perform that change and restart at the scan.
\item Build the demand graph $Z$ for the current tree. Call the
approximation algorithm with demands $G+Z$. For the returned cut
$S$ let $k$ be its graph capacity. If $(k+z(S))/k$ exceeds $L$,
separate its colors and restart. Otherwise return the hierarchy
with canonical capacities.
\end{procedure}

An accepted regrouping decreases the potential by more than $\zeta/2$
after accounting for the error. If the scan finishes, the tree is stable
on paths by the same error bound. A successful ratio test then decreases
the potential by at least $k$, since $L$ exceeds
$9+40\log(2n)+40\log n$ by the change of base and $n$ is at least two.
Indeed~\eqref{eq:descent} bounds the change after separation and the
test gives $z(S)$ greater than $(L-1)k$. This decrease is at least
$\lambda$. At termination the approximation guarantee bounds the
reciprocal sparsity of every nontrivial cut by $\beta(n)L$.
Indeed the returned sparsity is at least $1/L$ by the stopping
test and at most $\beta(n)$ times the optimum. Dividing by
$\beta(n)$ and taking reciprocals proves the bound, since every
nontrivial cut has positive capacity and demand.
By~\eqref{eq:cert} the tree has quality at most
$30\beta(n)L+6$.

To count iterations, each edge is first separated exactly once. Thus
\[
  J(T)\le2\sum_H w_H\log(W/w_H)\le2W\log n,\qquad
  0\le\mathcal A(T)\le42W\log n.
\]
The first bound replaces both child boundaries by $W$.
The second uses the entropy of the normalized weights on fewer than
$n$ internal nodes. Nonnegativity follows from the definition of the
charges. The last inequality uses cluster sizes at most $n$ in $\Phi$.
This gives $O((W/\lambda)\log(2n))$ iterations. Each scan has only
quadratically many ancestor pairs. All demands have polynomial bit
length as sums of polynomially many ratios of products of subset sums.
To approximate a logarithm, scale its argument by a power of two into
$[1,2]$. For such a scaled argument $y$, put $t$ equal to
$(y-1)/(y+1)$. Then
\[
                 \log y=2\sum_{i=0}^{\infty}\frac{t^{2i+1}}{2i+1}.
\]
The identity integrates the geometric series for twice the reciprocal
of $1-t^2$ starting at zero. The result is the logarithm of the ratio
of $1+t$ to $1-t$, which is $y$ by substitution. The index starts at
the constant term. Each successive term falls by a factor of at least
nine since $t$ is at most $1/3$. In one potential the absolute
coefficients of the logarithms sum to at most $42W$, counting the
two boundary logarithms and the size logarithm with coefficient
forty for each edge at its first separation. Thus error at most
$\zeta/(672W)$ per logarithm gives error at most $\zeta/8$ for
a difference of two potentials, since twice $42$ divided by $672$
is $1/8$. For a rescaling exponent $a$ compute the reduced logarithm
and $\log 2$ each to this tolerance divided by $1+|a|$. This
absorbs the correction by the triangle inequality. The exponent
and the bit length of the inverse tolerance are polynomially bounded
by the input bit length, so polynomially many terms suffice.
Theorem~\ref{thm:scale} now removes the ratio restriction. Indeed
both $\beta(n)$ and $\log(2n)$ are nondecreasing, so the bound at the
original order applies uniformly to all smaller calls.

For the last assertion take $C$ to be the graph capacities and
$D$ to be the capacities plus the demands of $Z$. For each pair
of distinct vertices $u,v$, a nonroot cluster $P$ containing both
contributes
\[
          \frac{p_P(u)b_P(v)+p_P(v)b_P(u)}{B_P}
\]
to each of the two symmetric entries of $Z$. This adds both
orientations from Section~\ref{sec:exist} and counts the undirected
pair once in the cut sum. Every nontrivial cut has demand
$k+z(S)\ge k>0$ by nonnegativity and connectivity. Every vertex
is a demand endpoint because it has a positive incident capacity.
Thus the guarantee of Section~\ref{sec:cut-oracle} gives a factor
$O(\sqrt{\log n})$ on the original vertices, regardless of the
number of positive entries. Multiplication by the logarithmic
factor in the reduction gives the stated quality.
\end{proof}
\section{Translation-invariant capacities on finite abelian groups}
\label{sec:cayley}

When all element orders in a given abelian group are bounded by a
constant, translation-invariant capacities admit logarithmic quality
in deterministic polynomial time. The construction merges
all cosets of a subgroup at once. To choose the subgroup, we compare
the edge weight of its elements with the number of prime factors of
its order, counted with multiplicity. This choice will control the
cost of replacing any real labeling by its average on each coset.

\begin{theorem}\label{thm:cayley}
Let $\mathcal G$ be a finite abelian group of order $n$ at least two,
given by its addition table. For each element $g$ take a nonnegative
rational weight $w_g$ with $w_0=0$ and $w_g=w_{-g}$. These conventions
give zero diagonal capacities and make the
following capacity independent of orientation. For each vertex $v$
of $\mathcal G$ and nonzero $g$, give the unordered pair $\{v,v+g\}$
capacity $w_g$, counting the pair only once. A deterministic multitape
Turing machine constructs one canonical tree in time polynomial in
the binary encoding length of the table and weights. Its leaves are
precisely the terminals and its edge capacities are nonnegative rationals.
The same tree has quality at most $(q/2)\log_2 n$ for every real upper
bound $q$ on all element orders, including the identity of order one.
In particular, for a positive integer $m$ the bound on any group
isomorphic to $\mathbb F_2^m$ is $\log_2 n$, since every nonzero
element has order two under addition modulo two in each coordinate.
\end{theorem}

\begin{proof}
At each stage use $\mathcal G$ and $w_g$ also for the current quotient
group and its current weights. Keep $n$ and $q$ fixed at their original
values. Write $\mathcal G^*$ for the nonzero elements and $B$ for the
common weighted degree, the sum of $w_g$ over $\mathcal G^*$.
Each vertex now represents a cluster of original terminals. Edges
between current vertices aggregate all capacities between the
corresponding clusters. Thus $B$ is precisely the canonical capacity
to put on the tree edge from any current cluster to its next parent.

For a positive integer $a$, let $\nu(a)$ count its prime factors with
multiplicity, taking zero at one. For any subset $S$ of $\mathcal G^*$
let $\langle S\rangle$ be the subgroup it generates, with the trivial
subgroup for the empty set. Write $r(S)$ for $\nu(|\langle S\rangle|)$
and $w(S)$ for the total weight of $S$. For a nontrivial subgroup $W$
write $W^*$ for its nonzero elements. At positive degree choose $W$
to maximize $w(W^*)/\nu(|W|)$ and let $\rho$ be the attained ratio.
The finite maximum is positive because the whole group is eligible.
We have
\[
 \rho=\max_{\varnothing\ne S\subseteq\mathcal G^*}
                  \frac{w(S)}{r(S)},\qquad
 B/\rho\le \nu(|\mathcal G|)\le\log_2 n .
\]
The maximum excludes the empty set to keep denominators positive.
The equality holds because adjoining all nonzero elements of the
generated subgroup can only increase weight and preserves the
denominator. The first bound tests the whole group. The second
uses that each prime factor is at least two and the quotient has
at most $n$ elements.

\begin{procedure}{Merging cosets}\label{alg:cayley}
\item Start with one leaf for each group element. If only one cluster
remains, return its tree. If the common degree is zero, join the
remaining clusters under one root with zero capacities and return.
\item Choose a maximizing subgroup by the linear program below.
For each coset, make a new parent of its current clusters, giving
every new tree edge capacity $B$.
\item Replace the current group by its quotient by $W$, aggregating
capacities between distinct cosets. Recompute the degree and repeat
the stopping tests and subsequent steps.
\end{procedure}

For a nonzero coset $C$ of $W$ the weight in the quotient is
$|W|\sum_{g\in C}w_g$. Indeed for two cosets with difference $C$
each vertex of the first has one neighbor in the second for each
$g$ in $C$. Counting from the first side counts each unordered pair
once, even for a coset of order two. This proves the claimed form
of the current weights by induction. The order of a projected
element divides its previous order, so $q$ remains valid. Each
nontrivial merge at least halves the group order.

\paragraph{Comparing labels along generators.}
Fix any labeling $x$ of the current vertices by numbers in $[0,1]$.
At a positive-degree step, for any shift $g$ in the group denote by
$a_g$ the total absolute change under that shift and by $x'$ the new
labels on cosets. Write $x_v$ for the label at $v$.
Specifically, for $v$ in the current group,
\[
 a_g=\sum_{v\in\mathcal G}|x_v-x_{v+g}|,\qquad
 x'_{v+W}=\frac1{|W|}\sum_{h\in W}x_{v+h}.
\]
The first formula totals the changes from all starting points.
The second uses the coset average, which does not depend on the
representative since translation within a coset permutes its members.

Scan the elements of $W^*$ in nondecreasing order of $a_g$, retaining
each element that enlarges the subgroup generated so far. This scan
is only for analysis. Let $g_1,\ldots,g_j$ be the retained elements,
let $H_i$ be the subgroup generated by the first $i$ of them,
and write $H_0$ for the trivial subgroup. The last subgroup is $W$
since all skipped elements were already generated. Let $d_i$ be
the index of $H_{i-1}$ in $H_i$. The quotient is cyclic, generated
by the image of $g_i$, so $d_i$ lies between two and $q$ by strict
enlargement and the order bound.

For a nonnegative threshold $t$ let $S_t$ consist of elements of
$W^*$ whose changes are at most $t$. By the end of this prefix the
selected elements generate exactly $\langle S_t\rangle$. Hence
\[
 \sum_{i:\,a_{g_i}>t}\nu(d_i)
   =\nu(|W|)-r(S_t)
   \le \rho^{-1}\sum_{g\in W^*:\,a_g>t}w_g .
\]
Both sums select changes strictly above the threshold. The equality
uses multiplicativity of the subgroup indices along a chain and
additivity of prime counts on products. For the inequality, multiply
by $\rho$. Its product with $\nu(|W|)$ is the weight of $W^*$ by
choice of $W$, and its product with $r(S_t)$ is at least the weight
of $S_t$ by maximality, also for the empty prefix. Integrating gives
\[
 \sum_{i=1}^j\nu(d_i)a_{g_i}
       \le \rho^{-1}\sum_{g\in W^*}w_g a_g .
\]
The sum starts at the first retained generator. Each term contributes
for an interval of thresholds of length equal to its change.

Choose independent uniform integer coefficients $t_i$, one from each
set of $d_i$ consecutive representatives modulo $d_i$ centered at zero.
In a tie between the two signs of a half-period choose the positive
one. The sum of $t_i g_i$ is uniform in $W$, since at each stage
the new coefficient chooses a uniform coset of $H_{i-1}$ in $H_i$
independently of the uniform element already obtained in $H_{i-1}$.
We have
\[
 \mathbb E|t_i|=\frac{\lfloor d_i^2/4\rfloor}{d_i}
             \le d_i/4\le q/4 .
\]
The identity sums twice each positive distance from zero up to half
the period, counting an exact half-period only once. The bounds drop
the floor and then use the order bound. For any shifts $g,h$,
\[
 a_{g+h}\le a_g+a_h,\qquad a_{-g}=a_g .
\]
The first assertion applies the triangle inequality through the
intermediate vertex $v+g$ and reindexes the second sum. The second
reverses the shift by reindexing the starting point.

\paragraph{Paying for a merge only once.}
Take $h$ uniformly in $W$. For the total weighted absolute change on
the new tree edges we obtain
\begin{align*}
 B\sum_{v\in\mathcal G}|x_v-x'_{v+W}|
 &\le B\,\mathbb E a_h
 \le \frac{qB}{4}\sum_{i=1}^j \nu(d_i)a_{g_i}\\
 &\le \frac q2\log_2 n
          \left(\frac12\sum_{g\in W^*}w_g a_g\right).
\end{align*}
The first bound brings the average outside the absolute value by
convexity. For the second, use the uniform representation of $h$,
apply the shift bounds once per unit of absolute coefficient, then
use the expectation bound and the fact that each retained index
has at least one prime factor. The index range covers all retained
generators. The last bound uses the integrated estimate and the
bound on $B/\rho$.

The parenthesized expression is the sum of capacity times absolute
label difference on all edges made internal by this merge, since
the unhalved sum counts each unordered edge twice. On the remaining
edges this sum cannot increase under passage to the quotient.
Indeed, for each current edge between distinct cosets
the new absolute difference is at most the average old difference
obtained by adding the \emph{same} shift $h$ to both endpoints.
For any fixed shift in $W$ these edges are permuted with their
weights unchanged. Summing and using the aggregated quotient
capacities proves the comparison.

Start with the desired terminal bits. The total weighted absolute
change on the edges made internal over all steps is bounded by the
initial cut cost, since at each step the change on the surviving
edges plus that on the removed edges is at most the pre-merge total.
The zero-degree step adds nothing. Therefore the displayed bound
summed over merges proves the stated factor for the fractional tree
labeling. Threshold all labels at one common uniform point of $(0,1)$.
Each tree edge is cut with probability equal to its absolute label
difference and the terminal bits are unchanged. Some threshold costs
at most the fractional cost. As only the analysis depends on the
labeling, the same tree works for every terminal cut. Canonical
capacities give the opposite inequality by Section~\ref{sec:canon}.

\paragraph{Finding the subgroup.}
The set function $r$ is integer-valued, nondecreasing and submodular.
For subgroups $H,J$ of the current group write $H+J$ for the set of
all sums with one summand from each subgroup. Then
\[
        |H+J|\,|H\cap J|=|H|\,|J|.
\]
The addition map from $H\times J$ onto $H+J$ has a kernel consisting
of the pairs $(h,-h)$ with $h$ in the intersection, giving the identity.
Taking prime counts turns these products into sums. For two subsets
of nonzero elements the subgroup generated by their union is the sum
of their generated subgroups, while the subgroup generated by their
intersection is contained in the intersection of those subgroups.
Containment gives divisibility of orders, proving monotonicity and
the submodular inequality. In particular the increase from adding an
element cannot grow when the initial set grows, by applying submodularity
to the smaller set with that element added and the larger set without it.

For each permutation $\pi$ of $\mathcal G^*$, let $z^\pi_g$ be the
increase in $r$ upon inserting $g$ in that order. Use nonnegative
variables $u_g$ and the linear program
\[
     \max\ \sum_{g\in\mathcal G^*} w_g u_g
     \quad\text{subject to}\quad
     \sum_{g\in\mathcal G^*} z^\pi_g u_g\le1
     \quad\text{for every permutation }\pi .
\]
The constraints bound every ordered sum of increments. For any
subset $S$ of $\mathcal G^*$, the sum of $z^\pi_g$ on $S$ is at
most $r(S)$, since deleting preceding elements outside $S$ can
only increase the increments and the resulting sum telescopes.
This proves feasibility of the scaled indicator $\mathbf1_S/r(S)$
whenever $S$ is nonempty. The optimum is therefore at least $\rho$.

For a nonnegative vector $u$, sort the elements in nonincreasing
order of $u_g$, with ties broken by the input order. For each
nonnegative real $t$ denote by $A_t$ the elements with $u_g$ strictly
above $t$. The sorted permutation attains the full sum $r(A_t)$
on each such prefix. Every other permutation attains at most this
sum. Integrating over $t$ maximizes the constraint left side at the
sorted permutation, so sorting gives a separation oracle. For
feasible $u$,
\[
 \sum_{g\in\mathcal G^*} w_g u_g
  =\int_0^\infty w(A_t)\,dt
  \le \rho\int_0^\infty r(A_t)\,dt\le\rho .
\]
The identity counts element $g$ for length $u_g$. The first inequality
is the maximum ratio property, valid also at empty levels with both
sides zero. The second is the constraint for the sorted permutation.
Thus the optimum is $\rho$. Since it is positive, some nonempty
prefix of an optimum at a positive-length interval of thresholds
must attain the ratio, or the first inequality would be strict.
Return its generated subgroup, which also attains the ratio.

Subgroups can be generated by repeated closure using the given table.
Trial division factors their orders in time polynomial in $n$, since
no order exceeds $n$. Thus the oracle takes polynomial time. Placing
any element first bounds its coordinate by one, since its first
increment is at least one. All constraint coefficients are integers
at most $\log_2 n$ by the prime count bound. Polynomial-time rational
optimization by separation~\cite{GLS} therefore gives an optimal
vector of polynomial bit length. Each quotient table is obtained
by adding representatives and taking their cosets. Each aggregated
capacity is a sum of original capacities with polynomial bit length.
There are at most $\log_2 n$ quotient steps, proving the time bound
for Algorithm~\ref{alg:cayley}.
\end{proof}

\section{What remains for logarithmic quality}\label{sec:remaining}
The issue in the deterministic construction is the enumeration in
Algorithm~\ref{alg:trade}. In the notation of the test in
Section~\ref{sec:batch}, after its preliminary minimum cut, suppose the
total incidence $S$ on $U$ is positive. For a witness $X\subseteq U$,
call a rational-valued function $f$ on $U$ with values in $[-1,1]$
a sufficient prediction if
\begin{equation}\label{eq:predict-threshold}
 \sum_{i\in U}s(i) f_i
          \left(\mathbf1_X(i)-\frac{s(X)}{S}\right)
                 \ge 2\cdot10^{-5}s(X).
\end{equation}
The threshold requires positive correlation only after subtracting
the incidence-weighted mean. Recall that $\bar f$ is the mean of
$f$ under the weights $s(i)/S$ and that $w_f(i)$ denotes
$s(i)(f_i-\bar f)/2$. The threshold guarantees that the centered objective
at $X$ before charging its boundary is at least $10^{-5}s(X)$ by
division by two. This is weaker than~\eqref{eq:weak-correlation}
but suffices for the edit that follows it. Indeed,
\[
 w_f(X)-6Lk_U(X)
 \ge \left(10^{-5}-\frac{6}{100A}\right)s(X)
 \ge 10^{-6}\tau .
\]
The first inequality subtracts the boundary charge using the witness
condition~\eqref{eq:batch-cut}. The second uses $A\ge 10^{18}$ and
$s(X)\ge\tau$, from the parameter choice and the same condition.
For each $Y\subseteq U$, the source--sink cut with $Y$ on the source
side has capacity
\[
 \sum_{i\in U\setminus Y}(w_f(i))_+
 +\sum_{i\in Y}(-w_f(i))_++6Lk_U(Y)
 =\sum_{i\in U}(w_f(i))_+-\bigl(w_f(Y)-6Lk_U(Y)\bigr).
\]
The identity collects the source and sink arcs using
$(x)_+-(-x)_+=x$, by the two possible signs of $x$. A minimum cut
exists by finiteness, and any minimizing $Y^*$ attains at least
the signed objective of $X$. Both shores have incidence
at least $w_f(Y^*)$ by centering and the pointwise incidence bound.
Thus the shore of smaller $a$-mass (either one in a tie) is
nonempty, has mass at most one half, and gives a legal single cell
of tag one. Its boundary is unchanged by complementation, so
\eqref{eq:batch-gain} gives a decrease of at least $10^{-6}\tau/(4L)$.
It suffices to predict one remaining witness this well or to find
any legal edit decreasing the price by at least $10^{-6}\tau/(4L)$.
This is the progress guarantee used to count restarts in
Theorem~\ref{thm:batch}. If a polynomial-time routine always gave
such an edit or a polynomial list containing such a function whenever
a witness exists, taking $r$ to be the ceiling of $\sqrt n$ would
give logarithmic quality in polynomial time. Check any proposed
edit for legality and sufficient decrease. For a list, check the
edit from the minimum cut for each valid prediction. If no check
succeeds, the guarantee of the routine excludes every witness.

For the randomized construction a constant in place of $\sqrt m$ in
Lemma~\ref{lem:ent-step} would suffice by Theorem~\ref{thm:ent-tree}.
A bound on the capacity-weighted sum is enough. The distinction from
bounding every pair separately is important, as the example in
Section~\ref{sec:limitation} demonstrates.
\subsection{Why it matters which witness is predicted}
\label{sec:proxy-limit}

One might try to satisfy \eqref{eq:predict-threshold} for \emph{every}
witness with a common list of predictions. We show a limitation of
this requirement on an input to the local test. Even a description
that may abstain and whose decoder knows the cut loses information
as the number of messages decreases. On the same input a simple edit
makes progress without predicting any witness.

Let $M$ be a power of two at least two. For coordinate indices
$i$ and prefix lengths $j$ from one through $M$, define the alphabet
size $D_i$, vertex count $N$, prefix length in bits $h_j$ and initial
cutoff $\ell$ by
\[
 D_i=M2^{2^i},\qquad N=\prod_{i=1}^M D_i,\qquad
 h_j=\sum_{i=1}^j\log_2 D_i,\qquad \ell=2\log_2 M-1 .
\]
The factor $M$ permits an exact fraction $1/M$ in each alphabet.
The product counts all words, the sum counts the bits in a prefix,
and the cutoff makes $2^{\ell+1}$ equal to $M^2$. The logarithms
are integral since $M$ and all $D_i$ are powers of two.
Let $V$ consist of these words, taking the symbols in coordinate $i$
from one through $D_i$. Let $Z$ be a uniform vertex.

At each integer scale $j$ from $\ell+1$ through $M-1$, a
\emph{description} specifies a nonnegative integer $m$ at most $2^{h_j}$
and assigns each vertex a probability distribution on a common alphabet of $m$
messages and an extra symbol for abstention. Write $C$ for the output
on $Z$ and $B$ for the event of no abstention. Call $\Pr(B)$ the
coverage. For positive coverage and any $X\subseteq V$, let $e(X)$ be the least
conditional probability of an erroneous membership bit given $B$,
over deterministic maps from the $m$ messages to bits chosen with
knowledge of $X$. For signed
predictions let $g$ range over functions of the output alphabet into
$[-1,1]$, including a value on abstention. Write $G(X)$ for the largest
absolute centered correlation
\[
 G(X)=\sup_g\left|\mathbb E\big[g(C)(\mathbf1_X(Z)-|X|/N)\big]\right|.
\]
The expectation includes abstentions and the subtracted fraction
is the unconditional mean of the bit. Both $e$ and $G$ refer to the
description being considered.

\begin{proposition}\label{prop:proxy-limit}
For each such $M$ there is a connected graph on $V$ with rational
capacities positive precisely on its edges and a nonempty family
of cuts of capacity one, each containing more than half and at most
three quarters of the vertices. At each scale $j$ one description
never abstains and has error at most $(M-j)/M$ on every cut in
the family. The graph and family depend only on $M$.

Conversely, for any fixed $\beta\in(0,1]$ and $p$ at least one, there
is a threshold $M_0(\beta,p)$ with the following property. For every
such $M$ at least $M_0(\beta,p)$, take any list of at most
$\exp((\ln N)^p)$ descriptions per scale, each with $\Pr(B)\ge\beta$.
Then a single cut $X$ in the family satisfies, for every listed
description at every scale,
\begin{equation}\label{eq:proxy-weak}
 e(X)\ge\frac{M-j}{128M},\qquad
 G(X)\le\frac{2\ell+1}{M}+\sqrt{\frac{3(j-\ell+2)}{M}} .
\end{equation}
Thus the error is necessary up to a constant, and even the best signed
correlation vanishes when $j=o(M)$, since $\ell$ grows only logarithmically.
\end{proposition}

\begin{proof}
Put $q=1-1/M$, the fraction of unused symbols in each coordinate.
Construct a graph $G_0$ by joining vertices differing only in coordinate $i$ with capacity
$q^{-M}/(ND_i)$. This gives positive rational edge capacities and a connected graph
since coordinates may be changed one at a time. Choose a set $A_i$
of $D_i/M$ symbols in each coordinate. Let $X$ consist of the words
with a symbol in its chosen set in at least one coordinate. All such
choices give a nonempty family since $D_i/M$ is integral. Then
\[
 \frac{|X|}{N}=1-q^M,\qquad
 g_{G_0}(X)=Nq^M\sum_{i=1}^M\frac{D_i}{M}\frac{q^{-M}}{ND_i}=1 .
\]
The first identity uses independence of the uniform coordinates.
For the second, count from the $Nq^M$ outside vertices, each with
$D_i/M$ inside neighbors in direction $i$. The final equality cancels
the common factors and sums $M$ copies of $1/M$. The fraction lies
in the claimed range because $(1-1/M)^M$ increases from $1/4$ at
two to its limit $1/e$, strictly below $1/2$. The last inequality follows from the first
three terms of the exponential series at one. Monotonicity follows
by differentiating the
logarithm and using $\ln(1+x)\le x$ for positive $x$, by concavity.
Report the first $j$ symbols without abstention. They use exactly
$2^{h_j}$ messages by the prefix count. Testing them fails only at
a hit in one of the remaining coordinates, of total probability
at most $(M-j)/M$ by the union bound.

\paragraph{What a message can reveal.}
Fix any scale $j$ and description, with no coverage requirement.
Given $C$, draw $Z'$ independently
of $Z$ from the same conditional law. For any nonempty set $I$ of
coordinates use $Z_I$ for their joint word and $D_I$ for the product
of their alphabet sizes. Then
\[
 \Pr[Z_I=Z'_I]
 \le\sum_c\max_z \Pr[C=c,Z_I=z]
 \le \frac{2^{h_j}+1}{D_I}.
\]
For the first inequality, conditional on an output $c$ of positive
probability, the sum of squared atom masses is at most the largest
atom mass. Zero-probability outputs contribute zero. The second
counts all outputs, including abstention, and uses
that every word $z$ has unconditional probability $1/D_I$.

We use this bound for any single coordinate of index at least $j+2$
and for the whole suffix of indices above $\ell$. In both cases the
agreement probability is below $1/M$ for all $M$ above an absolute
threshold, uniformly in the scale and description. Indeed
\[
 h_j=2^{j+1}-2+j\log_2 M\le 3\cdot 2^j,\qquad
 h_M-h_\ell-h_j\ge\log_2 D_M-h_\ell\ge M^2 .
\]
The identity sums a geometric series. The first bound uses
$j\log_2 M\le M^2\le 2^j$ because both factors are at most $M$ and
$j$ is at least $\ell+1$, respectively. The second leaves
at least the last coordinate above $j$. The third uses that $h_\ell$
is of order $M^2$ while $\log_2 D_M$ exceeds $2^M$. For a single
index at least $j+2$, its bit length exceeds $h_j$ by at least $2^j$
by the first bound. Thus in either case the displayed probability
is at most $2^{1-M^2}$, which is below $1/M$.

\paragraph{Error after abstentions.}
Fix $\beta\in(0,1]$ and take $M$ sufficiently large depending only on
$\beta$. At any scale $j$ consider any description with $\Pr(B)\ge\beta$,
using the conditionally independent draws above.
Fix $A_1,\ldots,A_\ell$ arbitrarily at their prescribed sizes and
choose the remaining sets independently and uniformly, each $A_i$
of size $D_i/M$. Use
$\mathbb E_A$ for averaging over those sets. In probabilities involving $Z$ and
$Z'$ hold the chosen sets fixed unless explicitly averaging over them.
Write $E$ for the event that $Z_i$ avoids $A_i$ at every index $i$
from one through $\ell$. Its failure probability given $B$
is at most $\ell/(\beta M)$ by the union bound and the coverage
assumption, hence at most one quarter for large $M$. Each of the
preceding agreements has probability at most $1/(\beta M)$ given
$B$, also at most one quarter.

Let $H$ count the indices above $\ell$ where $Z$ and $Z'$ differ.
We have
\begin{equation}\label{eq:proxy-hamming}
 \mathbb E[\mathbf1_E H\mid B]\ge (M-j)/4 .
\end{equation}
Indeed if at least two coordinates follow $j$, each index from
$j+2$ onward contributes at least one half by subtracting the
two failure probabilities above from one. There are at least
$(M-j)/2$ such indices. If only one follows $j$, use disagreement
of the entire suffix above $\ell$, which contributes at least
one half by the same subtraction.

For every fixed $X\subseteq V$ the same decoder answers for both vertices, so
\begin{equation}\label{eq:proxy-two}
 2e(X)\ge\Pr[\mathbf1_X(Z)\ne\mathbf1_X(Z')\mid B].
\end{equation}
Indeed on disagreement at least one answer is wrong, and each
sample has the same error given $B$ because $B$ is determined by $C$.
Now hold the pair fixed with $E$ true and average over the remaining
sets. The first vertex avoids all remaining
sets with probability $q^{M-\ell}$, at least $1/4$ by the bound on
$q^M$. Conditional on avoidance, each differing coordinate $i$
gives a hit for the other vertex with probability
$(D_i/M)/(D_i-1)$, at least $1/M$ by uniform sampling among the
remaining symbols. These events are independent across coordinates.
Their union therefore has probability at least $1-q^H$, which is
at least $H/(2M)$ by concavity in $H$ between zero and $M$ and
$1-q^M\ge1/2$ by the cut fraction estimate. We conclude
\[
 \mathbb E_A e(X)\ge \tfrac1{16M}\mathbb E[\mathbf1_E H\mid B]
              \ge \frac{M-j}{64M}.
\]
The first inequality multiplies the avoidance and hit estimates
and divides by two using \eqref{eq:proxy-two}. The second uses
\eqref{eq:proxy-hamming}.

\paragraph{Signed predictions.}
For any scale and description, regardless of coverage, and every
choice of the $A_i$ of sizes $D_i/M$, let $Y$ be the cut that
uses only the coordinates above $\ell$,
and let $b=q^{M-\ell}$ be its outside fraction by independence.
Then
\[
 G(X)\le G(Y)+2\ell/M,\qquad
 G(Y)=\mathbb E_C\left|\Pr[Z\notin Y\mid C]-b\right|.
\]
For the first inequality, the restored tests change the bit on at most
an $\ell/M$ fraction by a union bound, and change its mean by at most
the same amount. For the identity, center the complementary bit
and choose the sign of its conditional mean separately at each output,
including abstention.

Now take $M$ above the absolute threshold for the agreement estimate,
choose the sets above $\ell$ independently and uniformly as before,
and let $J$ count agreements above $\ell$ between the conditionally
independent draws $Z$ and $Z'$ given $C$. For a fixed
pair the probability over the remaining sets that both avoid $Y$ is
at most $b^2q^{-J}$.
Indeed an equal symbol avoids its chosen set with probability $q$,
and two different symbols both avoid with probability at most $q^2$
by sampling without replacement. The factors multiply across indices.
Consequently
\[
 \begin{aligned}
 (\mathbb E_A G(Y))^2
 &\le\mathbb E_{A,C}\big(\Pr[Z\notin Y\mid C]-b\big)^2\\
 &\le b^2\mathbb E(q^{-J}-1)
 \le 3\mathbb E J/M
 \le 3(j-\ell+2)/M .
 \end{aligned}
\]
The first inequality is Cauchy--Schwarz. In the second, the square
of the conditional probability counts joint avoidance by the two
draws, and the cross term uses the fixed outside fraction. The
third uses $b\le1$ since $b$ is a probability, and the chord bound for the convex exponential
between zero and $M$, where $q^{-M}\le4$ by the cut fraction bound.
For the fourth, count all indices through $j+1$ above $\ell$ and
add at most one for later indices, each having agreement probability
at most $1/M$.

\paragraph{One cut for all scales.}
Return to any fixed $\beta\in(0,1]$, with $M$ sufficiently large
depending only on $\beta$. The following bounds hold at every scale,
for every description of coverage at least $\beta$ and every fixed
choice of the first $\ell$ sets of the prescribed sizes.
For every $X$ the minimum defining $e(X)$ ranges over the same finite
set of maps from messages to bits. Seeing the cut allows the decoder
to choose a different map for each cut. We can therefore compare two
cuts using a fixed map and then take minima.
Choose each random set as the prescribed initial segment of an
independent uniform permutation. Transposing two entries at coordinate
$i$ changes membership on at most $2/D_i$ of the vertices, by counting
the two affected symbols. Thus the error of each fixed decoder given
$B$ changes by at most $2/(\beta D_i)$, and the same holds for the
minimum. The signed supremum for $Y$ changes by at most $2/D_i$ since
its outside fraction is fixed. Expose the permutations in coordinate
order from $\ell+1$ to $M$, one entry at a time. The two Doob
martingales start at $\mathbb E_A e(X)$ and $\mathbb E_A G(Y)$
and end at $e(X)$ and $G(Y)$. A transposition couples completions for
any two possible next entries, so each increment has magnitude at
most $2/(\beta D_i)$ in coordinate $i$. The sum of
squared increment bounds is at most
\[
 4\beta^{-2}\sum_{i>\ell} D_i^{-1}\le 4\beta^{-2}2^{-M^2}.
\]
The sum counts $D_i$ exposures per coordinate. The inequality uses
$D_i\ge M2^{M^2}$ for every exposed coordinate by the initial cutoff,
and at most $M$ coordinates.

Apply the Azuma--Hoeffding inequality to the lower tail of $e(X)$
with deviation $(M-j)/(128M)$ and the upper tail of $G(Y)$ with
deviation $1/M$. These are the slacks in \eqref{eq:proxy-weak}
after the expectation estimates and restoration of the first tests.
Specifically, both
\[
 \Pr_A\!\left[e(X)<\frac{M-j}{128M}\right]
 \quad\text{and}\quad
 \Pr_A\!\left[G(Y)>\sqrt{\frac{3(j-\ell+2)}{M}}+\frac1M\right]
\]
are at most $\exp(-c\beta^2 2^{M^2}/M^2)$ with the absolute constant
$c=1/(8\cdot128^2)$, by dividing the square of the smaller guaranteed
deviation $1/(128M)$ by twice the sum of squared bounds. The natural logarithm
of the number of events is at most $\ln(2M)+(\ln N)^p$ by the list
sizes and the two tails. This grows only as $O(2^{pM})$ because
$h_M$ is of order $2^M$ by its geometric sum. Thus the union bound
is below one for sufficiently large $M$, giving the common cut.
\end{proof}

\begin{proposition}[A witness missed by every listed prediction]
\label{prop:missed}
Fix a rational exponent $\xi$ strictly between zero and one. For
graphs of order $N$ take $r=\lceil N^\xi\rceil$ in Theorem~\ref{thm:batch}. For arbitrarily
large orders $N$ there is a connected graph with nonnegative rational
capacities, positive minimum cut $\lambda$ and total capacity $W$
with $W/\lambda\le 2N^3$. At the root use the uniform measure,
singleton cells of tag one, and test all edges on $U=V$ with $L=1$.
Use the prescribed tolerance $\tau=\lambda/(10^5N^3(N+2))$ and
coefficient $A=10^{18}J$ of Section~\ref{sec:batch}. Then every list
of at most $\exp((\ln N)^2)$ rational-valued functions on $U$
into $[-1,1]$ misses some
common witness to \eqref{eq:batch-cut}. Here missing means failing
\eqref{eq:predict-threshold}. The list may depend on the entire input.
\end{proposition}

\begin{proof}
Use the graph of Proposition~\ref{prop:proxy-limit}. Again let $q$
be the fraction $1-1/M$ of unmarked symbols in each coordinate. At the root
start with singleton cells of tag one. In the test of this class,
$U$ is $V$, $L$ is one, the measure $a$ is uniform, and $s$ is
weighted degree since every edge joins distinct cells of that tag.
The total incidence $S$ and the incidence of any family member $X$
satisfy
\[
 S=q^{-M}\sum_{i=1}^M(1-1/D_i)=\Theta(M),\qquad
 s(X)=(1-q^M)S .
\]
The first identity counts $D_i-1$ neighbors per vertex in each
direction and multiplies by the corresponding edge capacity.
The order bound uses that $q^{-M}$ is at most four and each summand
lies between one half and one. The final identity uses equal degrees
and the cut fraction. In particular $s(v)=Sa(v)$ at every vertex
$v$, so the preliminary minimum cut has objective at most zero
because only the nonpositive boundary term remains.

Every edge has capacity at least $1/N^2$ since no alphabet is larger
than $N$. Connectivity therefore gives $\lambda\ge 1/N^2$.
The total capacity is $S/2$ by incidence counting, at most $2M$
by the formula for $S$. Since $M$ is at most $N$, this proves
the stated ratio bound. The minimum cut is at most one by
the exhibited cuts. Use the tolerance of the connected construction
on this graph at its original root. Then $\tau$ is at most one,
since the tolerance divides the minimum cut by $10^5N^3(N+2)$. The coefficient $A$ is bounded in terms of $\xi$
by the group count in Theorem~\ref{thm:batch}. Every family member
is therefore a witness for sufficiently large $M$. Its mass is at
most three quarters and its incidence grows linearly in $M$, while
$100ALk_U(X)+\tau$ stays bounded because its boundary costs one.

For each listed function $f$, output a sign at vertex $v$, choosing
the positive sign with probability $(1+f(v))/2$ so that the mean
equals $f(v)$. These are two-message descriptions without abstention.
Use them at scale $\ell+1$ with $\beta=1$ and $p=2$. This choice permits the stated list size, which includes any fixed
polynomial bound since $\exp((\ln N)^2)$ exceeds every
fixed polynomial eventually. On the common cut of
\eqref{eq:proxy-weak}, for every such $f$,
\[
 \left|\sum_{v\in V}s(v)f(v)(\mathbf1_X(v)-s(X)/S)\right|
 \le S G(X)=o(s(X)).
\]
The inequality uses the uniform incidence law and takes the output
sign itself as the decoder. The estimate follows uniformly since
$\ell+1$ is logarithmic in $M$ and $s(X)$ is at least half of $S$.
This is below the required threshold for sufficiently large $M$.
\end{proof}

The assertion is about the input to the local test, irrespective of
whether Algorithm~\ref{alg:trade} ever reaches its sign enumeration.
In fact, retag all singleton cells with the largest legal common tag
$h$, of order $\log N$ by the size constraint. This reduces $F$ from
$S/2$ to $S/(2h)$ because every edge receives the same discount.
For large $M$ the saving is at least $S/4$, since $h$ is at least
two. This exceeds the required decrease $10^{-6}\tau/4$ because
$S$ grows linearly with $M$ and $\tau$ is at most one.
The example leaves open both the search for one useful prediction
and the search for a different improving edit on general inputs.
\section{A limitation of the pointwise variation bound}
\label{sec:limitation}

A natural way to seek logarithmic quality in polynomial time is to
improve the estimate \eqref{eq:ent-vector} for each edge. The example
below shows why the entropy and moment bounds of
Section~\ref{sec:entropy-step} alone do not suffice. At many levels
the optimizer reveals almost all of an index, but leaves a sign
unbiased. Perturbing the score by the majority of these signs changes
the label weights at all those levels in a way that survives averaging
over prices.

Use the notation of Section~\ref{sec:entropy-step}. In particular,
$m$ counts levels, $d$ is the squared Euclidean distance, $\mathcal H$
is the set of tags, and $q_h$ is the vector of clipped label weights
averaged over the prices. The precision $s_j$ at level $j$ is
$2^{j-1}$, doubling from one. We write $t$ for the vector of prices
and $F_t$ for the penalty used in \eqref{eq:resp3}. Exact balance means that a starting vertex
of law $\mu$ gives a destination of the same law, after averaging
both the starting vertex and the prices.

\begin{proposition}\label{prop:limitation}
Take $c_0$ to be one and $b_0$ to be $1/32$ in
Lemma~\ref{lem:ent-step}. Use the constants $C_s,C_H,C_E$ of
Section~\ref{sec:entropy-step}, respectively $2400,4801,1024$.
There is an absolute constant $c>0$ for which the following holds.
Fix any integer $K$ at least $26C_s$, any positive integer $q$
satisfying the geometric tail bound of that section, and any positive
rational $\epsilon$ at most $1/16$ in \eqref{eq:resp3}.
For arbitrarily large $m$ there is a vertex count $N$ at least two
yielding $m$ levels and three nonempty intervals as in
Section~\ref{sec:entropy-step}. On these vertices there are rational
vectors in the unit ball with variance at least $1/32$ under the
uniform prior, satisfying the triangle inequalities for $d$, and
nested partitions satisfying
\eqref{eq:ent-bounds} and \eqref{eq:ent-kl}. The partitions run
from the trivial $P_0$ to the singleton partition $P_m$, and the
third interval has strictly greater total $\beta_j$-weight than
each of the first two.

There are real offsets $\eta$ of sum zero such that for every vertex
$u$ and price vector $t\in[1,3/2]^{\mathcal H}$ the maximizing law
$p_{u,t}$ in \eqref{eq:resp3} is unique. Under independent prices with
density $960(z-1)^2(3/2-z)^2$ on $[1,3/2]$, these laws balance the
marginal exactly and give expected squared distance at most $1/6400$.
With clipping parameter $\xi$ set to $1/2$, there exist two vertices
$u_+,u_-$ at positive distance satisfying
\[
 \sum_{h\in\mathcal H}\frac{\|q_h(u_+)-q_h(u_-)\|_1}{h}
          \ge c\sqrt m\,d(u_+,u_-).
\]
Here $c$ is independent of $K,q,\epsilon$ and $m$. The lower bound
matches the dependence on $m$ in \eqref{eq:ent-vector} for fixed
regularization strength.
\end{proposition}

\begin{proof}
We start by describing the points and the partitions.
Take a sufficiently large integer $m$ and let $M$ be the least power
of two at least $m$. Choose as many consecutive levels as possible
from $\lceil m/2\rceil$ through $m-1$ subject to their number being
odd. Write $\mathcal J$ for these levels and $k$ for their number.
Thus $k$ is at least $m/3$ for large $m$, since at most one level
is discarded. At each selected level $j$ use a scale $h_j$ and an
alphabet of index size $D_j$ given by
\[
 h_j=s_j/M,\qquad D_j=2^{2h_j-1}.
\]
The first uses the precision of level $j$ divided by a common
power of two. It is an integer power of two for large $m$ because
the first selected precision grows exponentially in $m$.
The second leaves room for one sign bit among $2h_j$ bits.

Choose independently at each selected level a uniform index $i_j$
among $D_j$ possibilities and an independent fair sign $\sigma_j$.
Append independent uniform bits at the final level until there are
$2^{m-2}$ bits in total. This is possible since
\[
 \sum_{j\in\mathcal J} 2h_j\le 2^m/M\le 2^{m-2}.
\]
The first inequality sums the geometric series of precisions through
level $m-1$. The second uses that $M$ is at least four. Let the points
be the resulting bit strings with the uniform law $\mu$. Their number
$N$ is $2^{2^{m-2}}$ by counting bits, so the definition of $m$ in
Section~\ref{sec:entropy-step} returns the chosen integer. Indeed
$\log_2(2N)$ is one more than $2^{m-2}$, whose next power of two
is $2^{m-1}$. Let $P_j$ reveal the symbols through level $j$, including
the padding only at the last level.

Write $g(w)$ for the sign of $\sum_{j\in\mathcal J}\sigma_j(w)$ at
point $w$. Oddness prevents ties. Use $e_i$ for a coordinate unit
vector in the relevant index space. For a positive rational parameter
$v$ at most $1/s_m$ put
\[
 x_w=\left(\bigoplus_{j\in\mathcal J}(2M)^{-1/2}e_{i_j(w)}\right)
                     \oplus\sqrt{\epsilon v}\,g(w).
\]
This places the indices in mutually orthogonal spaces and adds one
small coordinate determined by the majority. One can realize the same
Gram matrix over the rationals. For any rational squared coefficient
$p/q$ with positive integers $p,q$, write $pq$ in binary and express
each nonzero term as one or two integer squares according to the
parity of its exponent. Divide the corresponding coordinates by $q$.
This replacement is isometric on the span of the original vectors.

The squared norm is $k/(2M)+\epsilon v$ by orthogonality, at most
one by the bounds on $k,M,\epsilon,v$. The index coordinates alone
give variance at least $k/(4M)$, since each centered uniform basis
vector has second moment $1-1/D_j$, at least one half. This exceeds
$1/32$ for large $m$ by the lower bound on $k$ and the fact that
$M$ is less than $2m$. Squared distances are sums of nonnegative
multiples of discrete distances on the indices and on the majority
bit, so they satisfy the triangle inequalities. Every level with
nonzero change of conditional mean belongs to $\mathcal J$. Thus
the third interval carries all the positive variance and is the
unique heaviest interval for the procedure of
Section~\ref{sec:entropy-step}, since its lower endpoint grows only
logarithmically in $m$. All $h_j$ on $\mathcal J$ are retained,
as their minimum eventually exceeds $m^5$ and each is at most its
level precision.

\paragraph{Entropy and moments.}
Before the final level the number of revealed bits at level $j$ is
at most $4s_j/M$ by summing the geometric series through $j$.
The log reciprocal mass of each cell equals the level entropy by
uniformity. Thus each intermediate entropy divided by its precision
is at most $4\ln(2)/M$. At the last level this quotient is
$\ln(2)/2$ from the total number of bits. Since $m$ is at most $M$,
the sum of the quotients is at most $9\ln(2)/2$ and each is at most
one. These are within the constants in \eqref{eq:ent-bounds}.

To check \eqref{eq:ent-kl}, take a centered uniform basis vector
in dimension $D$ at least two and let $Z$ be its projection in a
unit direction. Its absolute value is at most two by the triangle
inequality, and its second moment is at most $1/D$ by averaging
the squared coordinates before centering. For real $t$ of absolute
value at most $(\ln D)/4$,
\[
 \mathbb E e^{tZ}\le 1+\frac{t^2e^{2|t|}}{2D}
                   \le e^{8t^2/\ln D}.
\]
The first estimate uses the Taylor remainder after the centered
linear term. The second uses $e^{2|t|}$ at most $\sqrt D$, the bound
$2\sqrt D$ on $\ln D$, and the exponential tangent at zero.
The logarithm bound applies its tangent at one to $\sqrt D$ and doubles.
For larger absolute values the same last estimate holds since
$2|t|\le 8t^2/\ln D$ by the case assumption.

At level $j$ in $\mathcal J$, condition on any parent. The contribution
of the new index to the change of mean is a centered uniform basis
vector scaled by $(2M)^{-1/2}$. In any unit direction its log moment
generating function is at most $4t^2/s_j$. Indeed
$\ln D_j\ge h_j$ for large $m$ by the formula for $D_j$ and the
fact that $2\ln 2$ exceeds one. The change in the last coordinate
is centered on the parent and has magnitude at most
$2\sqrt{\epsilon v}$. Its log moment generating function is at most
$2\epsilon v t^2$ by the bounded-variable exponential inequality,
hence at most $2t^2/s_j$ by the upper bound on $v$. Cauchy--Schwarz
applied to the exponentials at twice the argument gives an upper
bound $12t^2/s_j$ on the combined log moment generating function.
This permits dependence between the contributions. All other
increments vanish. The conditional change of measure proved in
Section~\ref{sec:entropy-step} now gives \eqref{eq:ent-kl}, since
its exponent coefficient $256$ exceeds twelve.

\paragraph{The optimizing law at zero perturbation.}
First use zero offsets. For each fixed price vector the linear
score of destination $w$ from row $u$ in \eqref{eq:resp3} is, up to
an additive constant independent of $w$,
\[
 \sum_{j\in\mathcal J}(2M)^{-1}
       \mathbf 1_{\{i_j(w)=i_j(u)\}}+\epsilon v g(u)g(w).
\]
Equality of the two indices is exactly when the corresponding basis
vectors have nonzero inner product. The expression follows by expanding
the squared distance and discarding the constant squared norms.

Set $v$ temporarily to zero. The optimizing law now factors across
symbols. Indeed, conditional on any revealed prefix the remaining
score is a sum of terms on the unrevealed indices and the remaining
penalty is a sum of conditional costs. For fixed $u$ and prices, the
child prior and the rewards at the next level are identical at every
parent there. Backward induction starting with the uniform padding
law shows that the optimal continuation value is independent of
the prefix. It therefore cancels when optimizing the child law.
The two symbols with index $i_j(u)$ have a common probability by sign
symmetry. Denote their combined probability by $p_j$. The other
symbols are also equiprobable by uniqueness and symmetry. The numbers
$p_j$ may depend on prices but are independent of the row.

Before multiplying by $\epsilon/s_j$, the derivative of the extra
conditional penalty in a child ratio lies between zero and $3h_j$,
using a subgradient at ties. In fact the combined coefficients
of the hinges are nonnegative, each at most $3/2$ times its tag.
Higher tags than $h_j$ are inactive because the log likelihood
ratio is at most $\ln(2D_j)$, strictly less than $2h_j$ by the
definition of $D_j$. The tags up through $h_j$ sum to less than
twice that tag. Comparing the conditional optimality equations for
a preferred and an ordinary symbol yields
\[
 \ln\frac{p_j(D_j-1)}{1-p_j}
       \ge (1/(2\epsilon)-3)h_j\ge5h_j .
\]
The left side is the difference of the entropy derivatives since
the prior probabilities agree. The first bound multiplies the score
advantage $1/(2M)$ by $s_j/\epsilon$ and deducts the maximum extra
derivative difference. The second uses the upper bound on $\epsilon$.
Both symbol probabilities are positive by interiority. Rearrangement
gives
\[
 1-p_j\le (D_j-1)e^{-5h_j}\le e^{-3h_j}.
\]
The first step drops a factor $p_j$ at most one, and the second uses
the preceding bound on $\ln(2D_j)$.

The conditional log likelihood ratio of a preferred symbol satisfies
\[
                h_j<\ln(p_jD_j)<2h_j .
\]
For the first inequality, $p_j$ is at least one half for large $m$,
and $(2h_j-2)\ln 2$ exceeds $h_j$ there. The second follows from
the bound on the alphabet size. Ordinary symbols have log likelihood
ratio below zero because the preferred mass exceeds its prior value.
All the hinges thus lie strictly in affine pieces, including those
at the deterministic levels and at the uniform padding level.
The margins are uniform over the compact price box for fixed $m$.
Averaging over uniform inputs gives the uniform output law for
each price vector, by symmetry of the index channels and independence
of the symbols. The expected distance at zero perturbation is
at most $\sum_{j\in\mathcal J}(1-p_j)/M$ for each price, since an
index mismatch contributes $1/M$. This tends to zero with $m$
uniformly over prices.

\paragraph{Balancing the marginal exactly.}
Fix $m$ before taking $v$ to zero. All neighborhoods below may depend
on $m$. Allow real offsets $\eta$ with coordinate sum zero. In a neighborhood
of zero perturbation and zero offsets the conditional hinges stay in
their affine pieces by strictness and continuity of the unique
optimizers. This neighborhood can be taken uniformly over all prices
by compactness and finiteness of the row set for fixed $m$. For use
with the implicit function theorem extend the displayed linear
score to signed $v$ in that neighborhood. Only positive values will
be used as distances.

On the tangent space of vectors with coordinate sum zero, the
Hessian of $F_t$ is positive definite by the final entropy term.
The implicit function theorem for the optimality equations therefore
makes the optimizing law smooth in $v$ and $\eta$ locally. Its
derivative in the offsets is the negative inverse of this restricted
Hessian divided by $\epsilon$, by differentiating the linear offset
cost. The derivative is negative definite. The output marginal
minus $\mu$, as a function into the same tangent space, has derivative
in the offsets equal to the average of these negative definite maps.
Differentiation commutes with averaging since the derivatives vary
continuously on a compact neighborhood and price box. The average
is invertible, and the discrepancy at the origin vanishes. A second
application of the implicit function theorem gives differentiable
offsets $\eta(v)$ through zero that balance the marginal exactly.
Continuity of the expected distance gives the required bound
$1/6400$ for large fixed $m$ and sufficiently small positive $v$.

\paragraph{Adding the changes of the label weights.}
Choose $u_+,u_-$ with identical indices and majority signs positive
and negative, respectively, for instance by taking all signs equal
within each point. Their distance is $4\epsilon v$ since only the
last coordinate differs. At zero perturbation the two rows agree
for every price. Therefore the first derivatives caused by the
common offset change $\eta'(0)$ cancel when subtracting their
responses, including any smooth functions of those responses.

Fix prices and use the common optimizing law at zero perturbation
for all expectations in the next calculation. Let $R_j$ denote
the derivative at zero of the log mass of the cell at level $j$
containing the random output, for row $u_+$ with offsets held
fixed at zero. In this derivative we keep the cell fixed and
differentiate its mass, then divide by the mass at zero. We evaluate
the resulting function of the output under the fixed law above.
The level-zero derivative vanishes because total mass
is one. With $\Delta$ denoting first differences in the
level index,
\[
        \Delta R_j=s_j\Delta\mathbb E[g\mid P_j].
\]
Indeed the derivative of the linear score divided by $\epsilon$ is
$g$ up to an additive constant. Every additional hinge has zero
curvature here. Take any function on the level-$j$ cells with mean
zero on every parent. Multiply the optimizing atom masses by the
function to form a tangent vector. Its only nonzero martingale
increment is at level $j$. Testing the differentiated equation of
Lemma~\ref{lem:b3part-hessian} with this vector shows that the
difference of the two displayed sides is orthogonal to every such
function. It is itself such a function, so it vanishes. The derivative for $u_-$ is the negative
of this one.

The signs are independent fair signs and independent of the indices
under this law. For every selected $j$,
\[
             \mathbb E[R_j\sigma_j]=s_j\,\mathbb E[g\sigma_j].
\]
The preceding ratio derivative and preceding conditional mean make
zero contribution by independence of the new sign. Conditioning on
$P_j$ then preserves the expectation against that sign. In particular
the score derivative $R_j$ depends only on the revealed signs because
its increments do. The correlation on the right is positive by the
positive probability that all other signs sum to zero, the event
on which the majority depends on this sign.

Consider only cells $D$ at level $j$ with all indices through $j$
matching those of $u_+$. On these cells every previous preferred
index has increased its likelihood, so the parent likelihood ratio
is at least one. Twice the ramp threshold $\delta_{h_j}$ is smaller
than one for these large tags by exponential decay. The ramp is
therefore identically one near the origin. Recall that $p_D$ denotes
the optimizing mass of $D$, $D^-$ is its parent and $\pi_D$ is its
conditional prior. The prime on $B'_{D,h_j}$ indicates clipping.
For the tag $h_j$ we have locally
\[
             B'_{D,h_j}=p_D-e^{h_j}\pi_D p_{D^-}.
\]
The preferred conditional log likelihood lies strictly between
$h_j$ and $2h_j$, so the first hinge is positive and the second
vanishes. Multiply the derivatives of these weights for $u_+$ at
fixed zero offsets by $\sigma_j$ and sum over the indicated cells.
The parent terms cancel between opposite signs with equal prior.
Writing $\mathcal J_j$ for the selected levels through $j$, the
resulting signed sum is
\[
        \left(\prod_{i\in\mathcal J_j} p_i\right)
                               s_j\,\mathbb E[g\sigma_j].
\]
Indeed the remaining mass derivative is its mass times $R_j$, and
the prefix index event has the product probability shown and is
independent of the signs. The product is at least one half uniformly
over prices for all large $m$, since the sum of the mismatch
probabilities tends to zero by the exponential bound on each.

Return to the balanced offsets. For each of these coordinates one
may differentiate under the price integral, by the strict margins
and compactness used above. The difference of the two rows doubles
the fixed-offset derivative, since the common offset terms cancel.
By the multiplier $h_j/s_j$ in the label definition, we conclude
\[
 \liminf_{v\downarrow0}\frac1v\sum_{h\in\mathcal H}
 \frac{\|q_h(u_+)-q_h(u_-)\|_1}{h}
 \ge\sum_{j\in\mathcal J}\mathbb E[g\sigma_j]
 =\mathbb E\left|\sum_{j\in\mathcal J}\sigma_j\right|\ge\sqrt{k/3}.
\]
For the first inequality, retain only the indicated coordinates,
lower bound each norm by the signed sum, and use the product bound
after canceling the tag and precision factors. The tags are distinct.
The equality is the definition of the majority sign. The last bound
is the sign projection estimate of Section~\ref{sec:entropy-step}
on the vector of $k$ ones.

Take a sufficiently small positive rational $v$ so that the ratio
on the left is at least half the last bound, still meeting the
distance requirement. This is possible by the definition of the
lower limit. Since $k$ is at least $m/3$ and the two-row distance
is at most $v$, the proposition follows with $c$ taken to be $1/6$.
The distance bound uses that $4\epsilon$ is at most one.
\end{proof}

This example constrains the pointwise estimate for the given
regularizer. It leaves open the possibility that the specific
partition search in Section~\ref{sec:entropy-step} has stronger
properties. It also leaves room to choose a partition after summing
costs with the actual edge capacities. No lower bound for the quality
of a polynomial-time construction follows from this example.
\paragraph*{AI Use Statement.}
This work resulted from extensive interaction between the author and OpenAI Astra, with the
author providing suggestions and critically checking Astra's responses through iterative exchanges.
OpenAI Astra was also used in writing and revising the manuscript through detailed prompts
from the author, with Gemini Neon assisting in some parts. The author directed the process
and evaluated the proposed ideas and arguments. Lean formalization files associated with the
main qualitative algorithmic statements and supporting results are available on GitHub https://github.com/hajiaghayi/OneTreeCut.
\bibliographystyle{plainnat}
\bibliography{OneTreeCuts}
\end{document}